\documentclass[final,3p,times,authoryear]{elsarticle}
\usepackage{amsmath,amssymb}
\usepackage{newtxtext,bm}
\usepackage{graphics,graphicx,epsfig}
\usepackage{natbib}
\usepackage{tabularx,array,multirow,multicol,booktabs}
\usepackage[hidelinks]{hyperref}
\usepackage{physics}
\usepackage{color}
\usepackage{orcidlink}
\usepackage{siunitx}
\numberwithin{equation}{section}
\usepackage[font=normalsize,labelfont=bf]{caption} % normalsize small large
\usepackage{lineno}

\begin{document}

\begin{frontmatter}

\title{Large-deformation thermoviscoelastic constitutive response of an open-cell polymeric foam material}

\author
{Xiangyu Sun$^{1,5}$\orcidlink{0000-0002-5692-8823}, Jialiang Tao$^{1}$\orcidlink{0000-0003-4846-0631}, Beijun Shen$^{2}$\orcidlink{0009-0008-6985-1547}, Alexander K. Landauer$^{3}$\orcidlink{0000-0003-2863-039X}, Thao D. Nguyen$^{2}$\orcidlink{0000-0002-0312-1583}, David L. Henann$^{4}$\orcidlink{0000-0002-1497-4143}, and Christian Franck$^{1*}$\orcidlink{0000-0002-2347-620X}}

\address 
{{$^{1}$Department of Mechanical Engineering, University of Wisconsin-Madison, Madison, WI 53706, USA}\\
%{$^{2}$Shanghai Institute of Technical Physics, Chinese Academy of Sciences, Shanghai 200083, China}\\
{$^{2}$Department of Mechanical Engineering, Johns Hopkins University, Baltimore, MD 21218, USA}\\
{$^{3}$Material Measurement Laboratory, National Institute of Standards and Technology, Gaithersburg, MD 20899, USA}\\
{$^{4}$School of Engineering, Brown University, Providence, RI 02912, USA}\\
{$^{5}$Department of Mechanical Engineering, Northwestern University, Evanston, IL 60208, USA}\\
{$^*$To whom correspondence should be addressed; E-mail: cfranck@wisc.edu}}

\begin{abstract}
Viscoelastic polymeric foams are widely used in engineering applications where their low density, high compliance, and large compressibility are desirable. However, understanding their mechanical response is challenging because of their heterogeneous microstructure and highly rate- and temperature-dependent viscoelastic behavior. In this study, we characterized an open-cell polyurethane foam through uniaxial tension and compression experiments over a wide range of temperatures and strain rates. Digital image correlation (DIC) was employed to capture deformation fields, revealing pronounced strain localization during compression, whereas a more homogeneous deformation was observed under tension, leading to nonlinear tension--compression asymmetry. Moreover, the foam exhibited strongly rate- and temperature-dependent behavior, posing significant challenges for constitutive modeling. Here, we developed and calibrated a finite-deformation constitutive model, incorporating both temperature and rate effects to capture the nonlinear viscoelastic response under compression. The model accounts for the high compressibility associated with pore compaction, pronounced volumetric–distortional coupling, and the temperature- and rate-sensitive non-equilibrium response. Furthermore, unloading behavior was described through the incorporation of a back-stress contribution to the non-equilibrium response. The proposed model showed good agreement with experimental results under uniaxial compression across a wide range of temperatures and strain rates. These results suggest that the model can be applicable to a broad class of open-cell polymer foams undergoing compression-dominated finite deformations.

\end{abstract}


 \end{frontmatter}
%% \newpage
 % \linenumbers

%%%%%%%%%%%%%%%%%%%%%%%%%%%%%%%%%%%%%%%
\section{Introduction}\label{introduction}

In engineering applications involving impact protection, polymeric foams have gained significant attention due to their exceptional properties, such as light weight, high compliance, and extensive compressibility  \citep{ates_polyurethane_2022, yao_mechanical_2025,tomin_polymer_2022, wang_review_2022}. Among these materials, polyurethane foam is widely used in protective gear, such as helmet liners designed to mitigate traumatic brain injuries \citep{chang_experimental_2021, li_ballistic_2022, singh_efficacy_2017, siegkas_traumatic_2019, tse_effect_2017, ramirez_evaluation_2018}. Foams are generally classified into two categories: open-cell and closed-cell \citep{tomin_polymer_2022}. Open-cell foams contain an interconnected void network, whereas closed-cell foams consist of discrete, sealed air pockets. The compressive response of open-cell foams is highly dissipative and microstructurally heterogeneous, making these materials well suited for energy absorption in protective systems. Under mechanical loading, various deformation mechanisms may occur, including cell-wall bending, pore collapse, and densification at large compressive strains, and ligament stretching under tension. These complex mechanisms make it challenging to fully characterize the mechanical behavior of open-cell polyurethane foams.

Foam materials are primarily used in compressive loading conditions, where the porous structure undergoes a nonlinear crushing process \citep{rahimidehgolan_compressive_2023, jeon_synergistic_2022}. A typical compressive stress--strain curve for polyurethane foam consists of three characteristic regimes: (1) an initial loading regime where stress increases with strain in a rate-dependent manner, (2) a plateau regime characterized by a nearly constant stress due to cell-wall buckling and significant volume reduction, and (3) a densification regime marked by a dramatic increase in stress as adjacent cell surfaces come into contact. The plateau regime is particularly important for impact protection as it enables energy dissipation without a significant increase in stress \citep{zhang_3d_2023, chen_sustainable_2023, wang_bio_inspired_2023}. Although foams are less commonly used in tension, they are still of interest in applications involving complex loading conditions, such as dynamic indentation or shear \citep{zenkert_tension_2009, LANDAUER2019103701, flores-johnson_indentation_2010}. In tension, foam deformation is relatively uniform and involves mechanisms distinct from compression, including cell-wall stretching, ligament damage, crack coalescence, and eventual structural failure \citep{deschanel_statistical_2006}. This difference in mechanical behavior is commonly referred to as tension--compression asymmetry \citep{pellegrino_mechanical_2015, xu_nonlinear_2022}. Due to their porous microstructure, polyurethane foams exhibit high compressibility, resulting in a relatively low Poisson's ratio under uniaxial compression \citep{landauer_materials_2023,koumlis_strain_2019,tang_mechanical_2019,roland_physically_2026}, which contrasts with their lateral deformation behavior under tension. Another notable nonlinear phenomenon in porous foams is strain localization. To capture strain localization in a full-field manner, an established approach is Digital Image Correlation (DIC) \citep{koumlis_strain_2019, landauer_q-factor-based_2018, jin_full_field_2007, belda_open_2021}. The method operates by matching local image subsets in the undeformed and deformed configurations based on their grayscale intensity patterns, from which full-field displacement and strain distributions can be obtained. In DIC characterization, the local strain increments in a foam can be an order of magnitude higher than the global strain increments \citep{koohbor_effects_2018}. Understanding the nonlinear behavior of soft, porous polymeric foams, along with full-field characterization of heterogeneous strain localization, remains a challenging area of study, particularly under complex environmental conditions with various rates and temperatures.

The mechanical behavior of polymeric foams is strongly dependent on strain rate and temperature due to the viscoelastic properties of the matrix material \citep{tasdemir_data_2024,nguyen_modeling_2010}. Numerous studies have investigated these dependencies. The split Hopkinson pressure bar is an effective experimental method for loading soft polymeric foams at strain rates up to $10^3$~s$^{-1}$ \citep{pellegrino_mechanical_2015, koumlis_strain_2019, koohbor_investigation_2016, liu_impact_2014, li_response_2019, bhagavathula_IJIE_2022}. Results show that the compressive stress significantly increases with loading rate. Similarly, decreasing ambient temperature can increase the loading stress magnitude in polymeric foams. However, due to the complexity of these experiments, fewer studies have explored foam properties at controlled cryogenic and elevated temperatures, especially when combined with synchronized DIC for full-field deformation measurements \citep{zhang_methodology_2012, constantinescu_performance_2020, morrison_temperature_2024,furst_optical_2026}. Temperature variations can drastically alter deformation mechanisms, which remain poorly understood. Another common technique for dynamic material characterization is dynamic mechanical analysis (DMA), performed across various temperatures and loading frequencies \citep{landauer_materials_2023, landauer_unintended_2023,tao_large-deformation_2026}. However, DMA typically applies small-amplitude oscillatory loading, limiting its relevance to the large-deformation constitutive responses of foams used in engineering applications. The combined effects of temperature and loading rates on porous foam systems are thus not comprehensively understood.

Constitutive modeling of temperature- and rate-dependent viscoelastic responses has been extensively developed for various polymeric materials under finite deformation \citep[e.g.,][]{nguyen_modeling_2010, NGUYEN20082792, bergstrom1998constitutive, reese_theory_1998, srivastava_thermo-mechanically-coupled_2010}. A common approach for incorporating temperature effects in these models involves accounting for the glass transition, where polymers transition from a rubbery to a glassy state around the glass transition temperature ($T_{\rm g}$) as temperature decreases \citep{srivastava_thermo-mechanically-coupled_2010}. For open-cell polyurethane foams in protective liners, temperature-dependent viscoelastic data under large deformations with both loading and unloading are scarce, and the exact nature of their glass transition behavior remains unclear, particularly under these conditions. Due to these uncertainties, modeling the constitutive response of foams remains challenging. \citet{LANDAUER2019103701} introduced a novel free-energy density function to capture the hyperelastic behavior of foams, including the plateau, densification, and tension--compression asymmetry behaviors. \citet{li_large_2022} extended this model to account for viscoelasticity using a generalized Maxwell-type rheological model under finite deformation at constant temperature. 
More recently, \citet{tao_large-deformation_2026} calibrated and validated this class of model for an open-cell foam over several decades of strain rate at room temperature.
%
%\citet{kim_modeling_2017} developed a temperature- and rate-dependent numerical model to describe foam behavior based on small strain theory. 
%
Additional efforts are needed to incorporate temperature and strain-rate effects in finite-deformation models for viscoelastic foams. While some studies have addressed dynamic loading, damage, and tension--compression asymmetry in foams \citep[e.g.,][]{xu_nonlinear_2022, zhang_constitutive_1998, pampolini_nonlinear_2014}, most do not consider the unloading behavior, which plays a critical role in determining total energy dissipation for viscoelastic materials. A model that captures the nonlinear unloading behavior is essential for describing the energy dissipation performance of polymeric foams.

In this work, we conducted uniaxial compression and tension experiments on an open-cell polyurethane foam across various temperatures and strain rates within an environmental chamber. 
% The foam material, commercially available as a helmet liner material from Team Wendy (Cleveland, OH), is detailed further in \citet{koumlis_strain_2019}.
The foam material is commercially available as a helmet liner material with more details given in \citet{koumlis_strain_2019}.
Stress--strain curves were obtained for strain rates of $10^{-2}$~s$^{-1}$, $10^{-1}$~s$^{-1}$, and $1$~s$^{-1}$ and temperatures of $-20\,^\circ$C, 0\,$^\circ$C, 28\,$^\circ$C, and 50\,$^\circ$C, representing common application conditions. DIC was used to capture full-field strain and localization data for all temperature and strain-rate combinations. Building on previous work \citep{LANDAUER2019103701, li_large_2022,tao_large-deformation_2026}, we extended our constitutive model to include temperature dependence while accounting for nonlinear behavior under compression. This study enhances our understanding of the temperature- and strain-rate-dependent mechanics of foams, both experimentally and theoretically. The structure of this manuscript is as follows: \autoref{Exp_method} details the experimental methods and foam microstructure; \autoref{Exp_results} presents experimental results under various temperatures and loading rates; \autoref{constitutive} and \autoref{discussion} discuss the finite-deformation constitutive model and its application to the open-cell polyurethane foam, followed by conclusions in \autoref{conclusion}.

%%%%%%%%%%%%%%%%%%%%%%%%%%%%%%%%%%%%%%%
\section{Foam material and experimental methods}\label{Exp_method}

\subsection{Microstructural characterization}\label{Exp_method:foam}

\begin{figure}[!t]
  \centering\includegraphics[width=0.72\linewidth]{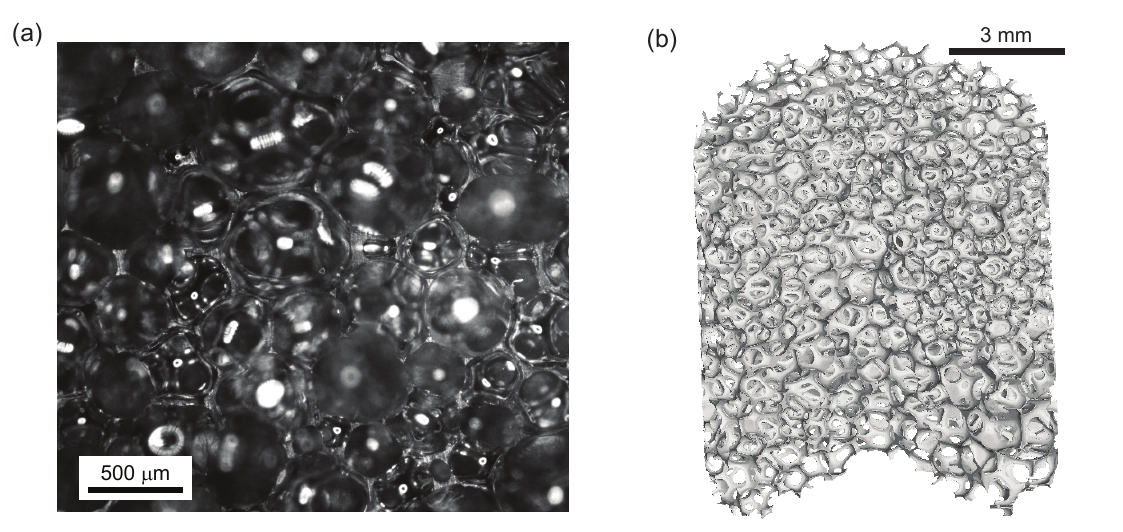}
\caption{Microstructure of the open-cell polyurethane foam. (a) Optical microscopy image revealing the interconnected cellular structure. (b) A $\mu$CT reconstruction of the foam showing the interior structure of the specimen.}
\label{Fig:foam}
\end{figure}

In this study, we used an open-cell polyurethane foam manufactured by Team Wendy\footnote{Certain commercial equipment, instruments, software, or materials are identified in this paper in order to specify the experimental procedure adequately. Such identification is not intended to imply recommendation or endorsement by NIST, nor is it intended to imply that the materials or equipment identified are necessarily the best available for the purpose.} (Cleveland, OH) as an example material. The foam is used as a military helmet liner. The microstructure of the foam is illustrated in \autoref{Fig:foam}(a) using a widefield optical microscope. The foam features large pores with sizes greater than 500\,$\mu$m, with smaller voids visible between these larger pores. The structure consists of microbands and ligaments with small holes distributed along the cell walls, characteristic of open-cell, reticulated foams. The deformation mechanisms during compression are dominated by the bending of this ligament network. The foam has a bulk density of approximately 58\,kg/m$^3$. A micro-computed tomography ($\mu$CT) reconstruction image of the foam, including a cross section of the microstructure, is shown in \autoref{Fig:foam}(b). This cross-sectional view reveals consistent features with those observed in optical microscopy throughout the volume of the specimen.

\subsection{Temperature-dependent DMA characterization}\label{Exp_method:DMA}

DMA is an experimental technique used to characterize the viscoelastic response of soft materials under varying temperatures and frequencies, particularly through the measurement of storage and loss moduli during small-amplitude oscillatory loading \citep{landauer_materials_2023,sankaran_characterization_2006,tao_large-deformation_2026}. In this study, we employed a TA Instruments Q800 DMA to characterize the viscoelastic properties of the foam. Foam samples were cut into strips with dimensions of 15\,mm $\times$ 6\,mm $\times$ 3\,mm for cyclic tensile testing. The oscillatory strain amplitude was set to 0.1\,\%, and the temperature was swept from 25\,$^\circ$C to 110\,$^\circ$C in 5\,$^\circ$C increments. At each temperature setting, the frequency range spanned from 0.02~Hz to 20~Hz with ten evenly spaced increments on a logarithmic scale.

Due to the difficulties associated with clamping tensile specimens at low temperatures, oscillatory compression tests were conducted on cubic specimens during the temperature--frequency sweeps below $25\,^\circ$C. These specimens had an edge length of 10\,mm. The temperature was varied from $-30\,^\circ$C to $25\,^\circ$C in increments of $5\,^\circ$C. At each temperature, the frequency was varied from approximately 0.048 to 4.77~Hz, and the prescribed oscillatory compressive strain amplitude was set to 0.05~\%. 
Frequency and amplitude ranges for tension and compression were verified to remain in the linear viscoelastic regime during initial exploratory experiments, following the procedure of \citet{landauer_materials_2023}.
Both the storage modulus and loss modulus were calculated for each temperature and frequency combination. The tensile and compressive data sets were then shifted independently to a common reference temperature of $25\,^\circ$C by time--temperature superposition (TTS) \citep{landauer_materials_2023} using horizontal shift factors only; since both sets include measurements at $25\,^\circ$C, they overlap in the frequency window measured at that temperature, where the moduli from the two loading modes agree, and no vertical shift was applied.

\subsection{Uniaxial experimental setup}\label{Exp_method:method}

\begin{figure}[!t]
  \centering\includegraphics[width=1\linewidth]{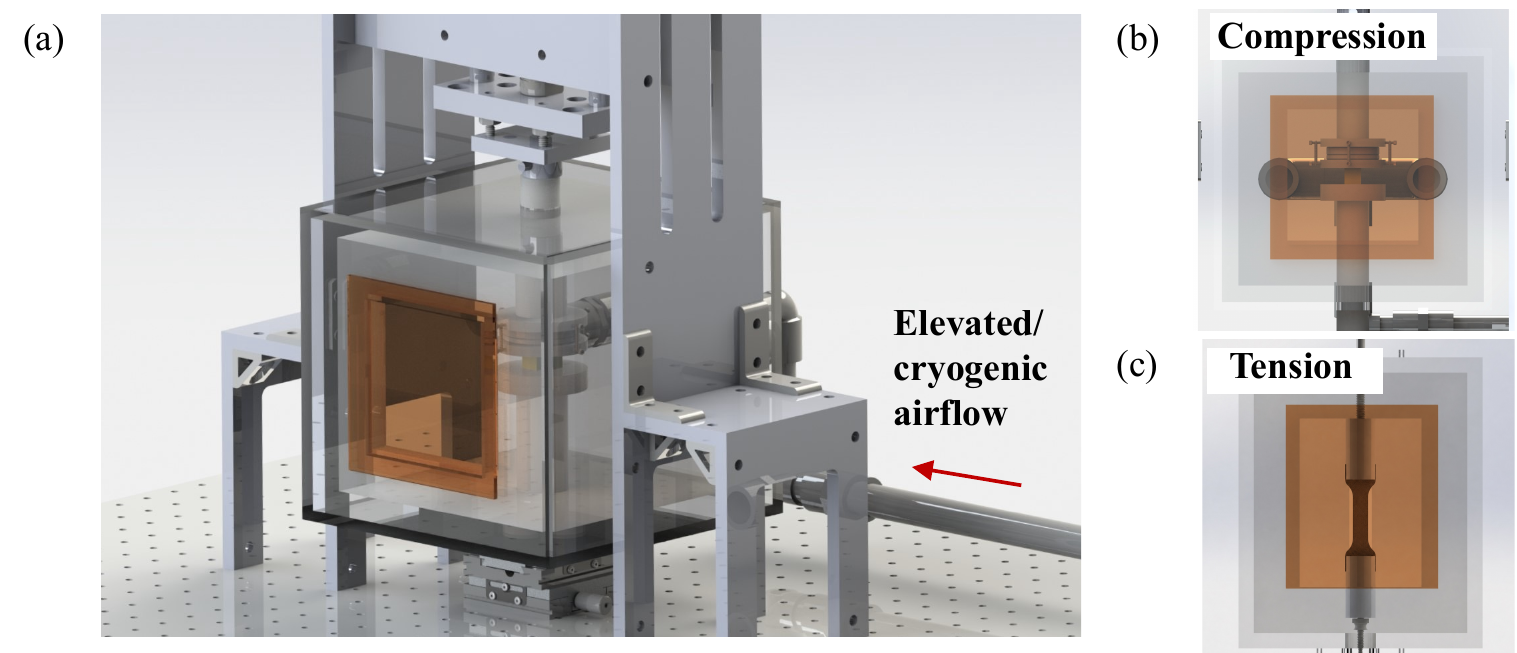}
\caption{Schematic of the experimental setup. (a) Overall configuration of the temperature chamber and load frame. (b) Front view of the chamber in compression mode. (c) Front view of the chamber with the tension sample clamped in place.}
\label{Fig:exp_setup}
\end{figure}

To investigate the large-deformation constitutive response of the foam material, we performed uniaxial compression and tension experiments across a wide range of temperatures. The experimental setup with a temperature chamber is shown in \autoref{Fig:exp_setup}: (a) an overall view of the temperature chamber and load frame, (b) the compression setup, and (c) the tension setup. Cryogenic temperatures were achieved by introducing nitrogen gas vaporized from liquid nitrogen into the chamber, whereas elevated temperatures were generated using hot air supplied by an external thermal heater with an attached blower. A thermal pipe connected to the rear of the chamber delivered either hot air or cold nitrogen gas as needed. To promote temperature uniformity around the test samples, three thermocouple probes were placed at different heights within the chamber, and two internal mixing fans were used to enhance air circulation. From the three thermocouple probes, the temperature around the samples was controlled to within $\pm 1\,^\circ$C. The open-cell structure allows the circulating gas to flow through the cell network and thereby equilibrate the specimen with the chamber gas throughout its volume.
The chamber door featured a clear glass window (represented by the transparent yellow plate in \autoref{Fig:exp_setup}), allowing imaging with a high-speed camera for DIC analysis.
For DIC, the imaged face of each specimen was first coated with a thin layer of black paint, and a fine white speckle pattern was then applied over this region. No cracking or flaking of the coating was observed during loading or unloading, or on the recovered specimens, at any test temperature. Full-field displacements were obtained by incremental DIC with a subset size of 32 pixels and a grid step of 8 pixels, and strains were computed from the resulting displacement gradients.

The configurations used for the compression and tension experiments differed, as shown in \autoref{Fig:exp_setup}(b) and (c), respectively.
For the uniaxial compression tests (\autoref{Fig:exp_setup}(b)), cubic specimens with an edge length of approximately 12.7\,mm were used. The compression fixture consisted of two platens, with the upper platen mounted on a ball joint to allow rotation relative to the lower platen. Prior to each compression test, the platens were brought into direct contact without a specimen to eliminate any initial misalignment. After alignment, the cubic specimen was placed between the platens for testing. Alumina powder with spherical particles of 20\,$\mu$m to 30\,$\mu$m was applied at the specimen--platen interfaces to reduce friction. 

For the uniaxial tension tests (\autoref{Fig:exp_setup}(c)), the specimen geometry design followed the ASTM D3574 standard. The tension specimens were bonded to a pair of 3D-printed grippers to ensure secure and slip-free clamping. The grippers were mounted to the loading stage through a screw rod with a ball joint at its end for self-alignment. 
For both compression and tension tests, loading was started only after the readings of the three thermocouples surrounding the specimen had been stable and in agreement for approximately 20 minutes.

Both the tension and compression experiments were conducted under displacement control at three engineering strain rates, $10^{-2}$~s$^{-1}$, $10^{-1}$~s$^{-1}$, and $1$~s$^{-1}$, and at four temperatures, $-20\,^\circ$C, $0\,^\circ$C, $28\,^\circ$C, and $50\,^\circ$C. In compression, the specimens were loaded to a maximum engineering strain of 0.80. In tension, the final engineering strain was set to approximately 0.45 at $28\,^\circ$C and $50\,^\circ$C. At the lower temperatures ($0\,^\circ$C and $-20\,^\circ$C), premature specimen failure was observed; accordingly, the tension tests were terminated near the onset of failure. Additional details of the experimental setup can be found in \citet{Tao_strain_2024}.

%%%%%%%%%%%%%%%%%%%%%%%%%%%%%%%%%%%%%%%

\section{Experimental results and discussion}\label{Exp_results}

\subsection{Dynamic mechanical analysis of the polyurethane foam}\label{Exp_results:DMA}

\begin{figure}[!t]
  \centering\includegraphics[width=0.48\linewidth]{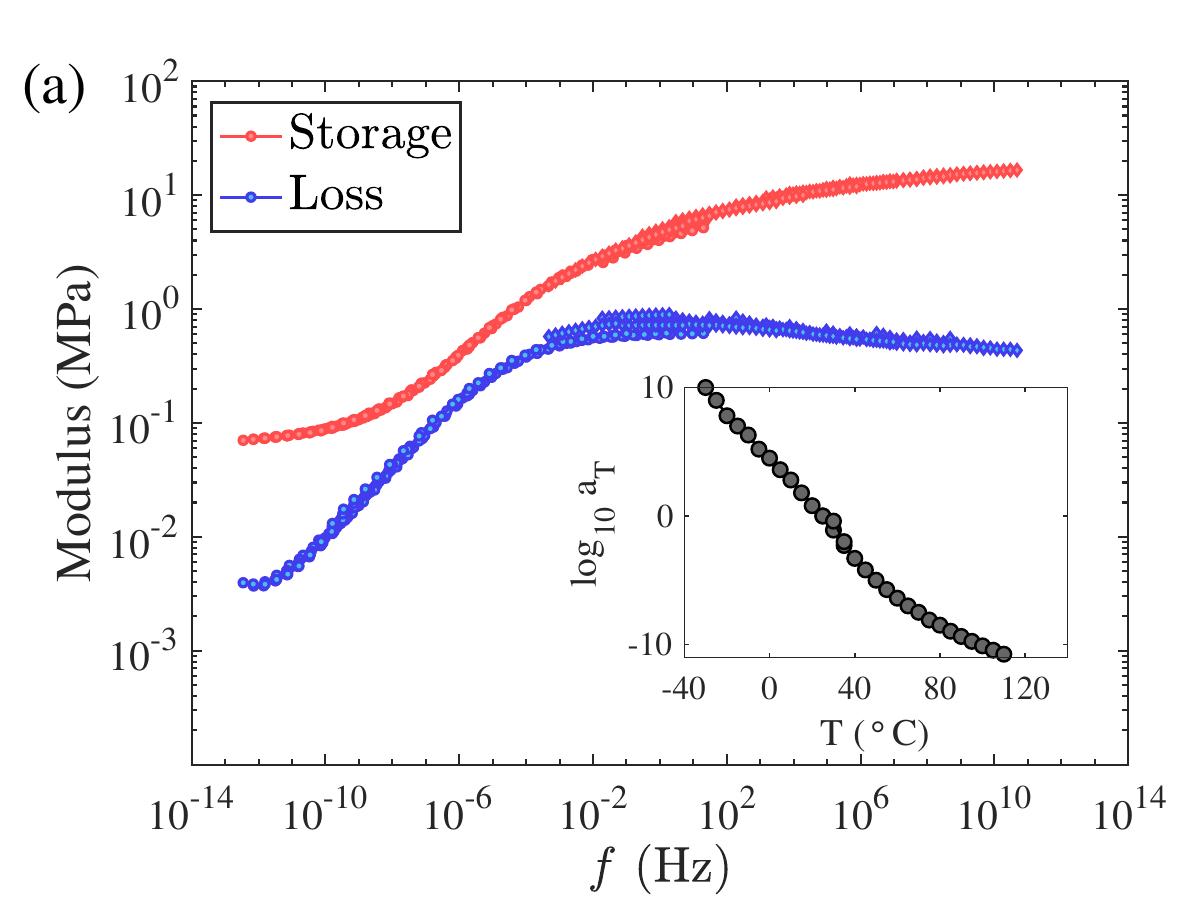}
  \centering\includegraphics[width=0.48\linewidth]{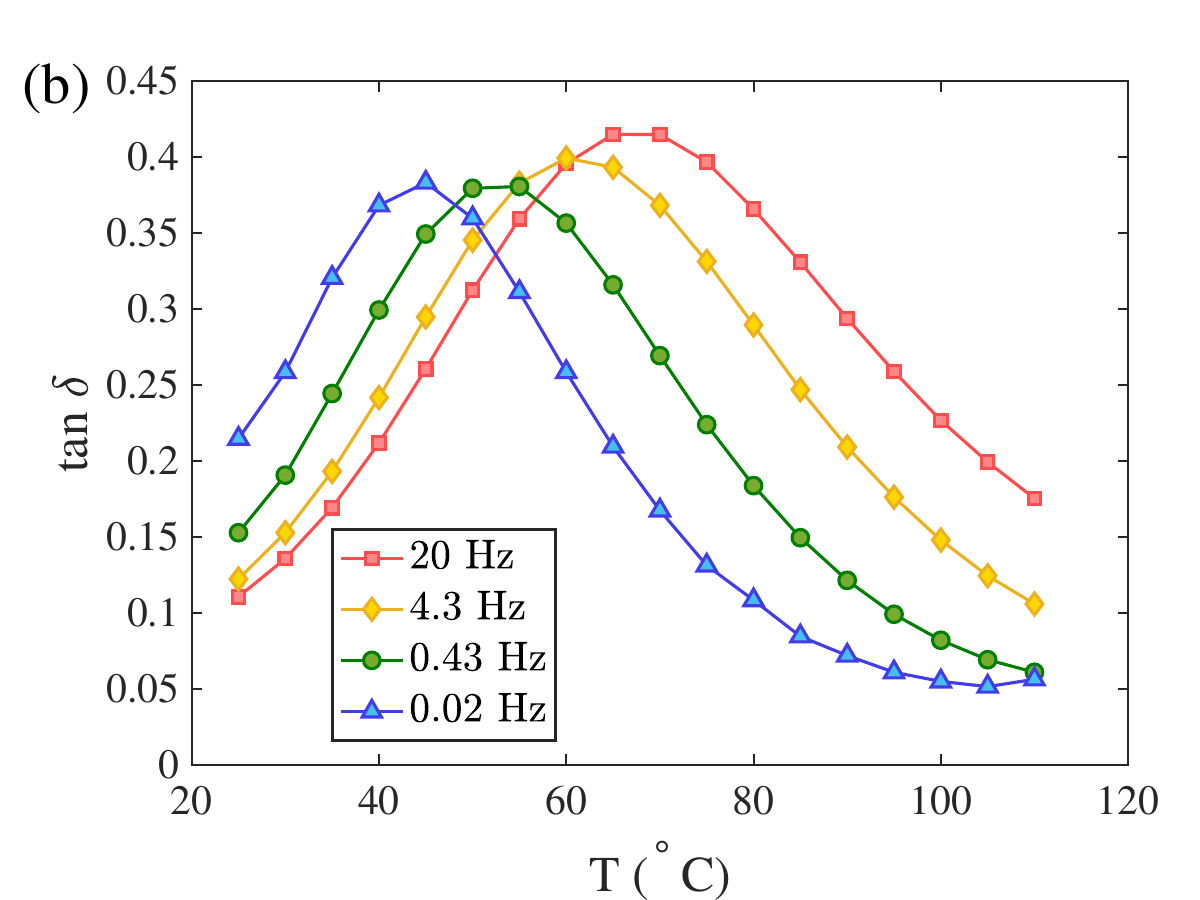}
\caption{(a) TTS composite curves for the storage modulus (red) and loss modulus (blue) for a reference temperature of $25\,^\circ$C, combining tensile DMA data (25 to $110\,^\circ$C, low reduced frequencies) and compressive DMA data ($-30$ to $25\,^\circ$C, high reduced frequencies); the inset shows the corresponding horizontal shift factors, $\log_{10} a_{\rm T}$, as a function of temperature. (b) Variation of $\tan\delta$ with temperature at several frequencies.}
\label{fig:DMA}
\end{figure}

The TTS composite curves for the storage and loss moduli for a reference temperature of $25\,^\circ$C are shown in \autoref{fig:DMA}(a), where the red and blue curves correspond to the storage and loss moduli, respectively. The composite curves appear continuous and smooth, indicating that the temperature dependence of the linear viscoelastic response can be captured by time--temperature superposition. The storage modulus increases monotonically with frequency, rising from approximately 70~kPa at low frequencies to more than 10~MPa at high frequencies. In contrast, the loss modulus initially increases up to a frequency of approximately $10^2$~Hz, followed by a gradual decrease. This trend indicates a reduction in the material's energy dissipation capacity at higher frequencies or, equivalently, lower temperatures. The inset in \autoref{fig:DMA}(a) shows the horizontal shift factors, $\log_{10} a_{\rm T}$, as a function of temperature. 

% \autoref{fig:DMA}(b) shows the evolution of $\tan\delta$ across isothermal temperature ranges for four distinct frequencies, ranging from 0.02 to 20\,rad/s. The peak position of each curve represents the glass transition temperature ($T_{\rm g}$) at each frequency, demonstrating that higher frequencies generally correspond to higher $T_{\rm g}$ values. Within the investigated frequency range, $T_{\rm g}$ varies between 40$^\circ$C and 80$^\circ$C, which aligns with or exceeds the temperature ranges observed in our isothermal uniaxial compression and tension experiments. It is important to note that the DMA tests, performed under small strain oscillations, measure the $T_{\rm g}$ relevant to the glass transition of the polymer matrix material, rather than the structural glass transition that occurs under finite-deformation conditions. For foam materials, there is no definitive concept of glass transition at large deformations; however, the material exhibits increased brittleness at low temperatures, resembling behavior typical of the glassy phase for polymers. This brittleness under finite strain does not equate to a true glass transition but highlights a shift in mechanical response influenced by temperature.

To illustrate the peak in the damping capacity, \autoref{fig:DMA}(b) shows the evolution of the loss factor $\tan\delta$, the ratio of the loss modulus to the storage modulus, across the elevated temperature range under cyclic tension at four distinct frequencies, ranging from 0.02~Hz to 20~Hz.
For each frequency, the temperature corresponding to the peak of $\tan\delta$ is taken as the apparent glass transition temperature, $T_{\rm g}$ from DMA, an operational quantity that depends on the test frequency. The peak shifts to higher temperatures with increasing frequency, indicating the rate-dependent nature of the glass transition response. Within the investigated frequency range, the apparent $T_{\rm g}$ varies from approximately $45\,^\circ$C to $70\,^\circ$C, which overlaps with or exceeds the temperature range considered in the isothermal uniaxial compression and tension experiments. 

The DMA measurements were performed under small-amplitude oscillatory deformation and therefore characterize the response of the polymer matrix in the linear viscoelastic regime, which is unlikely to involve the structural mechanisms of cell-wall bending, pore collapse, and ligament stretching that operate at finite strain. Therefore, the DMA-based $T_{\rm g}$ should not be interpreted directly as the glass-transition threshold of the foam under large deformation.
Instead, it provides a useful reference temperature range over which the polymer matrix transitions from rubbery to glassy behavior. This interpretation is consistent with the increased stiffness and brittleness observed at lower temperatures in the finite-strain experiments discussed below.

\subsection{Deformation fields for the foam material under large deformations}\label{Exp_results:heterogeneous}

\begin{figure}[!t]
  \centering\includegraphics[width=1\linewidth]{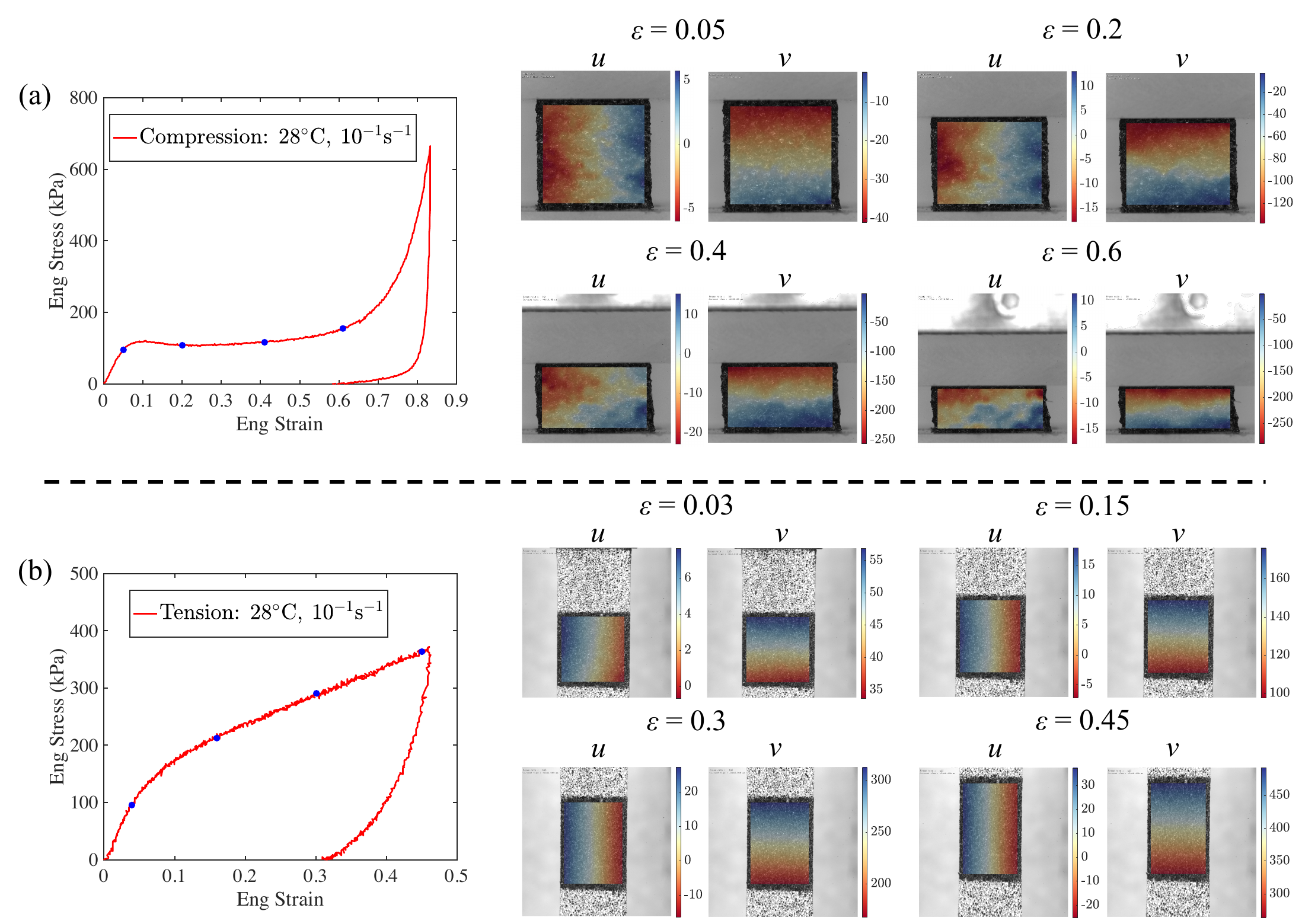}
\caption{Representative stress--strain responses and accumulated displacement fields from DIC for (a) compression and (b) tension experiments conducted at a temperature of $28\,^\circ$C and an engineering strain rate of $10^{-1}$~s$^{-1}$. Four distinct circular points (blue) along the stress--strain curves at progressively increasing engineering strain values are selected to display the DIC results. Displacements $u$ and $v$ correspond to the horizontal and vertical directions, respectively, measured in pixels.}
\label{Fig:accu_disp}
\end{figure}

We used Augmented Lagrangian Digital Image Correlation (ALDIC) \citep{yang_augmented_2019} to measure the full-field deformation of the foam material under both compression and tension. Representative DIC results for the accumulated displacement fields are shown in \autoref{Fig:accu_disp}(a) for compression and (b) for tension at a temperature of $28\,^\circ$C and a strain rate of $10^{-1}$~s$^{-1}$. In \autoref{Fig:accu_disp}(a) for compression, four distinct points were selected ranging from the onset of the plateau regime to the transition from the plateau to the densification regime. At small strain levels, both the horizontal ($u$) and vertical ($v$) displacement components vary linearly with their corresponding coordinates, consistent with a relatively homogeneous state of deformation. As the strain level increases into the plateau regime, the horizontal displacement field ($u$) suggests inhomogeneous deformation, deviating from an ideal uniaxial loading condition. In contrast, the results for both $u$ and $v$ across the entire loading history in tension in \autoref{Fig:accu_disp}(b) indicate that the material undergoes more uniform uniaxial deformation in tension compared to compression.

\begin{figure}[!t]
  \centering\includegraphics[width=1\linewidth]{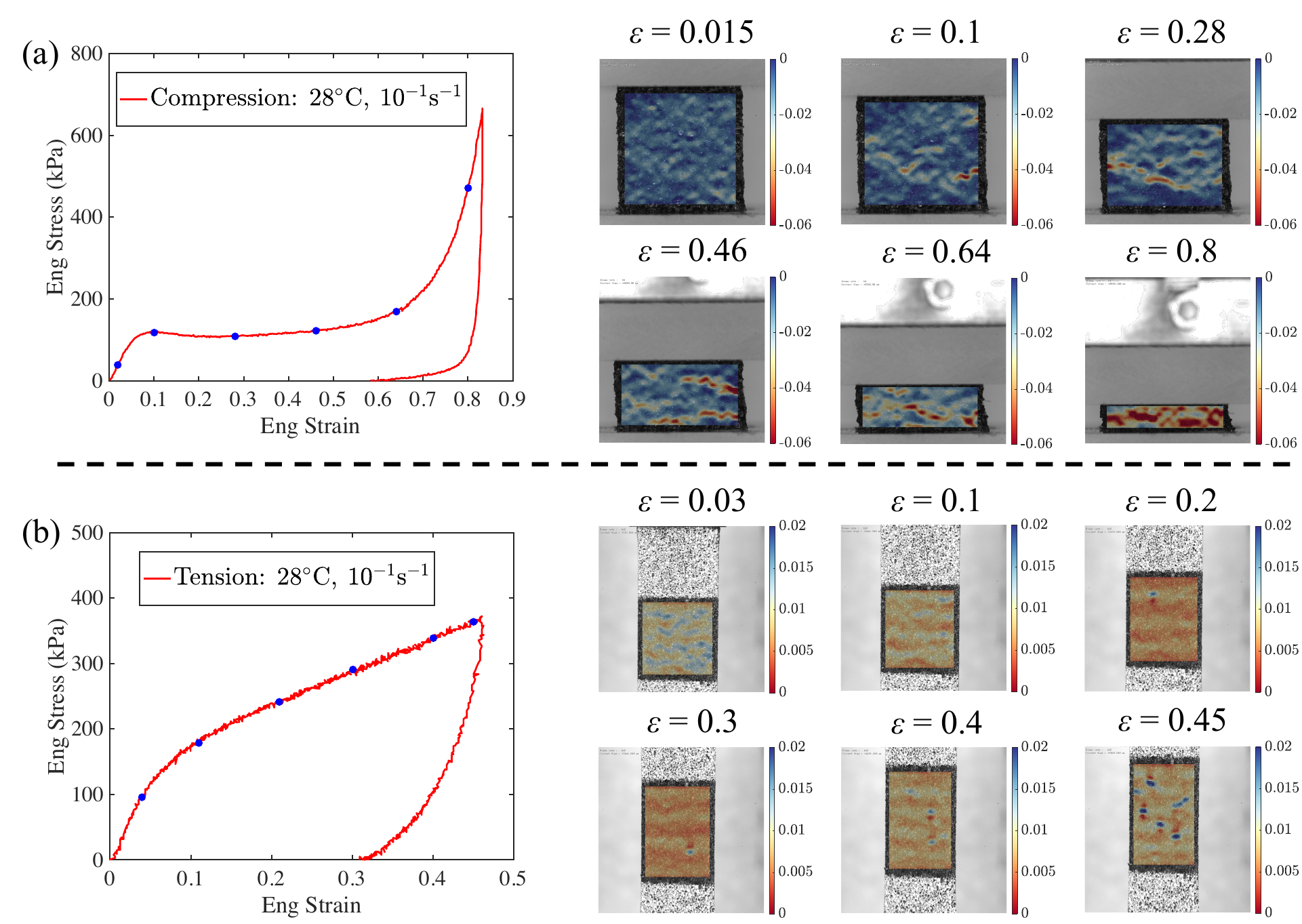}
\caption{Representative stress--strain responses, which are the same as those shown in \autoref{Fig:accu_disp}, along with incremental axial strain distributions from DIC for (a) compression and (b) tension experiments conducted at a temperature of $28\,^\circ$C and an engineering strain rate of $10^{-1}$~s$^{-1}$. The incremental strain fields are displayed at six distinct circular points (blue) along the stress--strain curves at progressively increasing engineering strain values. Under compression, strain localization bands are visible on the sample surface as horizontal regions of large compressive strain increment (bright red), with a global axial engineering strain increment of $0.01$ for the DIC measurements.}
\label{Fig:heterogeneity_DIC}
\end{figure}

Due to the porous microstructure of the foam, deformation can be highly heterogeneous, particularly in compression compared with uniaxial tension. To further highlight these differences, \autoref{Fig:heterogeneity_DIC} presents the spatial distributions of the axial incremental engineering strain (along the vertical loading direction) for (a) compression and (b) tension at selected strain levels along each stress--strain curve. The circular markers (blue) on the stress--strain curves indicate the image frames shown on the right at an engineering strain rate of $10^{-1}$~s$^{-1}$ and a temperature of $28\,^\circ$C. For the DIC analysis, 84 and 47 consecutive image increments were analyzed over the loading segment in compression and tension, respectively, corresponding to an average global engineering axial strain increment of approximately $0.01$ per frame. The incremental strain contours were obtained by computing the axial strain change between two consecutive frames (current frame referenced to the previous frame), which enhances the visualization of strain localization over each $\approx0.01$ global axial engineering strain increment.

In \autoref{Fig:heterogeneity_DIC}(a), the stress initially increases with strain during loading, with a relatively homogeneous axial strain field observed at a strain of 0.015. The primary deformation mechanisms are gradual ligament bending and void compaction. Beyond the initial loading regime, the stress response transitions to the plateau regime around an engineering strain of 0.1, for which strain localization can be observed in the corresponding incremental strain contours from DIC, e.g., a compaction band that forms along the right side of the specimen. At larger global strains, horizontal compaction bands develop at various locations on the sample surface, highlighting the heterogeneous nature of the deformation. These bands align horizontally, deviating from the $\approx45^\circ$ bands observed for shear-driven localization in uniaxial compression, indicating that the deformation of the foam is dominated by volumetric compaction driven by the compressive normal stress. \autoref{Fig:heterogeneity_DIC}(a) also shows that the maximum compressive strain increments from DIC can exceed 0.06, which is much higher than the global strain increment of approximately 0.01. During the plateau regime, the engineering stress remains nearly constant until an engineering strain magnitude of about 0.6, at which the transition to densification begins. The onset of densification is marked by an increase in stress, as shown in \autoref{Fig:heterogeneity_DIC}(a). At this stage, the foam material becomes significantly stiffer as adjacent cell walls make contact. The foam sample is compressed to an axial strain of approximately 0.8 before unloading starts at the same engineering strain rate. During unloading, stress rapidly decreases initially, followed by a transition point where the rate of stress decrease slows. Once the stress magnitude decreases to zero, free recovery of the specimen occurs at zero stress. We observe that given enough time, all strain is recovered, and there is no permanent set for the current foam material. \autoref{Fig:heterogeneity_DIC}(b) presents the stress--strain responses and incremental strain distributions at various strain levels marked by blue dots on the uniaxial tension curve. Compared to compression, the incremental strain distributions are more homogeneous in tension, with incremental strain values across most regions being around 0.01, consistent with the global strain increment. The maximum strain increment observed is approximately 0.02 for the last frame during loading, indicating minimal deformation heterogeneity in tension. 

\begin{figure}[!t]  \centering\includegraphics[width=0.48\linewidth]{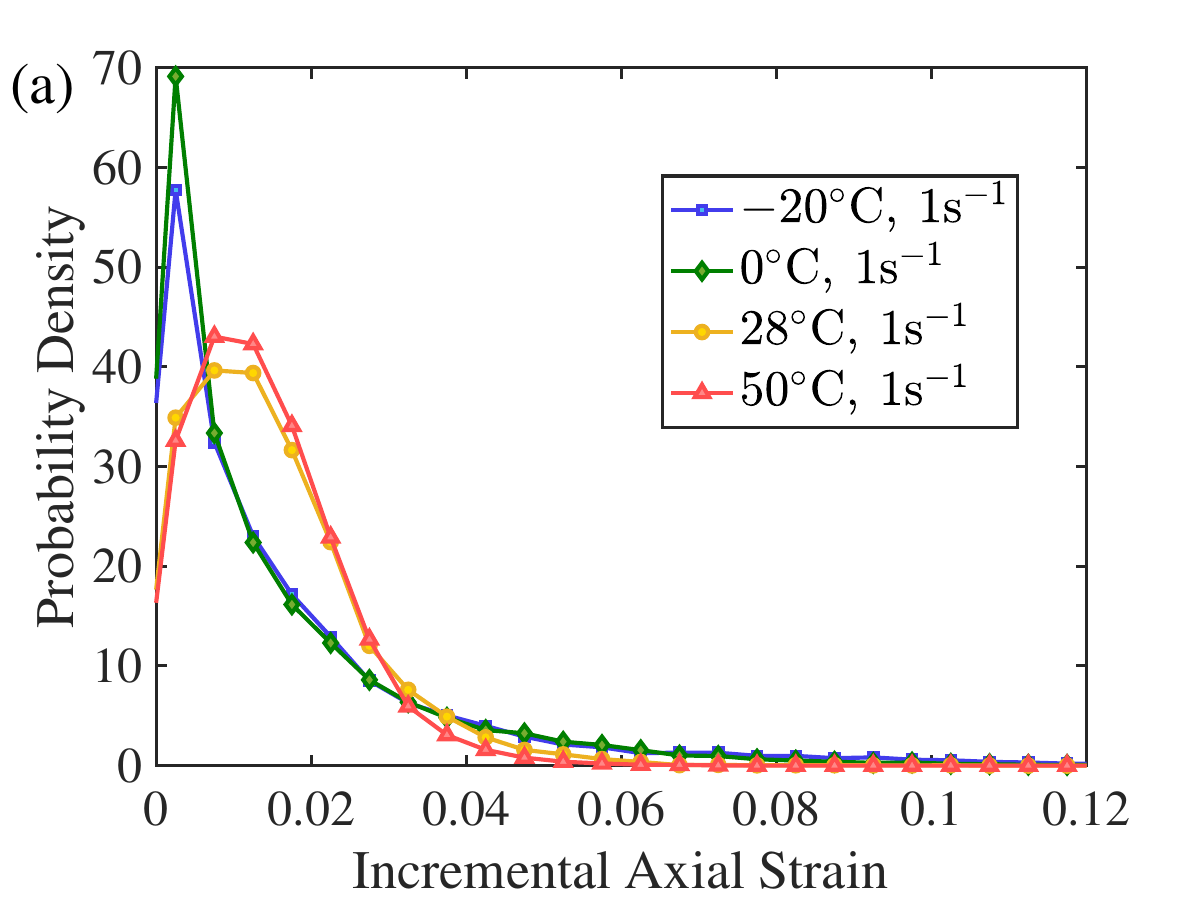}
  \centering\includegraphics[width=0.48\linewidth]{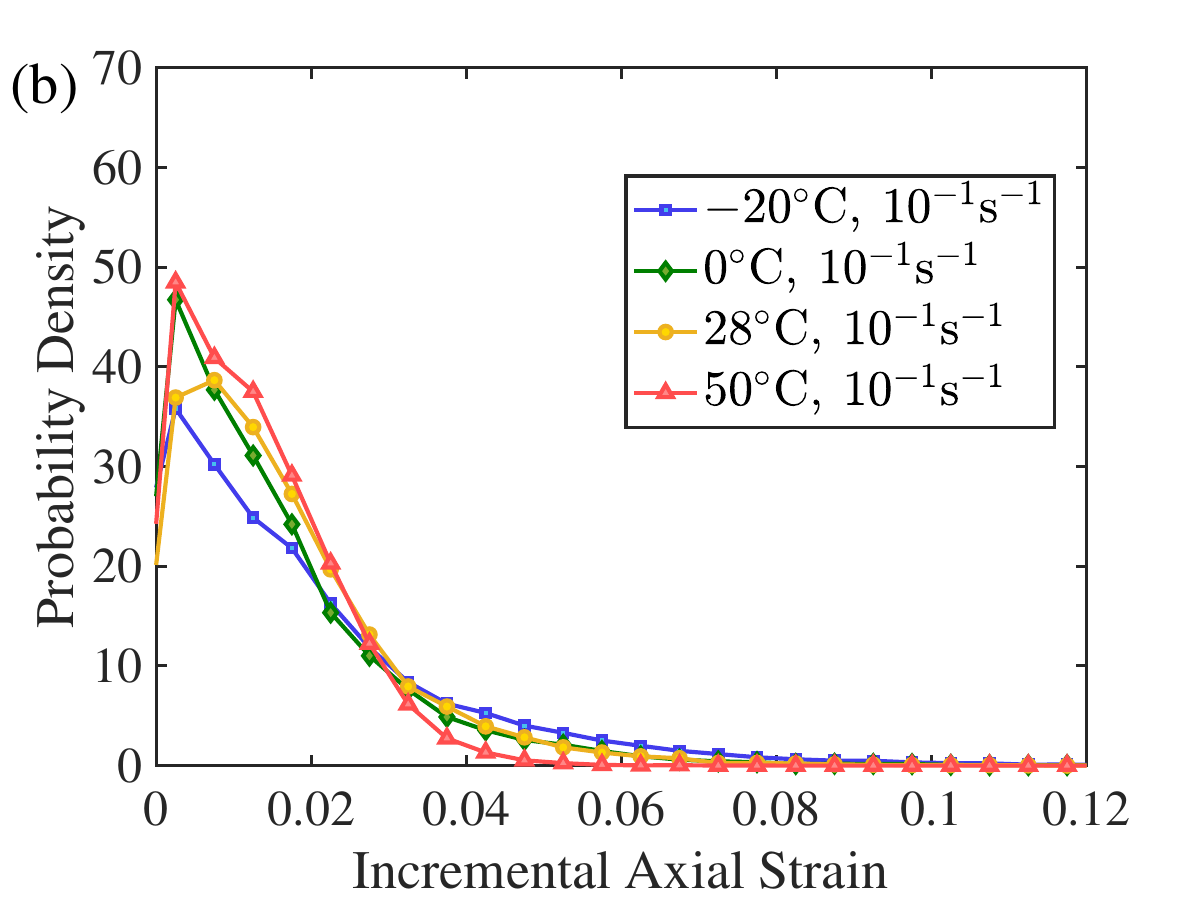}
  \centering\includegraphics[width=0.48\linewidth]{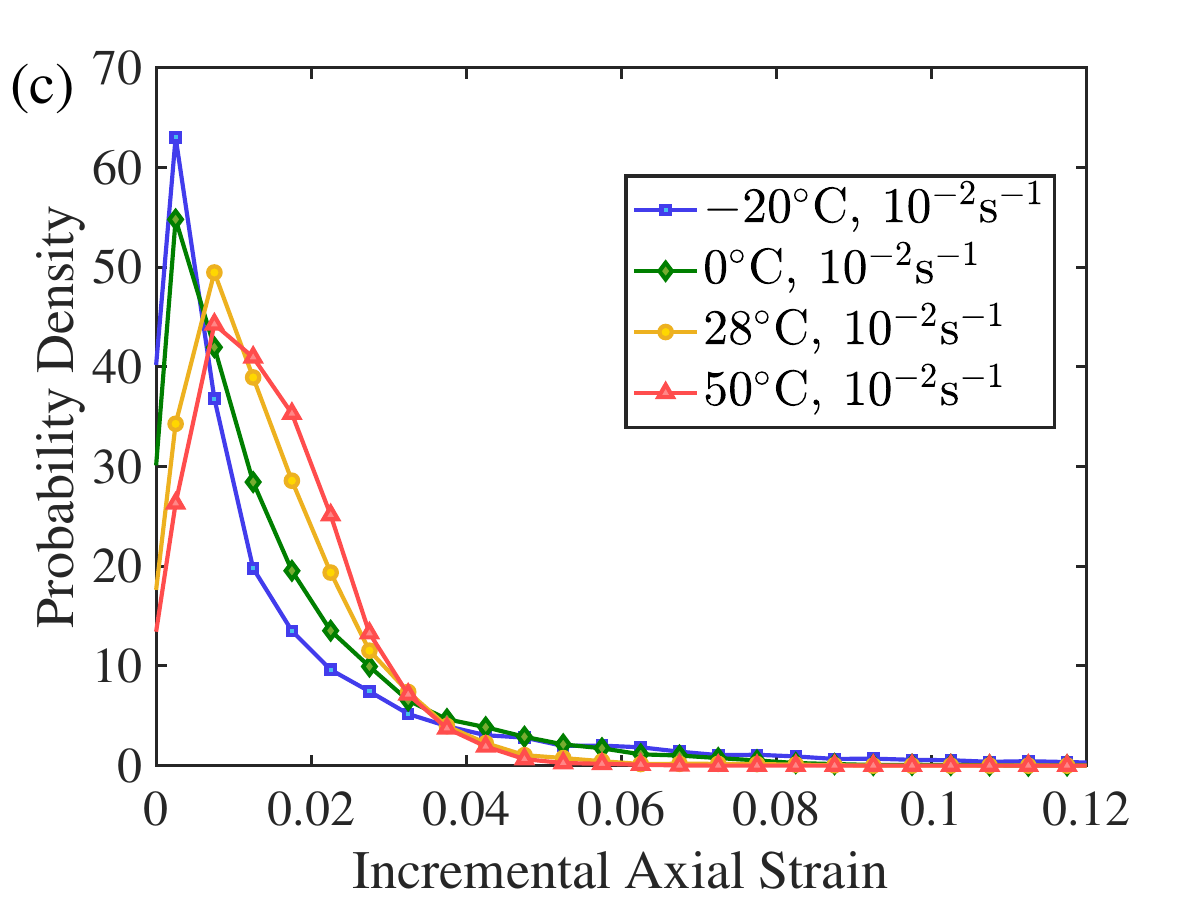}
  \centering\includegraphics[width=0.48\linewidth]{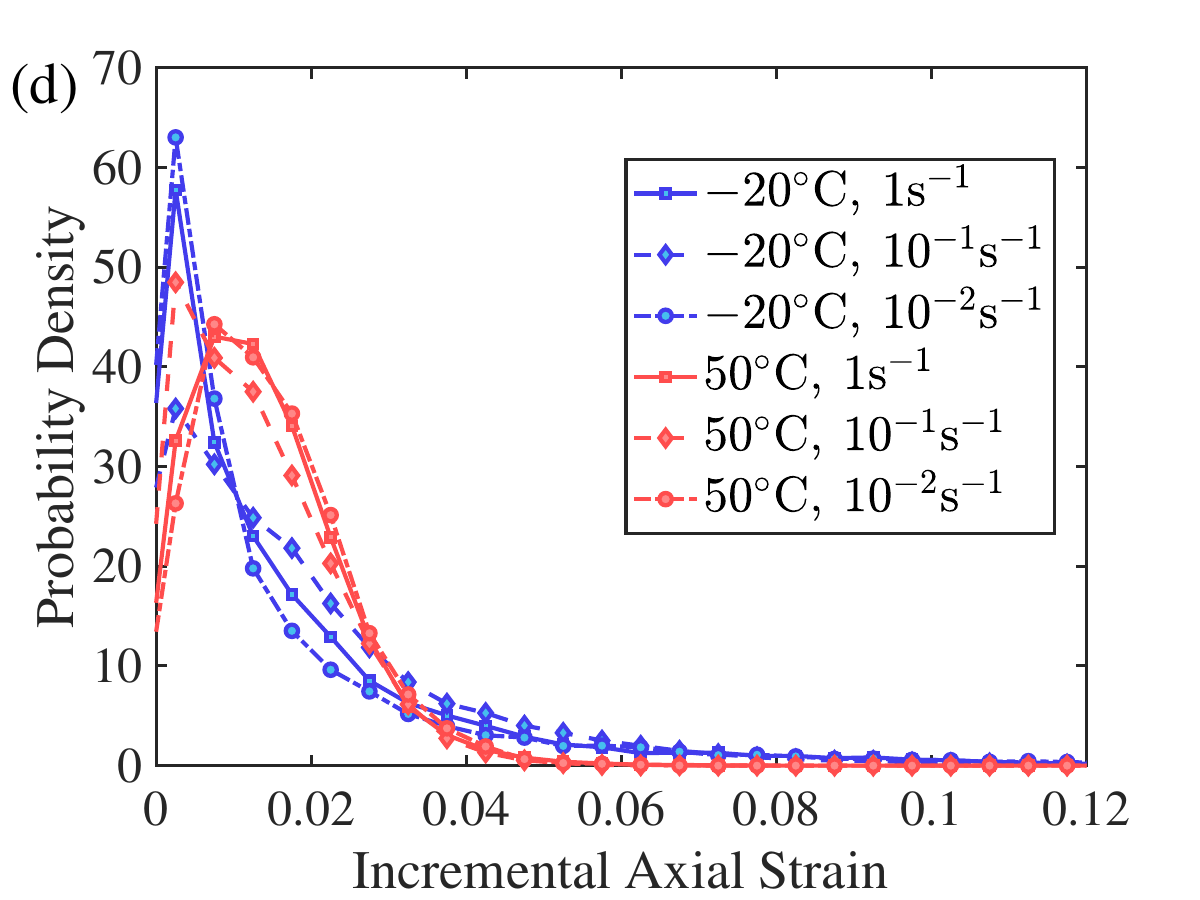}
\caption{Probability density distributions of axial strain increments from DIC in the plateau regime in compression at engineering strain rates of (a) 1~s$^{-1}$, (b) $10^{-1}$~s$^{-1}$, and (c) $10^{-2}$~s$^{-1}$. (d) Comparison of axial strain increment probability distributions at two temperatures across various strain rates. In (d), solid, dashed, and dash-dot lines correspond to strain rates of $1$~s$^{-1}$, $10^{-1}$~s$^{-1}$, and $10^{-2}$~s$^{-1}$, and dark blue and red correspond to $-20\,^\circ$C and $50\,^\circ$C, respectively. Note that the nominal applied axial strain increment for the DIC measurements is $0.01$.} 
\label{fig:PDF}
\end{figure}

% To quantify deformation heterogeneity under compression across different temperatures and loading rates, \autoref{fig:PDF}(a)--(c) shows the probability density distributions of the incremental axial engineering strain in the plateau regime for the strain rates of $1$~s$^{-1}$, $10^{-1}$~s$^{-1}$, and $10^{-2}$~s$^{-1}$, respectively.  The plateau regime is defined here as a macroscopic compressive axial strain range of $0.1$ to $0.6$. To generate the distributions, the incremental axial strain fields were collected from four DIC increments per strain-rate and temperature condition. Those four strain increments were extracted at macroscopic compressive engineering strains of $0.2$, $0.3$, $0.4$, and $0.5$. For these four strain levels, the spatial resolutions of the DIC regions were $[100,80]$ pixels, $[100,70]$ pixels, $[100,60]$ pixels, and $[100,50]$ pixels (horizontal $\times$ vertical), respectively. In total, there were approximately $2.6\times10^{4}$ incremental axial strain values for each distribution. 

We recently developed a technique to provide a robust, quantitative strain localization magnitude metric \citep{tao_large-deformation_2026}. For this work the deformation heterogeneity is similarly quantified under compression across different temperatures and loading rates using the statistical distribution of the local incremental axial strain measured by DIC. Because the DIC analysis was performed in incremental mode, with each image correlated to the preceding one, the $\partial v/\partial y$ component of the measured displacement gradient at each grid point is the local axial engineering strain increment accumulated over one image interval, i.e., over a global axial engineering strain increment of approximately $0.01$. For a homogeneously deforming specimen, these local increments would all be close to the global increment, giving a narrow distribution centered at $0.01$; strain localization instead transfers deformation into a small fraction of the specimen, producing a distribution with a heavy tail toward large increments. For each strain-rate and temperature condition, the incremental axial strain fields were extracted from one representative test at four frames corresponding to global compressive engineering strains of $0.2$, $0.3$, $0.4$, and $0.5$, which span the plateau regime. The DIC grids at these four strain levels contained $100\times80$, $100\times70$, $100\times60$, and $100\times50$ points (horizontal $\times$ vertical), so that approximately $2.6\times10^{4}$ local strain increments were pooled for each condition. The pooled values were binned with a fixed bin width of $0.005$ and normalized by the total number of values and the bin width, so that each curve in \autoref{fig:PDF} is a probability density that integrates to unity with curves connecting the bin centers. \autoref{fig:PDF}(a)--(c) show the resulting distributions for the strain rates of $1$~s$^{-1}$, $10^{-1}$~s$^{-1}$, and $10^{-2}$~s$^{-1}$, respectively.

% The distributions of axial strain increments at low temperatures (-20$^\circ$C and 0$^\circ$C) differ significantly from those at higher temperatures. Specifically, the probability density of axial strain increments is higher for the low-temperature conditions when the axial strain is above $\sim$0.03, indicating that deformation is more heterogeneous at lower temperatures. The high temperature (28$^\circ$C and 50$^\circ$C) distributions have a wider distributions with the peak slightly above 1\%. 
% \autoref{fig:PDF}(d) compares the axial strain distributions obtained from DIC at three different loading rates for temperatures of -20$^\circ$C and 50$^\circ$C, showing no significant strain-rate effect on the distributions. This suggests that deformation heterogeneity is not dependent on the loading rate. The distributions in \autoref{fig:PDF} indicates that there is a transition temperature where the deformation behavior of foam dramatically changes from a more homogeneous mode to a heterogeneous mode.

The distributions of axial strain increments at low temperatures ($-20\,^\circ$C and $0\,^\circ$C) exhibit more pronounced high-strain tails than those at higher temperatures. In particular, for axial strain increments exceeding approximately 0.03, the probability density is higher under low-temperature conditions, indicating more pronounced deformation heterogeneity during plateau-regime compression. By contrast, the high-temperature cases ($28\,^\circ$C and $50\,^\circ$C) show distributions concentrated closer to the nominal global strain increment of 0.01, consistent with more spatially distributed deformation. \autoref{fig:PDF}(d) compares the axial strain increment distributions obtained from DIC at three loading rates for temperatures of $-20\,^\circ$C and $50\,^\circ$C. The distributions show no significant dependence on loading rate, suggesting that deformation heterogeneity is primarily temperature-dependent within the range examined. Overall, the distributions in \autoref{fig:PDF} indicate the presence of a transition temperature at which the deformation behavior of the foam changes substantially from a relatively homogeneous mode to a more heterogeneous mode.

\subsection{Uniaxial, large-deformation compression results}\label{Exp_results:constitutive_compression}

\begin{figure}[!t]
  \centering\includegraphics[width=0.325\textwidth]{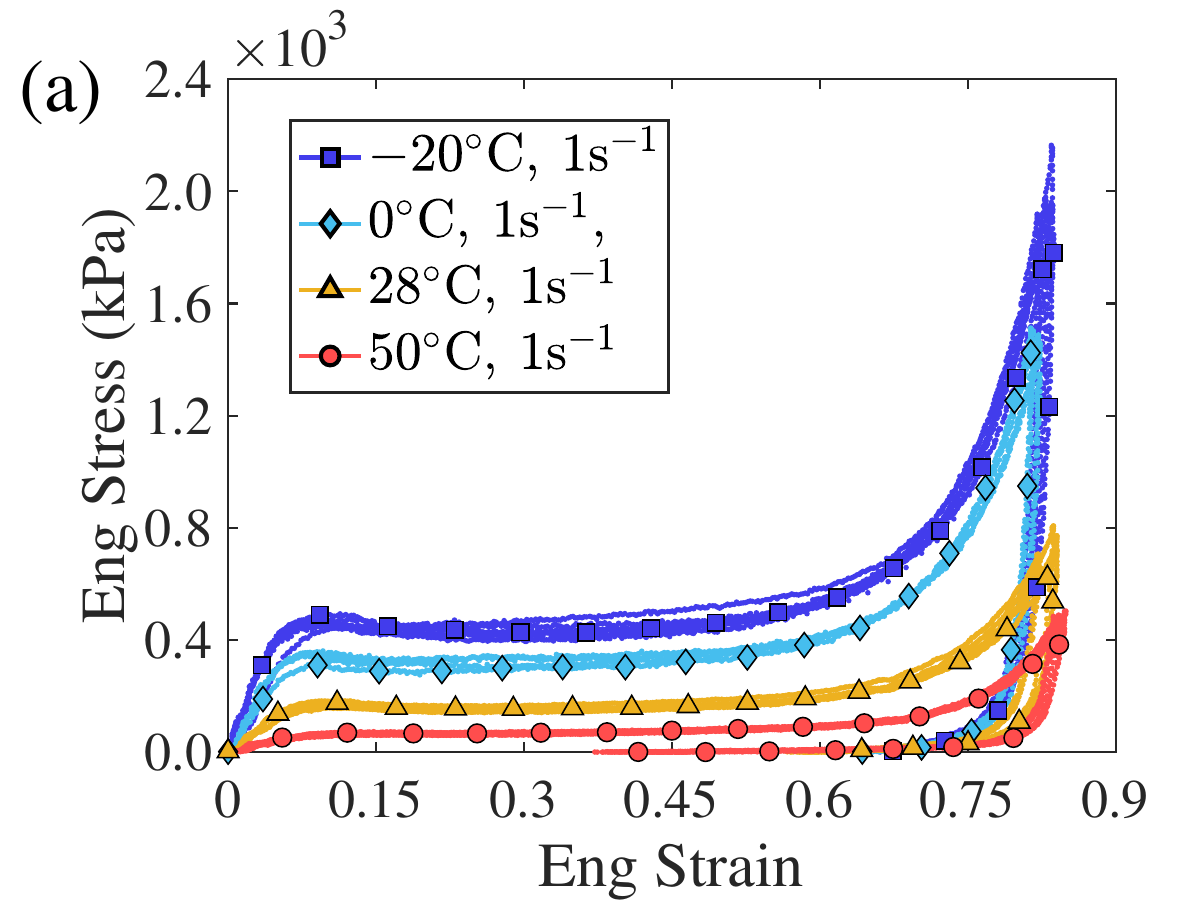}
  \centering\includegraphics[width=0.325\textwidth]{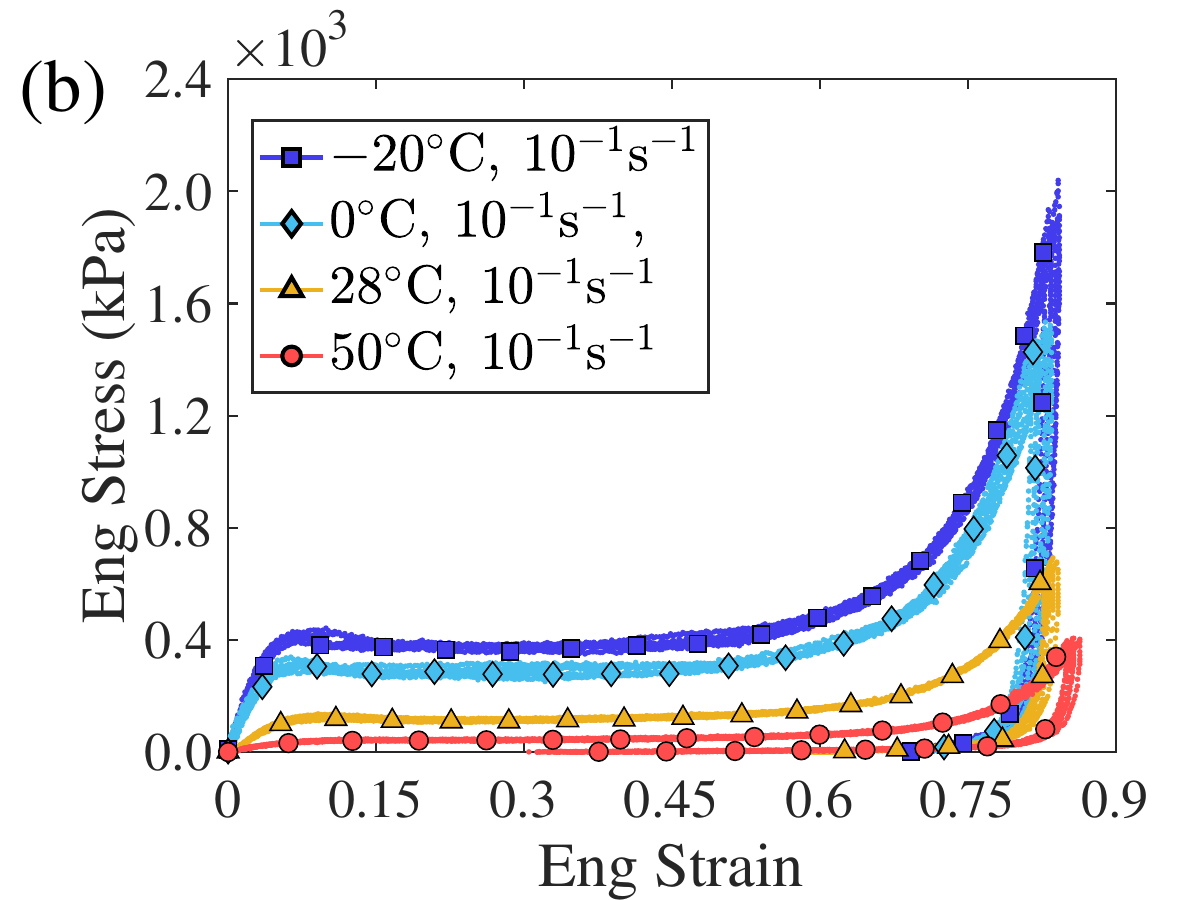}
  \centering\includegraphics[width=0.325\textwidth]{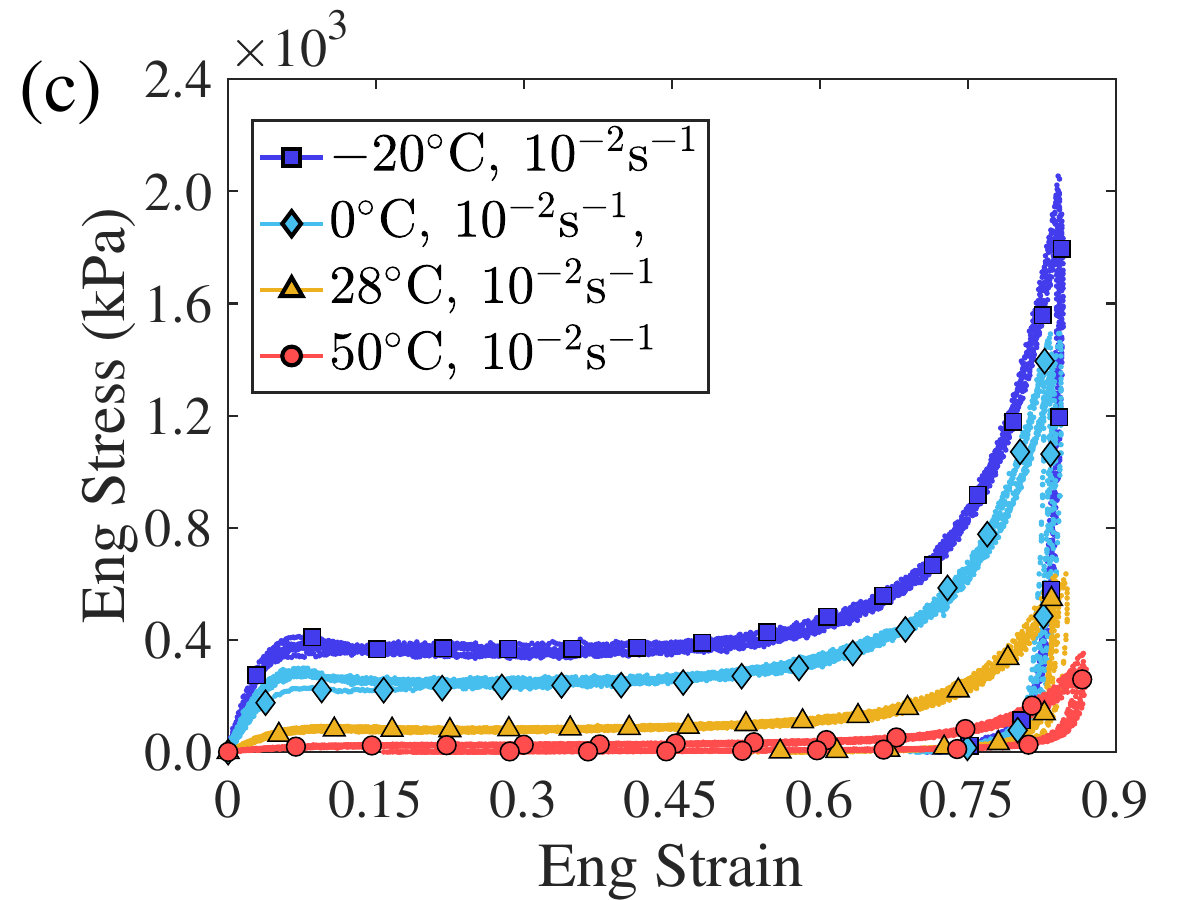}
\caption{Compression stress--strain responses of the foam material at various temperatures and engineering strain rates of (a) 1~s$^{-1}$, (b) $10^{-1}$~s$^{-1}$, and (c) $10^{-2}$~s$^{-1}$. Temperatures of $-20\,^\circ$C, $0\,^\circ$C, $28\,^\circ$C, and $50\,^\circ$C are shown in dark blue, light blue, yellow, and red, respectively. For each condition, one representative repetition is additionally marked with squares ($-20\,^\circ$C), diamonds ($0\,^\circ$C), triangles ($28\,^\circ$C), or circles ($50\,^\circ$C).}
\label{fig:Compression_stress_strain}
\end{figure}

% The constitutive response of elastomeric foam materials is highly nonlinear and depends on both strain rate and temperature. 
The compression stress--strain responses of the current foam material are shown in \autoref{fig:Compression_stress_strain} at strain rates of (a) 1~s$^{-1}$, (b) $10^{-1}$~s$^{-1}$, and (c) $10^{-2}$~s$^{-1}$. Compression stress--strain curves from all experiments are presented in \autoref{fig:Compression_stress_strain}, showing good repeatability in both loading and unloading across three experiments for each strain rate and temperature combination using different specimens. During loading, the stress--strain curves exhibit a similar profile with three distinct regimes: initial increase, plateau, and densification. The onset strains for both the plateau and the densification regimes are slightly smaller at lower temperatures compared to higher temperatures. 
The foam material exhibits a higher stress level at lower temperatures, particularly at $-20\,^\circ$C, than at or above ambient. Additionally, the slope of the initial loading regime increases with decreasing temperature, indicating a temperature-dependent stiffening. A stress drop near the transition from the initial regime to the plateau suggests cell membrane collapse and wall buckling, which is more pronounced at lower temperatures. The deformation also becomes more heterogeneous at low temperatures with the appearance of localization bands. In the plateau regime, the stress remains nearly constant with a slight increase observed at $50\,^\circ$C (red curves). This stress-stiffening behavior in the plateau is temperature-dependent and may be linked to reduced deformation heterogeneity at higher temperatures. During the densification stage, the stress--strain curves increase more rapidly as the loading temperature decreases. %Although the densification regime exhibits higher stress and greater energy dissipation potential along the compression curve, the plateau region is preferred for impact protection applications of these materials due to their desirable compliance.

The constitutive response of the material is also rate-dependent. By comparing curves of the same color across \autoref{fig:Compression_stress_strain}(a)--(c), we observe that a higher strain rate produces higher stresses at all temperatures, indicating positive strain-rate sensitivity, consistent with the rate--temperature equivalence expected from time--temperature superposition. 
This rate effect becomes more pronounced at elevated temperatures. In contrast, the stress increase associated with strain rate is less evident at lower temperatures, especially at $-20\,^\circ$C. For example, the plateau stresses at $-20\,^\circ$C (dark blue curves) in \autoref{fig:Compression_stress_strain}(a) and (b), which correspond to strain rates of 1~s$^{-1}$ and $10^{-1}$~s$^{-1}$, are nearly identical. These observations suggest that the strain rate sensitivity of the material is temperature-dependent.

Another important aspect is the unloading behavior, as it is associated with the ability of the material to viscoelastically dissipate energy during a complete loading cycle. At low temperatures ($-20\,^\circ$C and $0\,^\circ$C), the unloading curves exhibit a faster drop in stress compared to those at higher temperatures. Samples compressed at lower temperatures exhibit very slow recovery. In contrast, kinematic recovery is more pronounced at higher temperatures, especially at $50\,^\circ$C. At elevated temperatures, the recovery rate can keep up with the unloading speed, resulting in a gradual and extended stress decrease during unloading, as observed at $50\,^\circ$C (red curves) in \autoref{fig:Compression_stress_strain}(b) and (c). 
Our experimental observations for the foam material align with findings from the literature on similar foams, with the ALDIC hybrid local/global approach offering high resolution and enforcement of local kinematic admissibility when capturing full-field deformation \citep{morrison_temperature_2024,landauer_q-factor-based_2018, jin_full_field_2007}. The heterogeneous deformation of the porous foam material, combined with the nonlinear unloading behavior characterized by both rapid and gradual stress decreases, poses substantial challenges in developing an accurate constitutive model for this material.

\subsection{Uniaxial, large-deformation tension results}\label{Exp_results:constitutive_tension}

\begin{figure}[!t]
  \centering\includegraphics[width=0.325\linewidth]{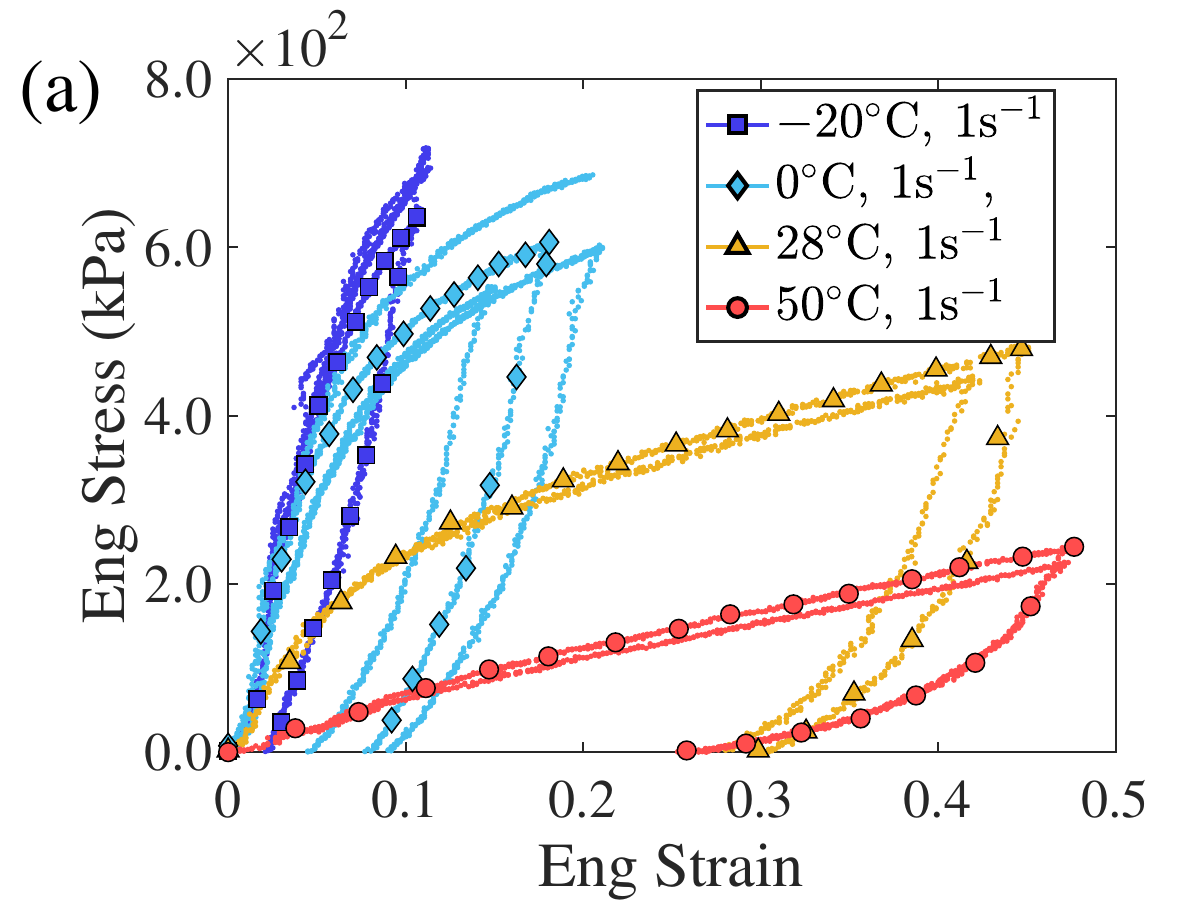}
  \centering\includegraphics[width=0.325\linewidth]{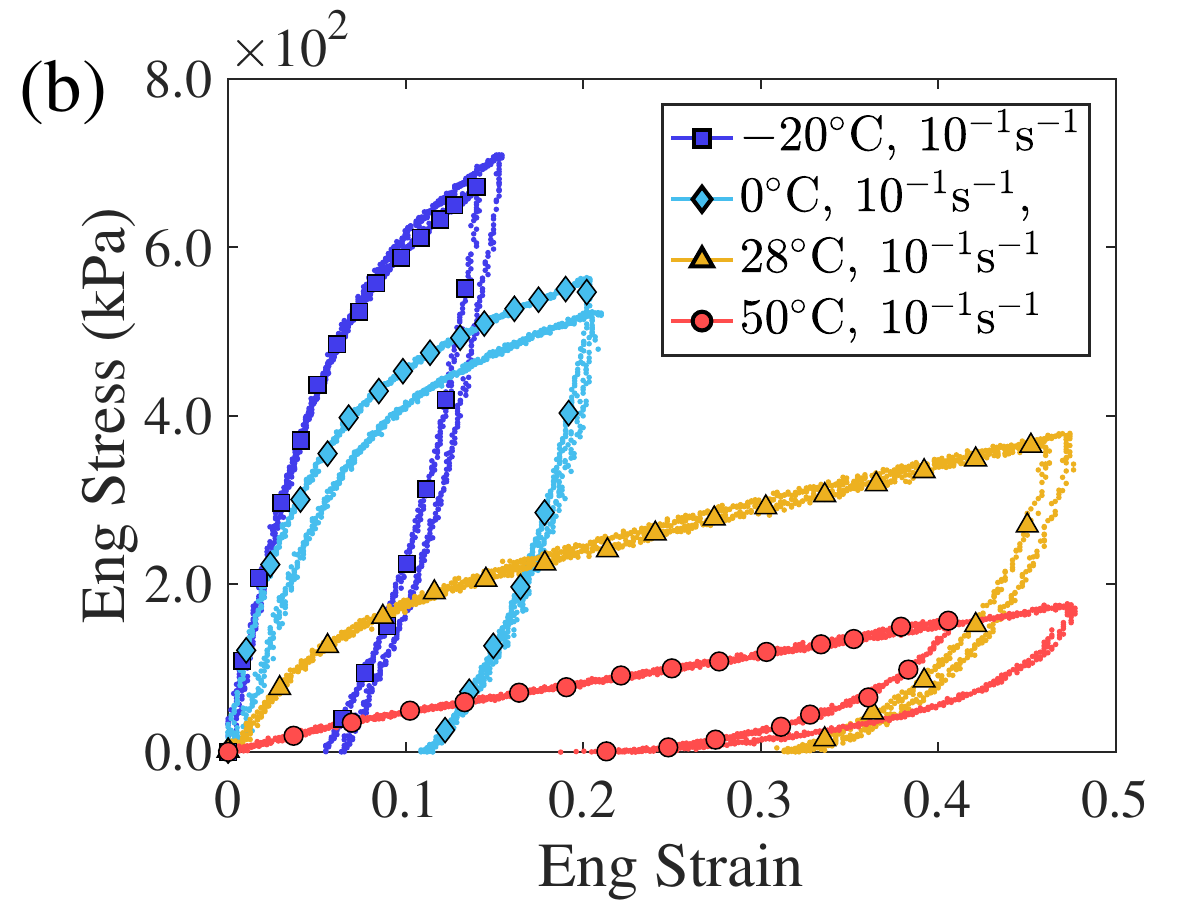}
  \centering\includegraphics[width=0.325\linewidth]{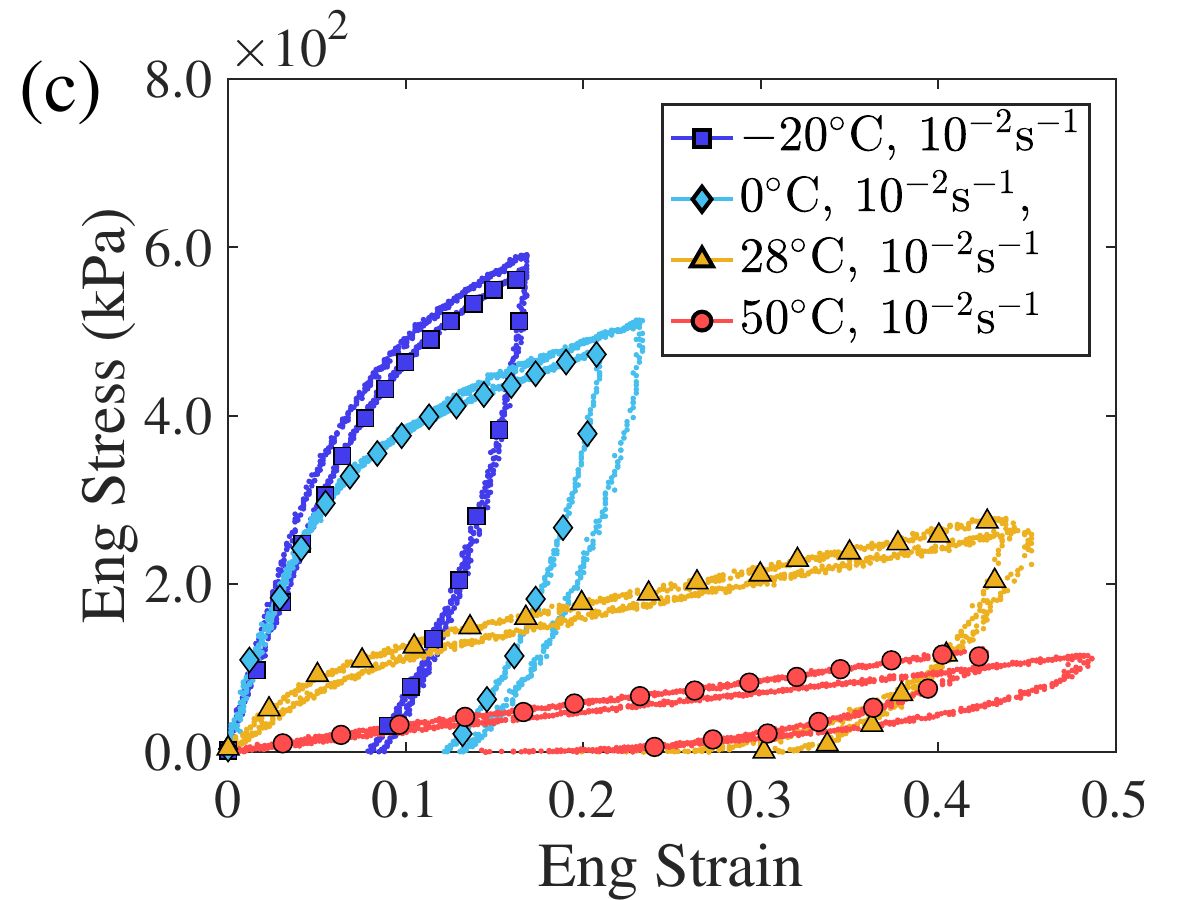}
\caption{Tension stress--strain responses of the foam material at various temperatures and engineering strain rates of (a) $1$~s$^{-1}$, (b) $10^{-1}$~s$^{-1}$, and (c) $10^{-2}$~s$^{-1}$. Dark blue, light blue, yellow, and red denote $-20\,^\circ$C, $0\,^\circ$C, $28\,^\circ$C, and $50\,^\circ$C, respectively, and one representative repetition at each temperature is marked with squares, diamonds, triangles, or circles in the same order.}
\label{fig:Tension_stress_strain}
\end{figure}

Uniaxial tensile tests were conducted at the same temperatures and engineering strain rates as the compression experiments. The tensile stress--strain responses are shown in \autoref{fig:Tension_stress_strain} for strain rates of (a) 1~s$^{-1}$, (b) $10^{-1}$~s$^{-1}$, and (c) $10^{-2}$~s$^{-1}$. The results show good consistency across repetitions of tension experiments at each temperature and strain rate. Compared to the compression tests, the tensile stress--strain curves exhibit less nonlinearity, primarily because the dominant mechanism in tension is cell-wall stretching, which is more spatially uniform than the localized ligament buckling and collapse in compression. The tensile response is also strongly temperature-dependent with higher stresses observed at lower temperatures for all strain rates. The loading region of the $50\,^\circ$C response (red curves) is notably linear, particularly at the $10^{-2}$~s$^{-1}$ strain rate, as seen in \autoref{fig:Tension_stress_strain}(c). 
A noticeable turning point is observed in the tensile stress--strain curves at $28\,^\circ$C, where the slope gradually decreases. This behavior becomes increasingly evident at $0\,^\circ$C and $-20\,^\circ$C. The occurrence of this turning point may be attributed to two possible mechanisms: (1) the viscoelastic response of the polymeric matrix and (2) damage to the micro-cellular structure during stretching, particularly at lower temperatures. Synchronized imaging during tensile testing at $-20\,^\circ$C confirmed the presence of crack openings on the sample surface. We controlled our experiments such that the maximum strain reached at $-20\,^\circ$C (dark blue curves) in \autoref{fig:Tension_stress_strain} corresponds to the near-failure strain, which occurs shortly after the turning point. In contrast, no sample failure was observed during tensile testing at $28\,^\circ$C or $50\,^\circ$C, indicating that the foam material becomes increasingly brittle as the temperature decreases. 
% The failure strain at low temperatures also exhibits rate dependence, with lower failure strains observed at higher loading rates.

The tensile stress is also strain-rate dependent. At the two higher temperatures, $28\,^\circ$C and $50\,^\circ$C (yellow and red curves in \autoref{fig:Tension_stress_strain}), we observe that the tensile stress clearly increases with increasing loading rate. At lower temperatures, however, this increase becomes less pronounced, indicating reduced strain-rate sensitivity. This temperature-dependent rate sensitivity is consistent with the trends observed in the compression tests. A comparison between \autoref{fig:Compression_stress_strain} and \autoref{fig:Tension_stress_strain} further reveals distinct differences in the shapes of the compressive and tensile stress--strain curves, highlighting the tension--compression asymmetry commonly observed in foam materials.

\subsection{Lateral deformation behavior}\label{Exp_results:lateral}

% We have examined the stress--strain responses from both tension and compression experiments. The lateral deformation behavior of the foam material is shown in \autoref{fig:poisson}, with (a) representing compression and (b) representing tension. The effective Poisson's ratio was estimated from images captured during each test. 

\begin{figure}[!t]
  \centering\includegraphics[width=0.45\linewidth]{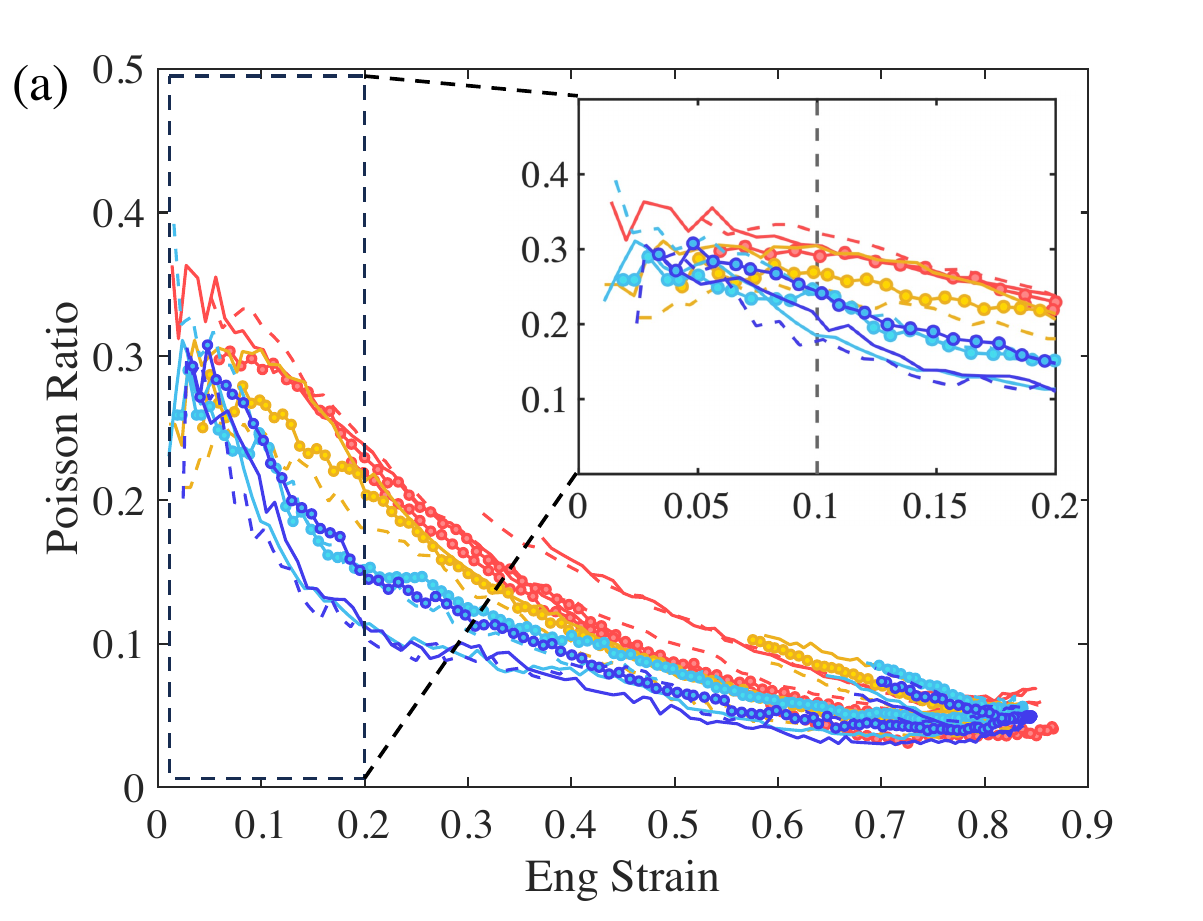}
  \centering\includegraphics[width=0.45\linewidth]{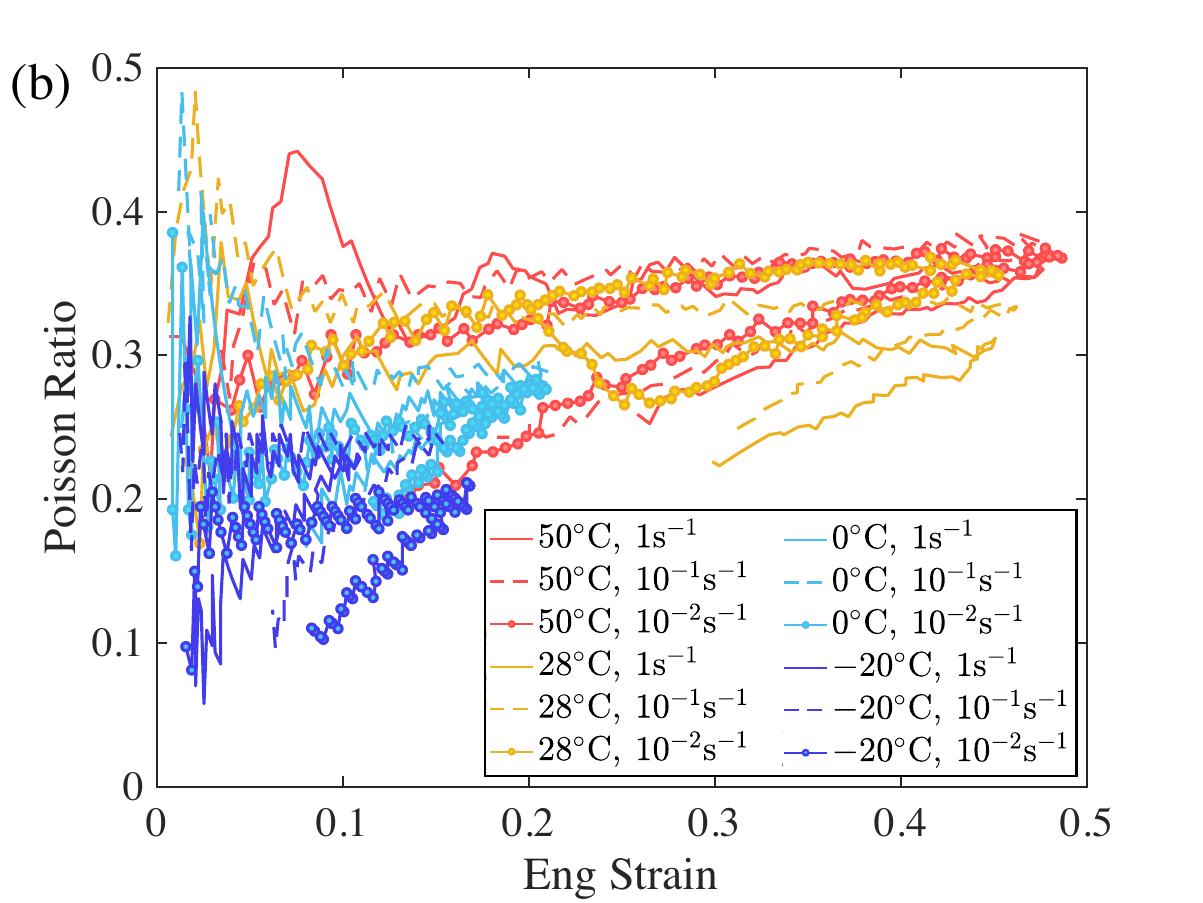}
\caption{Lateral deformation behavior of the foam material at various temperatures and strain rates for (a) compression and (b) tension. Solid lines, dashed lines, and lines with markers correspond to strain rates of 1~s$^{-1}$, $10^{-1}$~s$^{-1}$, and $10^{-2}$~s$^{-1}$, respectively. The colors red, yellow, blue, and dark blue correspond to temperatures of $50\,^\circ$C, $28\,^\circ$C,  $0\,^\circ$C, and $-20\,^\circ$C, respectively.}
\label{fig:poisson}
\end{figure}

The lateral deformation behavior of the foam is shown in \autoref{fig:poisson} for (a) compression and (b) tension. The effective Poisson's ratio was estimated from the ratio of the lateral engineering strain to the axial engineering strain, with both strain components obtained through image segmentation of the specimen boundaries. To mitigate the influence of boundary friction during compression, the lateral strain was evaluated only over the central region of the specimen, excluding the boundary regions near the loading platens. The red, yellow, blue, and dark blue curves correspond to temperatures of $50\,^\circ$C, $28\,^\circ$C, $0\,^\circ$C, and $-20\,^\circ$C, respectively, while the different line styles denote the three strain rates indicated in the legend. For the compression tests shown in \autoref{fig:poisson}(a), the effective Poisson's ratio decreases from approximately 0.3 to about 0.05 with increasing engineering axial strain. The inset in \autoref{fig:poisson}(a) highlights the transition from the initial loading regime to the plateau regime. In the initial regime, the effective Poisson's ratio remains roughly constant, whereas it begins to decrease after the transition point at an axial strain of approximately 0.1. The strain rate has only a minor influence on the evolution of the effective Poisson's ratio. In contrast, temperature has a more noticeable influence, as lower Poisson's ratio values are observed at lower temperatures than at higher temperatures. At large compressive axial strains, all curves in \autoref{fig:poisson}(a) converge toward a similar effective Poisson's ratio, suggesting that the lateral deformation response of the foam during densification is relatively insensitive to both temperature and strain rate. In addition, the effective Poisson's ratio during unloading is slightly higher than that during loading.

The effective Poisson's ratio under uniaxial tension is shown in \autoref{fig:poisson}(b), using the same color and line style notations as in \autoref{fig:poisson}(a). The effective Poisson's ratio remains relatively constant during tensile loading and exhibits little dependence on the applied strain, in contrast to the decreasing trend observed during compression. Fluctuations are observed during the initial stages of tensile loading, likely due to measurement scatter at small strains. At higher temperatures, i.e., $28\,^\circ$C and $50\,^\circ$C, the effective Poisson's ratio is approximately 0.35, whereas it decreases to about 0.2 at the lowest temperature of $-20\,^\circ$C. During unloading, the effective Poisson's ratio deviates from the loading path and exhibits slightly lower values, which may be attributed to viscoelastic effects during the transition from loading to unloading. The tensile Poisson's ratio shows minimal rate dependence, as indicated by the substantial overlap among the curves obtained at different strain rates in \autoref{fig:poisson}(b). 
% The observed tension--compression asymmetry in lateral deformation, together with its temperature dependence, provides valuable data for constitutive model calibration.

\subsection{Cyclic deformation results}\label{Exp_results:cyclic}

\begin{figure}[!t]  \centering\includegraphics[width=0.45\linewidth]{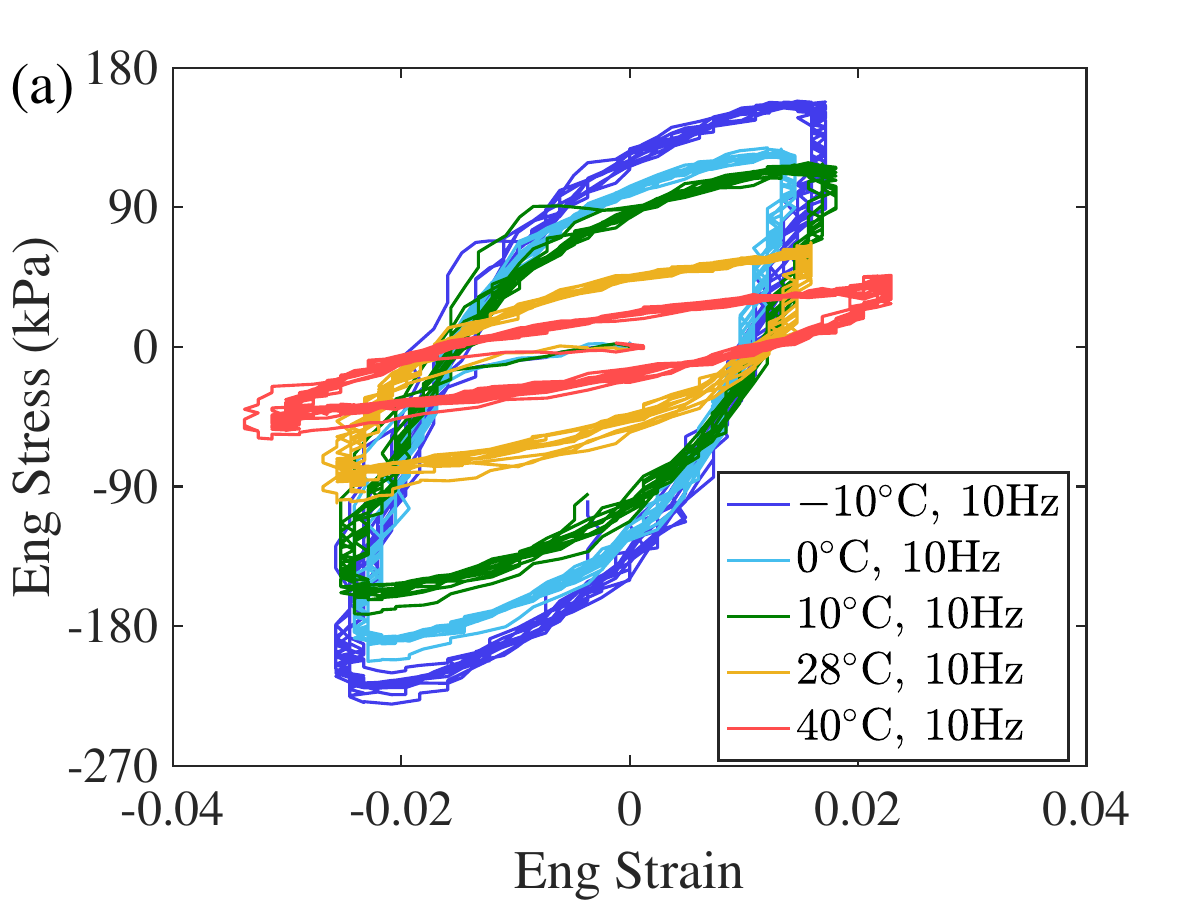}
  \centering\includegraphics[width=0.45\linewidth]{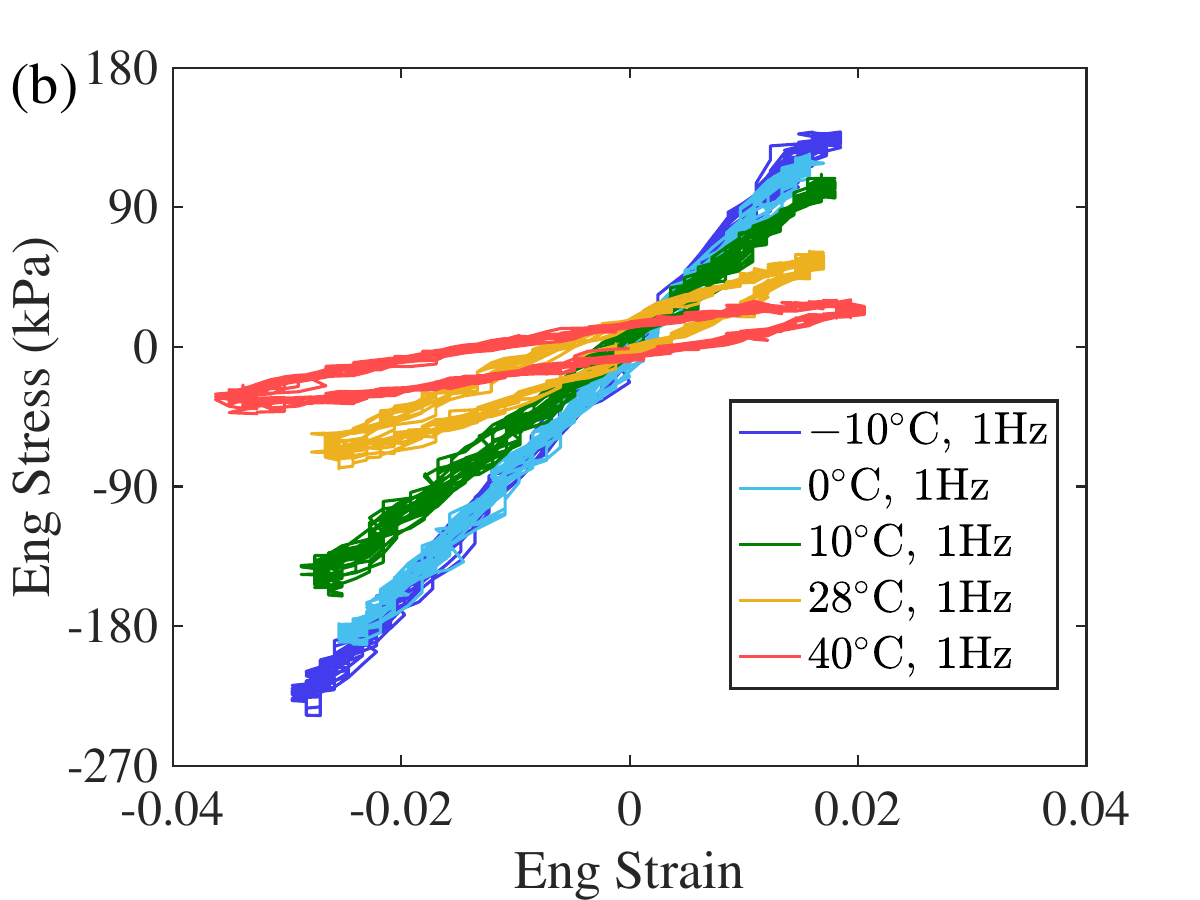}
  \centering\includegraphics[width=0.45\linewidth]{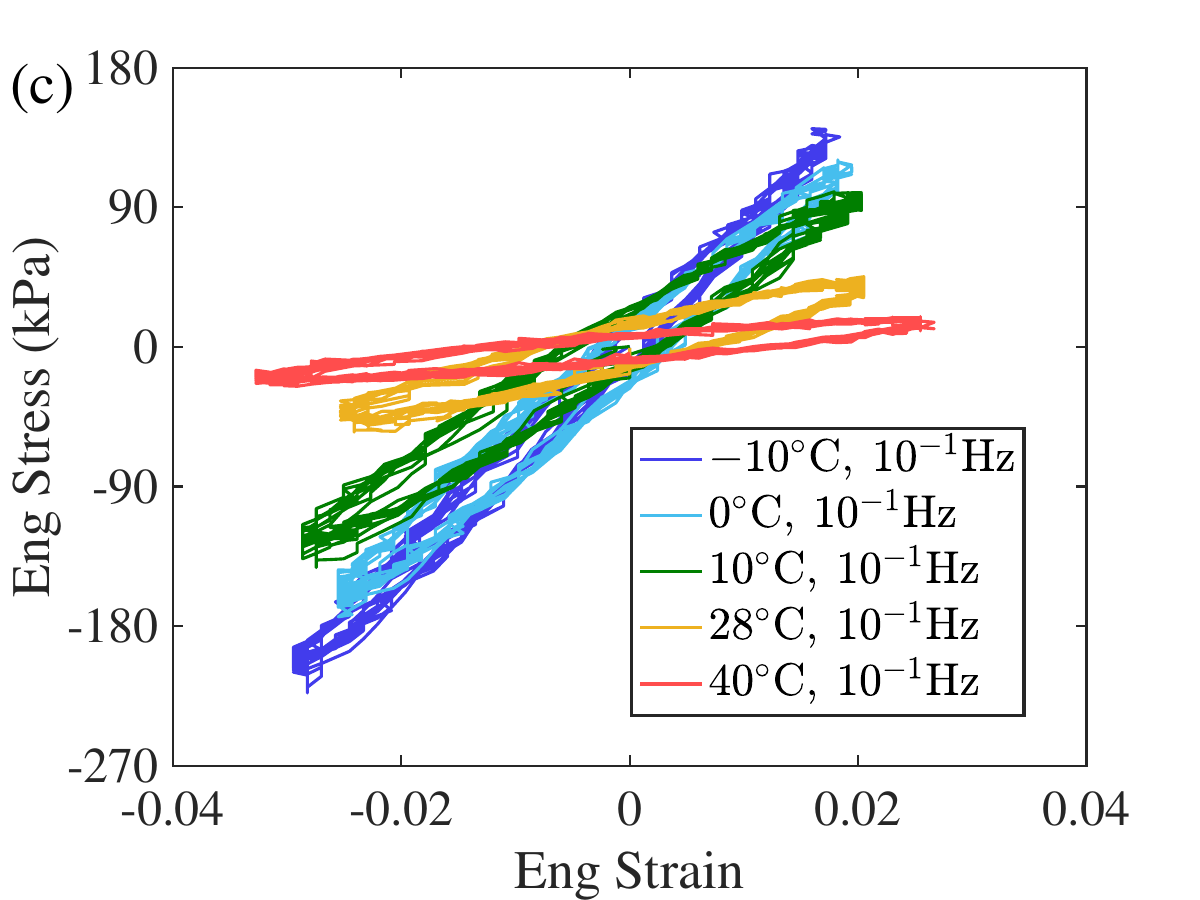}
  \centering\includegraphics[width=0.45\linewidth]{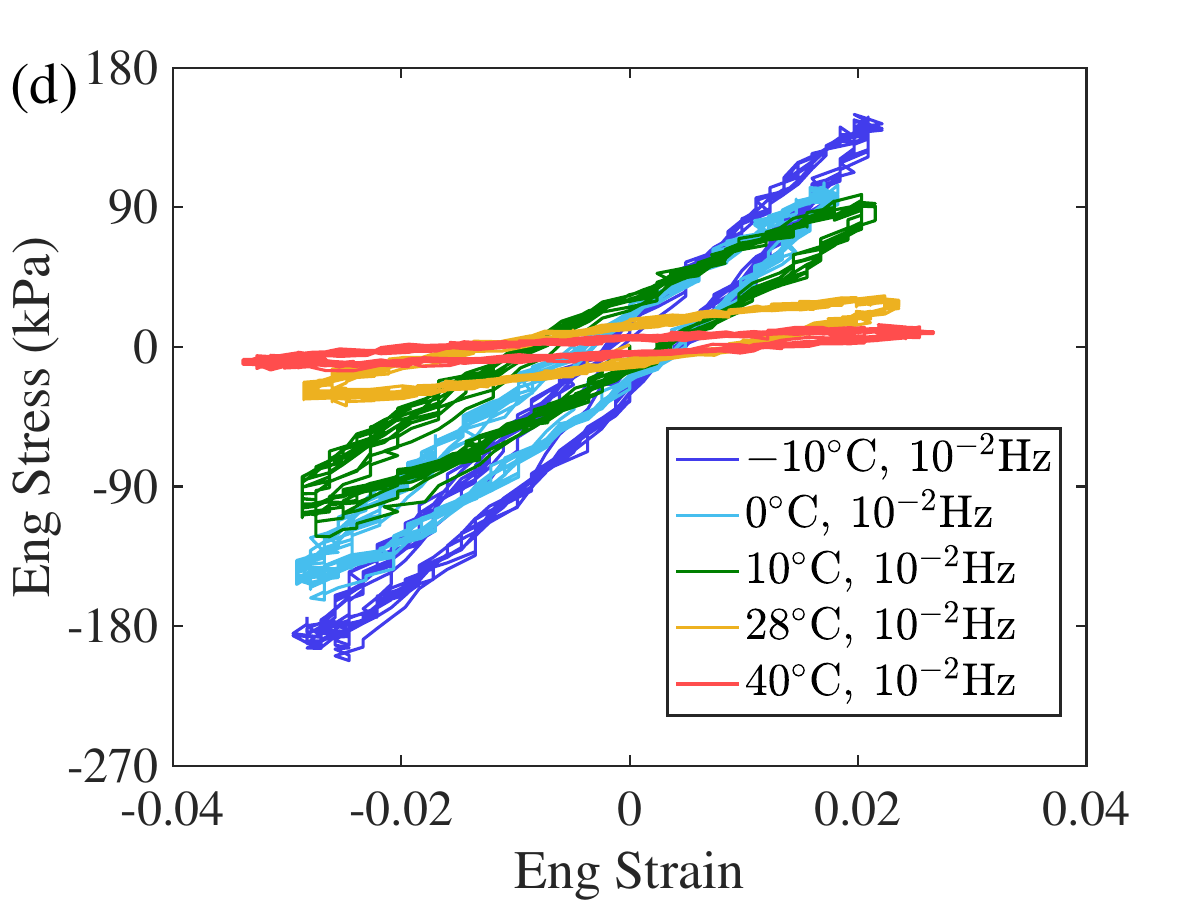}
\caption{Dynamic cyclic loading at small strain amplitude of approximately 0.02 at various temperatures and frequencies of (a) 10\,Hz, (b) 1\,Hz, (c) $10^{-1}$\,Hz, and (d) $10^{-2}$\,Hz. The colors dark blue, light blue, green, yellow, and red correspond to temperatures of $-10\,^\circ$C, $0\,^\circ$C, $10\,^\circ$C, $28\,^\circ$C, and $40\,^\circ$C, respectively.} 

\label{fig:Dynamic_cyclic_small}
\end{figure}

To characterize the cyclic response of the foam material, cyclic loading tests were performed at small strain amplitudes under different temperature and frequency conditions. In each test, a rectangular specimen was bonded to the upper and lower compression platens using adhesive, enabling both tensile and compressive deformation within a single cyclic loading experiment. The rectangular specimens had dimensions of $12.7\,\mathrm{mm}\times 12.7\,\mathrm{mm}\times 20\,\mathrm{mm}$, with the axial load applied along the $20\,\mathrm{mm}$ direction. The samples' elongated geometry along the axial direction helped to minimize the fixed boundary effect. The small-strain cyclic stress--strain responses are shown in \autoref{fig:Dynamic_cyclic_small} with cycling frequencies of (a) 10\,Hz, (b) 1\,Hz, (c) $10^{-1}$\,Hz, and (d) $10^{-2}$\,Hz. The axial engineering strain amplitude is approximately 0.02, which lies within the initial loading regime of the compressive stress--strain response. Cyclic tests were conducted at different temperatures, with dark blue, light blue, green, yellow, and red curves corresponding to $-10\,^\circ$C, $0\,^\circ$C, $10\,^\circ$C, $28\,^\circ$C, and $40\,^\circ$C, respectively. The increased slope at lower temperature indicates a higher effective modulus of the foam material under colder conditions. Notably, larger hysteresis is observed at the highest frequency of 10\,Hz (\autoref{fig:Dynamic_cyclic_small}(a)) compared to lower frequencies, where the loading and unloading curves nearly overlap in \autoref{fig:Dynamic_cyclic_small}(b)--(d), indicating negligible strain-rate effects at low frequencies and small strains.

\begin{figure}[!t]
  \centering\includegraphics[width=0.32\linewidth]{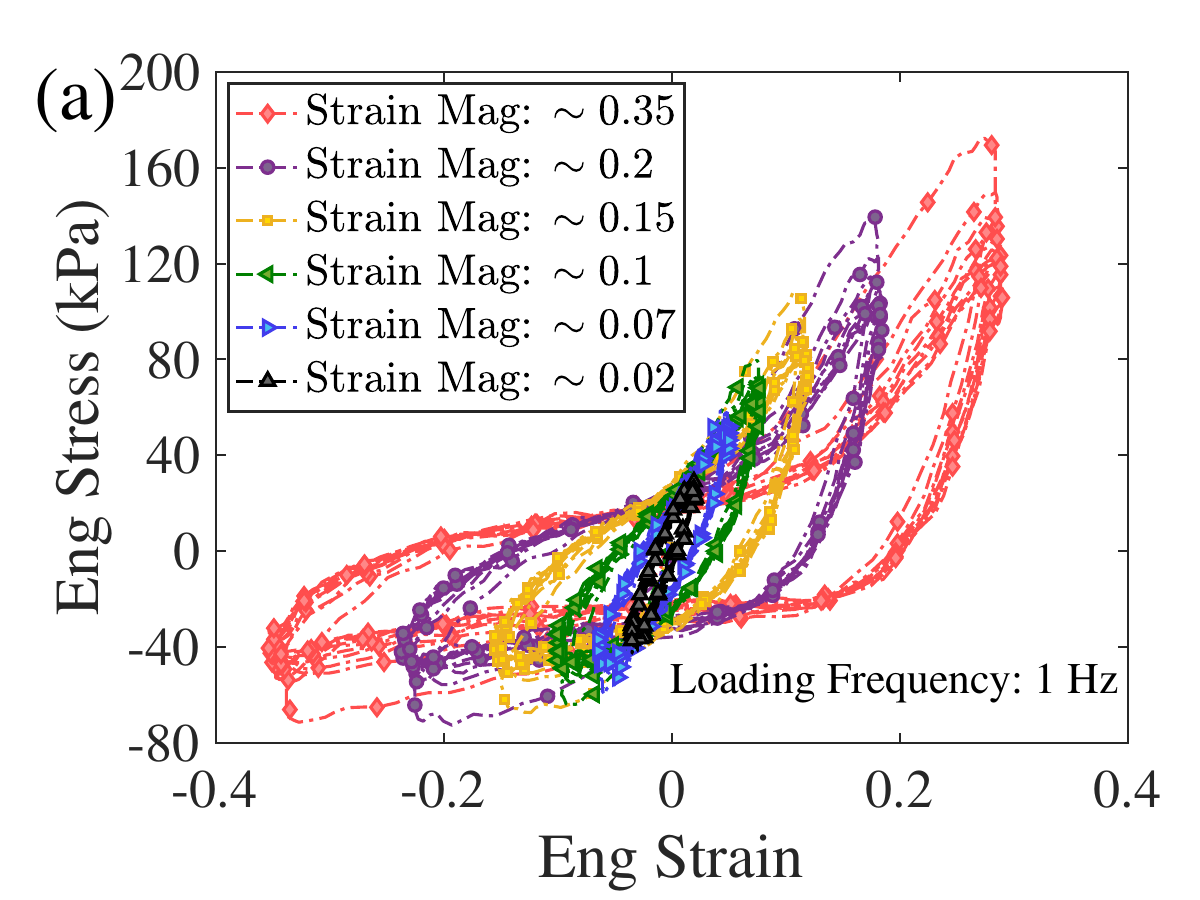}
  \centering\includegraphics[width=0.32\linewidth]{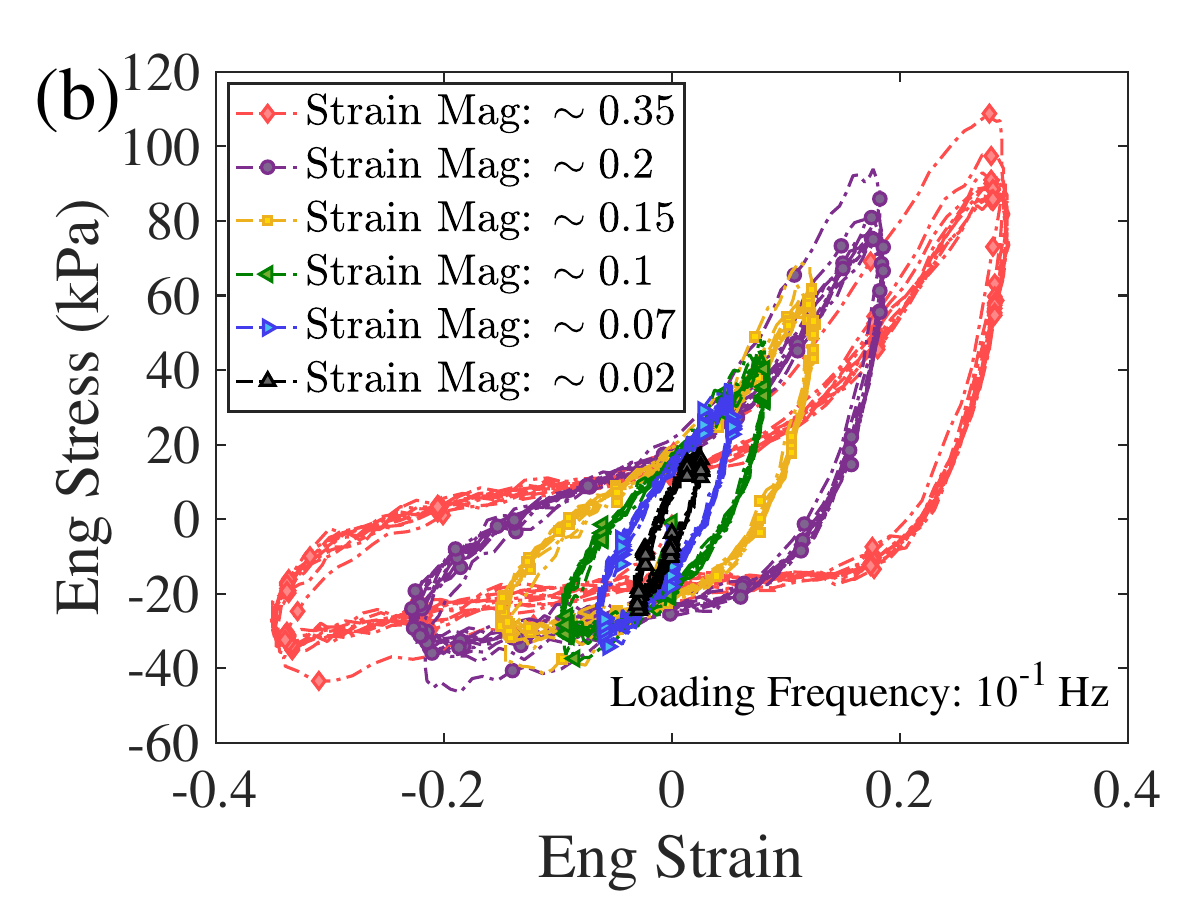}
  \centering\includegraphics[width=0.32\linewidth]{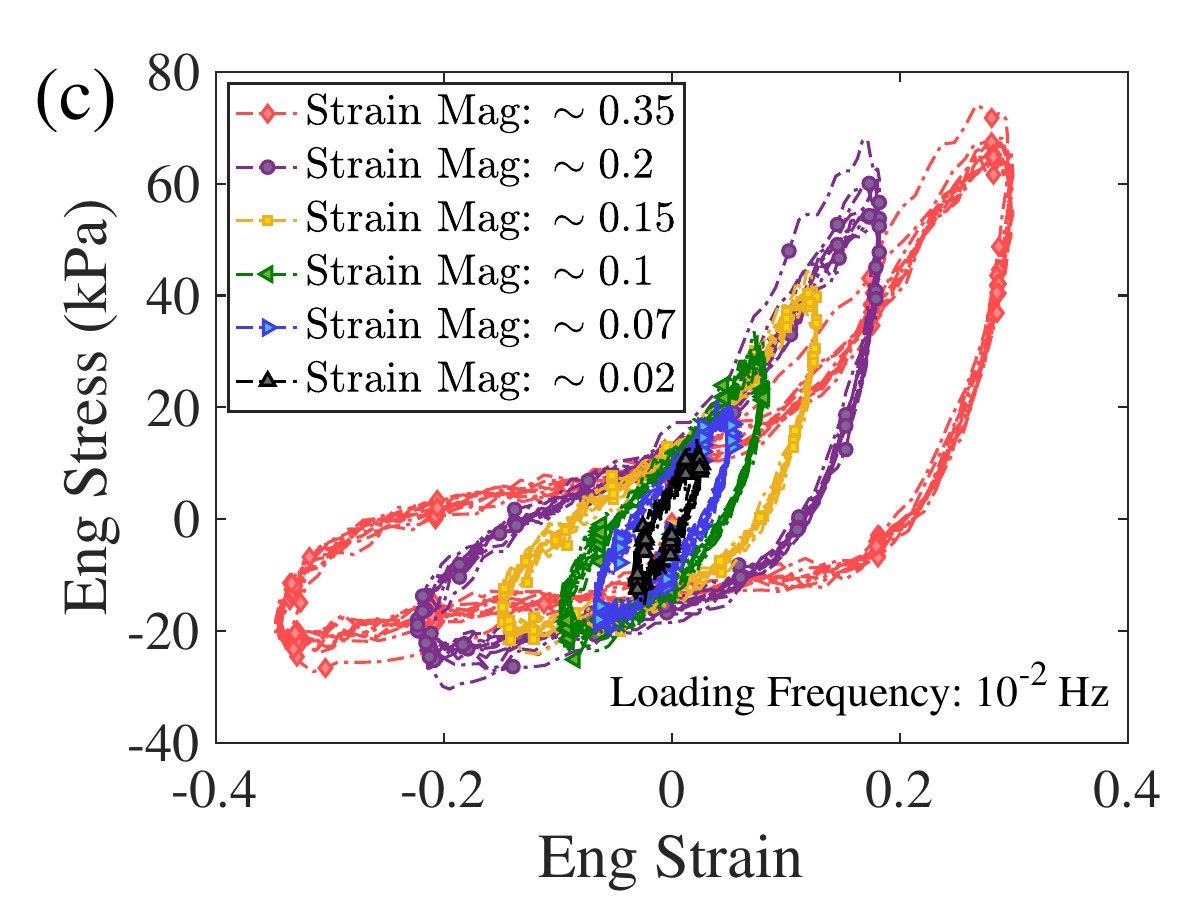}
\caption{Dynamic cyclic loading at large strain amplitudes and a temperature of $40\,^\circ$C with frequencies of (a) 1\,Hz, (b) $10^{-1}$\,Hz, and (c) $10^{-2}$\,Hz. The colors red, purple, yellow, green, blue, and black correspond to strain amplitudes of 0.35, 0.2, 0.15, 0.1, 0.07, and 0.02, respectively.}
\label{fig:Dynamic_cyclic_large}
\end{figure}

We extended the cyclic strain magnitude into the finite-strain range during dynamic cyclic loading with the corresponding stress--strain responses shown in \autoref{fig:Dynamic_cyclic_large} at a temperature of $40\,^\circ$C and frequencies of (a) 1\,Hz, (b) $10^{-1}$\,Hz, and (c) $10^{-2}$\,Hz. The strain amplitude gradually increases from approximately 0.02 to 0.35. As the strain amplitude increases, the cyclic response evolves from an approximately oval-shaped loop at small strain amplitudes to a boomerang-like loop at larger strain amplitudes. This transition reflects the tension--compression asymmetry of the foam, which arises from distinct deformation mechanisms under large-deformation tensile and compressive loading. We note that each cycle begins with tensile loading to a finite strain, followed by unloading to zero strain, loading into compression, and finally unloading back to zero strain to complete the cycle. All loading cycles followed a sinusoidal engineering strain history.
% The second and subsequent tensile loadings exhibit lower stress values compared to the initial tensile loading for all red curves in \autoref{fig:Dynamic_cyclic_large}, indicative of the Mullins effect commonly observed in this polymeric foam material \citep{diani_review_2009}. A flat region appears after tensile unloading, corresponding to the compression plateau regime; however, the onset of this plateau occurs around a tensile strain of approximately 0.2. This behavior likely results from viscoelastic effects, where the recovery of extended cells lags behind the applied compression loading rate, leading to cell wall buckling and instability at tensile strains. Significant loading-unloading hysteresis is observed across all frequencies in \autoref{fig:Dynamic_cyclic_large} at finite strains, highlighting the foam’s strong viscoelastic behavior due to its slow recovery.
The second and subsequent tensile loading paths exhibit lower stresses than the initial tensile loading path for all red curves in \autoref{fig:Dynamic_cyclic_large}, indicating cyclic softening during the early cycles. This softening may be associated with short-timescale transient viscoelastic relaxation as the material approaches a steady oscillatory state. After tensile unloading, a relatively flat region appears in the stress--strain response, resembling the compression plateau regime; however, the onset of this plateau occurs at a tensile strain of approximately 0.2. This behavior may result from the rate-dependent recovery of the foam microstructure, in which the retraction of previously stretched cells lags behind the imposed loading history, thereby promoting cell-wall buckling and local instability even while the specimen remains under tensile strain. Significant loading--unloading hysteresis is observed at all tested frequencies in \autoref{fig:Dynamic_cyclic_large}, demonstrating strong viscoelastic dissipation associated with the slow structural recovery of the foam material at finite strains.

These cyclic experiments provide additional evidence of finite-strain recovery, hysteresis, and asymmetric loading--unloading behavior. In particular, the pronounced hysteresis observed during cyclic loading highlights the importance of representing the nonlinear unloading response, which is discussed in the constitutive model developed in the next section.

%%%%%%%%%%%%%%%%%%%%%%%%%%%%%%%%%%%%%%%

\section{A finite-deformation constitutive model for the compression response}\label{constitutive}
% We have characterized the temperature- and rate-dependent stress--strain response of the foam material under compression, tension, and dynamic cyclic loading conditions.
Our experimental observations highlight the unique features of the foam’s mechanical behavior, especially its nonlinear compression response, tension--compression asymmetry, and nonlinear unloading associated with slow recovery. 
Given the complex nonlinear behaviors exhibited by the foam, capturing all these features within a single unified constitutive model is challenging. In this section, we introduce a compression-focused constitutive model to address the finite-deformation compression response, focusing on capturing (1) the temperature- and rate-dependent behavior, (2) the nonlinear compression characteristics, including the plateau and densification regimes, and (3) the nonlinear unloading response across the temperature range.

\begin{figure}[!t]
  \centering\includegraphics[width=0.45\linewidth]{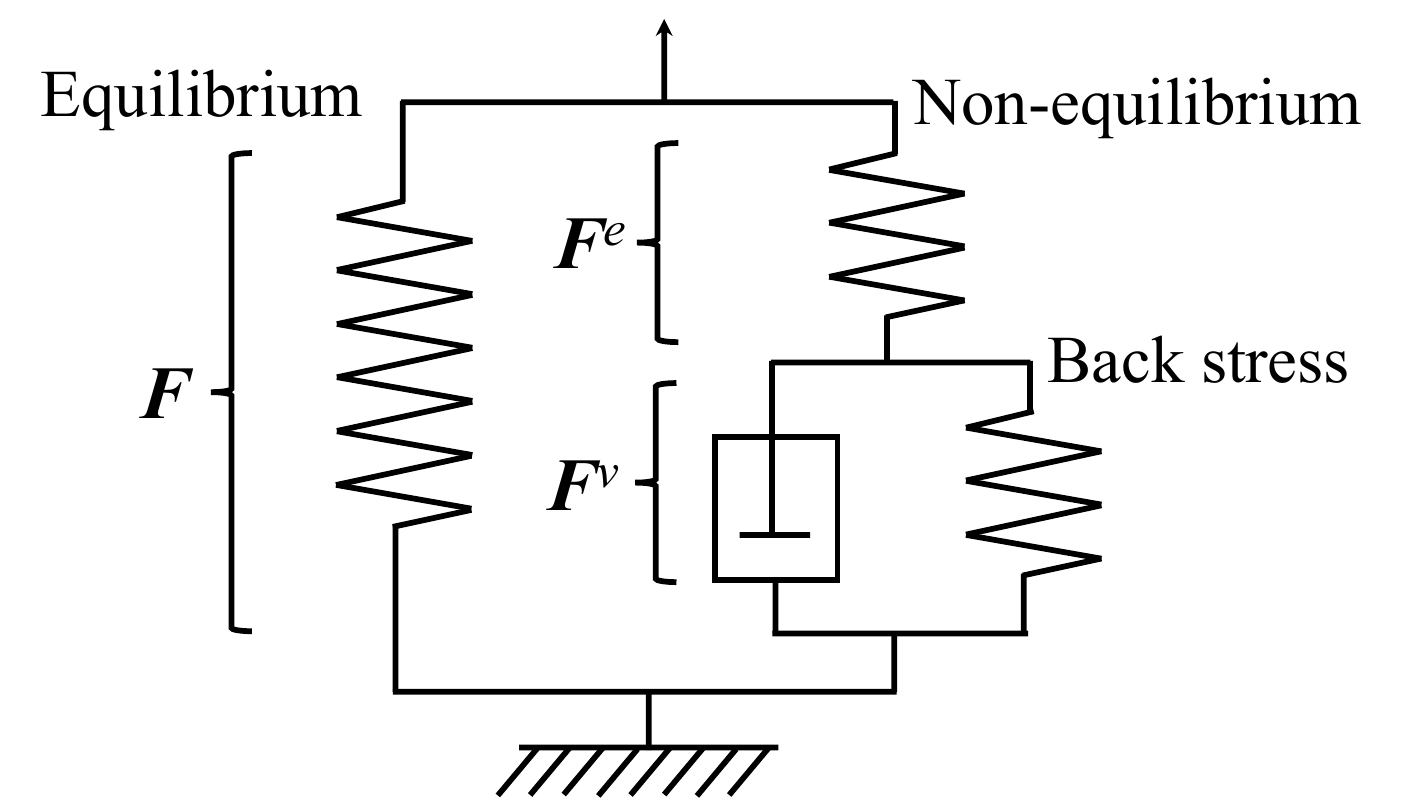}
  \caption{Rheological schematic of the nonlinear viscoelastic constitutive model for the foam material, featuring two branches: the equilibrium branch and the non-equilibrium branch incorporating a back-stress contribution.}
\label{fig:model_schematic}
\end{figure}

A rheological schematic of the constitutive model is shown in \autoref{fig:model_schematic}, illustrating two distinct contributions to the overall response: an equilibrium branch and a non-equilibrium branch. \citet{LANDAUER2019103701} introduced a hyperelastic model to describe the equilibrium response and account for nonlinear deformation behavior. However, the nonlinear mechanical response of the foam material considered here is strongly rate-dependent and therefore cannot be captured by a purely hyperelastic model. Following our prior work \citep{li_large_2022,tao_large-deformation_2026}, the viscoelastic constitutive model for compression developed in this section adopts a multiplicative-decomposition strategy, while incorporating additional features. One additional feature is accounting for the temperature-dependent response in compression across strain rates. A second feature is incorporating a back-stress contribution to better capture the complexities of the finite-deformation compression response, particularly during unloading. To the authors’ knowledge, most published studies on the nonlinear viscoelastic response of foam materials under compression have not given sufficient consideration to the unloading response. 

\subsection{Equilibrium response}\label{constitutive:eq}

The equilibrium branch provides a reference state for the finite-deformation response as the applied strain rate approaches zero. The development of the equilibrium constitutive response has been given in \citet{LANDAUER2019103701}, which is briefly summarized here. 

\subsubsection{Kinematics}\label{constitutive:eq:kinematics}

We denote an arbitrary material point within the fixed reference configuration $\mathcal{B}$ as $\mathbf{X}$. The reference body then undergoes a motion $\mathbf{x} = \boldsymbol{\chi}(\mathbf{X},t)$ to the deformed body $\mathcal{B}_t$ at time $t$. The displacement field is $\mathbf{u}(\mathbf{X},t) = \boldsymbol{\chi}(\mathbf{X},t) - \mathbf{X}$, and the deformation gradient is $\mathbf{F} = \nabla\boldsymbol{\chi}$ with $J=\det\mathbf{F}>0$ representing the ratio between the deformed and reference volumes. The left Cauchy-Green deformation tensor $\mathbf{B}$ and the spatial logarithmic strain tensor $\mathbf{E}$ are defined as $\mathbf{B} = \mathbf{F}\mathbf{F}^\top = \sum_{i=1}^3 \lambda_i^2 \, \mathbf{l}_i\otimes\mathbf{l}_i$ and $ \mathbf{E} = \sum_{i=1}^3 \ln \lambda_i \, \mathbf{l}_i\otimes\mathbf{l}_i$, respectively, where $\{\lambda_i|i=1,2,3\}$ are the principal stretches and $\{\mathbf{l}_i|i=1,2,3\}$ are the principal directions of $\mathbf{B}$. The invariants of the logarithmic strain tensor are used to construct the equilibrium contribution to the free-energy density function with the three invariants, $K_1$, $K_2$, and $K_3$ \citep{criscione_invariant_2000} defined as
\begin{equation}\label{eq:kinematic_eq_K}
K_1 = \text{tr}(\mathbf{E}) = \ln(J),\quad K_2 = |\text{dev}(\mathbf{E})| = \sqrt{\text{dev}(\mathbf{E}):\text{dev}(\mathbf{E})}\ge 0, \quad\text{and}\quad K_3 = 3\sqrt{6}\det(\mathbf{N})\in[-1,1],
\end{equation}
where $\text{dev}(\mathbf{E}) = \mathbf{E} -(K_1/3) \mathbf{I}$ is the deviatoric part of the spatial logarithmic strain tensor, $\mathbf{N}=\text{dev}(\mathbf{E})/K_2$ is the tensorial direction of deviatoric strain, and $\mathbf{I}$ is the identity tensor. Based on the definitions of the three invariants, $K_1$ represents volumetric change, while $K_2$ corresponds to the magnitude of isochoric distortion, and $K_3$ indicates the mode of isochoric distortion with $K_3=-1$, $0$, and $1$ representing simple compression, simple shear, and simple tension, respectively. 

\subsubsection{Equilibrium free-energy function and contribution to the Cauchy stress}\label{constitutive:eq:stress}

For the equilibrium contribution, we adopt the free-energy density function proposed by \citet{LANDAUER2019103701}, due to its ability to capture the nonlinear plateau and densification observed in the stress--strain response of our compression experiments. Specifically, following \citet{LANDAUER2019103701}, the equilibrium free-energy density function $\tilde\psi_{\rm eq}(K_1,K_2,K_3)$ is written in the specialized form:
\begin{equation}\label{eq:stress_eq:phi}
\tilde\psi_{\rm eq}(K_1,K_2,K_3) = G_{\rm eq}[\mathcal{X}_{\rm eq}(K_1)K_2^2+ \mathcal{L}_{\rm eq}(K_2,K_3)] + B_{\rm eq}f_{\rm eq}(K_1),
\end{equation}
where $G_{\rm eq}$ and $B_{\rm eq}$ represent the ground-state, equilibrium shear and bulk moduli, respectively, and the functions $\mathcal{X}_{\rm eq}(K_1)$, $\mathcal{L}_{\rm eq}(K_2, K_3)$, and $f_{\rm eq}(K_1)$ are phenomenological fitting functions. The term $B_{\rm eq} f_{\rm eq}(K_1)$ characterizes the nonlinear volumetric response, while $G_{\rm eq}\mathcal{L}_{\rm eq}(K_2, K_3)$ captures the nonlinear higher-order isochoric behavior of the foam. The term $G_{\rm eq}\mathcal{X}_{\rm eq}(K_1) K_2^2$ accounts for the coupling between the volumetric and isochoric responses. The specific forms of these three phenomenological fitting functions from \citet{LANDAUER2019103701} are provided below:
\begin{subequations}\label{eq:SEF}
\begin{equation}\label{eq:SEF_a}
\mathcal{X}_{\rm eq}(K_1) = \dfrac{1}{2}(X_1^\prime + X_2^\prime)K_1 + \frac{\Delta_{\rm K}}{2}(X_1^\prime - X_2^\prime)\ln\left[\frac{\cosh((K_1-K_1^0)/\Delta_{\rm K})}{\cosh(K_1^0/\Delta_{\rm K})}\right]+1,
\end{equation}
\begin{equation}\label{eq:SEF_b}
\mathcal{L}_{\rm eq}(K_2,K_3) = C_0K_2^p+C_1(1+K_3)K_2^q,
\end{equation}
\begin{equation}\label{eq:SEF_c}
f_{\rm eq}(K_1) = \frac{J^{C_2} - C_2\ln J-1}{C_2^2} + \frac{C_3}{r-1}\left[-\frac{1}{J^{r-1}}+\frac{(1-J_{\rm min})^r}{(J - J_{\rm min})^{r-1}}+J_{\rm min}\right],
\end{equation}
\end{subequations}
where $J=\exp(K_1)$ and $\{G_{\rm eq},B_{\rm eq}, K_1^0, \Delta_{\rm K}, X_1^\prime, X_2^\prime, C_0, C_1, p, q, C_2, C_3, r, J_{\rm min}\}$ are material parameters.
In \autoref{eq:SEF_a}, the parameter $K_1^0<0$ denotes the compressive volumetric strain at which the transition to the plateau regime begins; $\Delta_{\rm K}>0$ defines the range of $K_1$ over which this transition occurs; and $X_1^\prime$ and $X_2^\prime$ control the slopes of $\mathcal{X}_{\rm eq}$ before and after the transition, respectively. 
In \autoref{eq:SEF_b}, $C_0\ge 0$ and $C_1\ge0$ are material coefficients, while $p>2$ and $q>2$ are higher-order exponents. The pair $\{C_1,q\}$ is inactive under uniaxial compression, for which $K_3=-1$, and does not take part in the modeling efforts of this paper due to our focus on the compression response. 
In \autoref{eq:SEF_c}, $0<J_{\rm min}<1$ denotes the minimum physically admissible value of $J$; $C_2$ governs the volumetric response prior to densification in compression; and $C_3$ and $r$ characterize the stiffening response following the onset of densification.

Using \autoref{eq:stress_eq:phi}, the contribution $\mathbf{T}_{\rm eq}$ to the Cauchy stress due to the equilibrium response is obtained by differentiating the equilibrium free-energy density function with respect to the invariants of the logarithmic strain tensor as follows \citep{criscione_invariant_2000}:
\begin{equation}\label{eq:stress_eq:T}
\begin{split}
    \mathbf{T}_{\rm eq}(K_1,K_2,K_3) = & J^{-1}\left[ \frac{\partial \tilde\psi_{\rm eq}}{\partial K_1} \mathbf{I} + \frac{\partial \tilde\psi_{\rm eq}}{\partial K_2}\mathbf{N} + \frac{\partial \tilde\psi_{\rm eq}}{\partial K_3} \frac{1}{K_2} \mathbf{Y}\right]\\
    = & J^{-1}\left[\left(G_{\rm eq}\frac{d \mathcal{X}_{\rm eq}}{d K_1} K_2^2 + B_{\rm eq}\frac{d f_{\rm eq}}{d K_1}\right)\mathbf{I} + G_{\rm eq} \left(2\mathcal{X}_{\rm eq}K_2+\frac{\partial \mathcal{L}_{\rm eq}}{\partial K_2}\right)\mathbf{N} +  G_{\rm eq}\frac{\partial \mathcal{L}_{\rm eq}}{\partial K_3} \frac{1}{K_2} \mathbf{Y}\right],
\end{split}
\end{equation}
where $\mathbf{Y} = 3\sqrt{6}\mathbf{N}^2-\sqrt{6}\mathbf{I}-3K_3\mathbf{N}$. 

\subsubsection{Temperature dependence of the equilibrium response}\label{constitutive:eq:temp}

To capture the temperature-dependence of the equilibrium response, we take $G_{\rm eq}$ and $B_{\rm eq}$ to depend on the temperature $T$ and, for simplicity, take the dimensionless material parameters $\{K_1^0, \Delta_{\rm K}, X_1^\prime, X_2^\prime, C_0, p, C_2, C_3, r, J_{\rm min}\}$ to be temperature independent. We adopt the following form for the equilibrium shear modulus $G_{\rm eq}$ as a function of temperature $T$ \citep{srivastava_thermo-mechanically-coupled_2010}:
\begin{equation}\label{eq:stress_eq:mu}
G_{\rm eq}(T) = \frac{(G_{\rm eq}^{\rm g} + G_{\rm eq}^{\rm r})}{2} -  \frac{(G_{\rm eq}^{\rm g} - G_{\rm eq}^{\rm r})}{2} \tanh{\left[\frac{1}{\Delta_{\rm eq}} (T-T_{\rm ref})\right]} - M_{\rm s}(T-T_{\rm ref}),
\end{equation}
with the parameter $M_{\rm s}$ given as
\begin{equation}\label{eq:stress_eq:Mr}
M_{\rm s} = 
\begin{cases}
M_{\rm s}^{\rm r}, \text{   } T>T_{\rm ref},\\
M_{\rm s}^{\rm g}, \text{   } T\leq T_{\rm ref}.
\end{cases}
\end{equation}
The hyperbolic tangent function captures the transition of the shear modulus from the rubbery phase to the glassy phase as the temperature decreases with $G_{\rm eq}^{\rm r}$ and $G_{\rm eq}^{\rm g}$ representing reference rubbery and glassy shear moduli. Here, $M_{\rm s}^{\rm r}$ and $M_{\rm s}^{\rm g}$ represent the slopes of the temperature-dependence of the shear modulus for the two phases; $T_{\rm ref}$ is the reference temperature used to describe this transition; and $\Delta_{\rm eq}$ controls the temperature range across which this transition occurs. In \autoref{eq:stress_eq:mu}, we adopt the concept of a temperature-associated glass transition from the mechanics of monolithic polymers \citep[e.g.,][]{srivastava_thermo-mechanically-coupled_2010} and extend it to porous foam materials. This choice is motivated by the increased stiffness and brittleness observed at low temperatures, which suggest a glassy-like material response in contrast to the more rubbery behavior exhibited at higher temperatures. However, this interpretation differs from the traditional DMA-based definition of the glass transition temperature $T_{\rm g}$, which is an operational quantity typically associated with, for example, the peak of $\tan\delta$ for a certain oscillation frequency $\omega$. Accordingly, we use the term ``reference temperature'' $T_{\rm ref}$ to denote the calibrated temperature that centers the smooth modulus transition in \autoref{eq:stress_eq:mu}, rather than identifying it directly with a DMA-informed $T_{\rm g}$.
To further simplify the model, we assume that the equilibrium bulk modulus $B_{\rm eq}$ follows the same temperature-dependence as the shear modulus $G_{\rm eq}$. Thus, the ratio $\beta$ between the bulk and shear moduli is introduced as a constant, temperature-independent material parameter, which gives $B_{\rm eq}(T) = \beta {G_{\rm eq}}(T)$.

\subsection{Non-equilibrium response}\label{constitutive:neq_B}

\subsubsection{Kinematics}\label{constitutive:neq4:kinematics}

To model the rate-dependent compression response, we introduce the non-equilibrium branch shown in \autoref{fig:model_schematic}, which includes an additional spring element in parallel with the dashpot element. This added spring provides a back-stress contribution, enabling the model to capture the creep-like unloading behavior observed after the sharp stress drop in the stress--strain unloading response. Such nonlinear unloading behavior is difficult to represent using a traditional Maxwell-type non-equilibrium branch, yet it is essential for accurately predicting energy dissipation. Accordingly, we establish the kinematic relations for the two spring elements by decomposing the deformation gradient into elastic and viscous components as follows:
\begin{equation}\label{eq:neq4:kinematic}
\mathbf{F} = \mathbf{F}^{\rm e}\mathbf{F}^{\rm v},
\end{equation}
where $\mathbf{F}^{\rm e}$ is the non-equilibrium elastic distortion with $J^{\rm e} = \det\mathbf{F}^{\rm e}$, and $\mathbf{F}^{\rm v}$ is the viscous distortion with $J^{\rm v} = \det\mathbf{F}^{\rm v}$. The left polar decomposition of $\mathbf{F}^{\rm e}$ is $\mathbf{F}^{\rm e} = \mathbf{V}^{\rm e}\mathbf{R}^{\rm e}$, where $\mathbf{V}^{\rm e}$ is the elastic left stretch tensor and $\mathbf{R}^{\rm e}$ is the elastic rotation tensor. The elastic left Cauchy-Green deformation tensor $\mathbf{B}^{\rm e}$ and its distortional counterpart $\bar{\mathbf{B}}^{\rm e}$ are defined as $\mathbf{B}^{\rm e} = {\mathbf{V}}^{{\rm e}2} = \mathbf{F}^{\rm e}\mathbf{F}^{{\rm e}\top}$ and $\bar{\mathbf{B}}^{\rm e} = J^{{\rm e}-2/3}\mathbf{B}^{\rm e}$, respectively. The elastic distortional first principal stretch invariant is defined as $\bar{I}_1^{\rm e} = \text{tr}(\bar{\mathbf{B}}^{\rm e})$. 

The viscous left Cauchy-Green deformation tensor is $\mathbf{B}^{\rm v} = \mathbf{F}^{\rm v}\mathbf{F}^{{\rm v}\top} = \sum_{i=1}^3 (\lambda_i^{\rm v})^2\, \mathbf{l}^{\rm v}_i \otimes \mathbf{l}^{\rm v}_i$, where $\{\lambda^{\rm v}_i|i=1,2,3\}$ are the viscous principal stretches, and $\{\mathbf{l}^{\rm v}_i|i=1,2,3\}$ are the principal directions of $\mathbf{B}^{\rm v}$. The back-stress spring makes use of the viscous logarithmic strain tensor 
\begin{equation}\label{eq:neq4:back_c}
\mathbf{E}^{\rm v} = \sum_{i=1}^3 \ln \lambda_i^{\rm v} \, \mathbf{l}_i^{\rm v}\otimes\mathbf{l}_i^{\rm v},
\end{equation}
with invariants
\begin{equation}\label{eq:neq4:back_d}
K_1^{\rm v} = \text{tr}(\mathbf{E}^{\rm v}) = \ln(J^{\rm v}),\quad K_2^{\rm v} = |\text{dev}(\mathbf{E}^{\rm v})| = \sqrt{\text{dev}(\mathbf{E}^{\rm v}):\text{dev}(\mathbf{E}^{\rm v})}\ge 0, \quad\text{and}\quad K_3^{\rm v} = 3\sqrt{6}\det(\mathbf{N}^{\rm v})\in[-1,1],
\end{equation}
where ${\bf N}^{\rm v} = \text{dev}({\bf E}^{\rm v})/K_2^{\rm v}$ is the tensorial direction of ${\bf E}^{\rm v}$.

% Due to the numerical complexity of adding the back stress element, we only have a single non-equilibrium compression branch, and consequently, the model cannot capture a wide range of strain rate. 

\subsubsection{Non-equilibrium elastic free-energy function and contribution to the Cauchy stress}\label{constitutive:neq4:stress}
For simplicity, we choose a compressible Neo-Hookean model to represent the non-equilibrium elastic contribution to the free-energy density function for the top spring element in the non-equilibrium branch in \autoref{fig:model_schematic}. The functional form is given below: 
\begin{equation}\label{eq:neq4:phi_a}
\tilde{\psi}_{\rm neq}(\bar{I}_1^{\rm e},J^{\rm e}) = \dfrac{G_{\rm neq}}{2}\left(\bar{I}_1^{\rm e} - 3\right) + B_{\rm neq}\left(J^{\rm e} - \ln J^{\rm e} - 1\right),
\end{equation}
where $G_{\rm neq}$ and $B_{\rm neq}$ are the non-equilibrium shear and bulk moduli, respectively. The free-energy density of \autoref{eq:neq4:phi_a} is measured per unit volume of the structural space for the non-equilibrium mechanism. The non-equilibrium contribution to the Cauchy stress is then
\begin{equation}\label{eq:neq4:stress_a}
\mathbf{T}_{\rm neq} = 2J^{{\rm e}-1}\frac{\partial \tilde\psi_{\rm neq}}{\partial \mathbf{B}^{\rm e}}\mathbf{B}^{\rm e} = J^{{\rm e}-1}\left[G_{\rm neq}\,\text{dev}(\bar{\mathbf{B}}^{\rm e}) + B_{\rm neq}(J^{\rm e} - 1)\mathbf{I} \right],
\end{equation}
and the total Cauchy stress is the sum of the equilibrium and non-equilibrium contributions: $\mathbf{T} = \mathbf{T}_{\rm eq} + \mathbf{T}_{\rm neq}$ \citep{anand2009thermo}. 

\subsubsection{Back stress}
The back-stress spring is positioned in parallel with the dashpot depicted in \autoref{fig:model_schematic}. This energetic element is designed to contribute to the plateau and densification regimes of the foam’s response. Consequently, the same functional form used for the equilibrium contribution to the free-energy density is adopted for this element, as given below: 
\begin{equation}\label{eq:neq4:phi_back}
\tilde\psi_{\rm back}(K_1^{\rm v},K_2^{\rm v},K_3^{\rm v}) = G_{\rm back}\left[\mathcal{X}_{\rm back}(K_1^{\rm v})(K_2^{\rm v})^2+ \mathcal{L}_{\rm back}(K_2^{\rm v},K_3^{\rm v})\right] + B_{\rm back}f_{\rm back}(K_1^{\rm v}),
\end{equation}
where $G_{\rm back}$ and $B_{\rm back}$ represent the ground-state shear and bulk moduli of the back-stress spring element, respectively, and $\mathcal{X}_{\rm back}$, $\mathcal{L}_{\rm back}$, and $f_{\rm back}$ are phenomenological fitting functions with the same functional forms as those defined in \autoref{eq:SEF}. In principle, different dimensionless parameters may be adopted for the equilibrium versions of the fitting functions, $\mathcal{X}_{\rm eq}$, $\mathcal{L}_{\rm eq}$, and $f_{\rm eq}$, and the back-stress versions of the fitting functions, $\mathcal{X}_{\rm back}$, $\mathcal{L}_{\rm back}$, and $f_{\rm back}$, but, for simplicity, we use a single set of dimensionless parameters $\{ K_1^0, \Delta_{\rm K}, X_1^\prime, X_2^\prime, C_0, p, C_2, C_3, r, J_{\rm min}\}$ for both versions of the fitting functions. The free-energy density in \autoref{eq:neq4:phi_back} is defined per unit volume of the structural space associated with the non-equilibrium mechanism. The resulting back stress arising due to the back-stress spring is then given by
\begin{linenomath}
\begin{multline}\label{eq:neq4:back_stress}
    \mathbf{M}_{\rm back} = \dfrac{\partial\tilde\psi_{\rm back}}{\partial \mathbf{E}^{\rm v}} = \dfrac{\partial \tilde\psi_{\rm back}}{\partial K_1^{\rm v}} \mathbf{I} + \dfrac{\partial \tilde\psi_{\rm back}}{\partial K_2^{\rm v}}\mathbf{N}^{\rm v} + \dfrac{\partial \tilde\psi_{\rm back}}{\partial K_3^{\rm v}} \dfrac{1}{K_2^{\rm v}} \mathbf{Y^{\rm v}}\\
    = \left(G_{\rm back}\frac{d \mathcal{X}_{\rm back}}{d K_1^{\rm v}} (K_2^{\rm v})^2 + B_{\rm back}\frac{d f_{\rm back}}{d K_1^{{\rm v}}}\right)\mathbf{I}  + G_{\rm back} \left(2\mathcal{X}_{\rm back} K_2^{\rm v}+\dfrac{\partial \mathcal{L}_{\rm back}}{\partial K_2^{\rm v}}\right)\mathbf{N}^{\rm v} + G_{\rm back} \dfrac{\partial \mathcal{L}_{\rm back}}{\partial K_3^{\rm v}} \dfrac{1}{K_2^{\rm v}} \mathbf{Y^{\rm v}}, 
\end{multline}
\end{linenomath}
where $\mathbf{Y}^{\rm v} = 3\sqrt{6}(\mathbf{N}^{\rm v})^2-\sqrt{6}\mathbf{I}-3K_3^{\rm v}\mathbf{N}^{\rm v}$. 

\subsubsection{Flow rule}\label{constitutive:neq4:flow}
The evolution of the viscous distortion $\mathbf{F}^{\rm v}$, which describes the constitutive response of the dashpot element, is given as:
\begin{equation}\label{eq evo}
\dot{\mathbf{F}}^{\rm v} = \mathbf{D}^{\rm v}\mathbf{F}^{\rm v},\quad\mathbf{F}^{\rm v}(\mathbf{X},t=0) = \mathbf{I},
\end{equation}
where $\mathbf{D}^{\rm v}$ is the symmetric viscous stretching tensor, and we have assumed that the viscous spin tensor is zero, i.e., $\mathbf{W}^{\rm v} = {\rm skw}(\dot{\mathbf{F}}^{\rm v}\mathbf{F}^{{\rm v}-1})=\mathbf{0}$. Then, due to the presence of the additional back-stress spring element in the non-equilibrium branch, the driving force for the dashpot element is determined by the difference between the Mandel stress and the back stress, i.e., the effective stress:
\begin{equation}\label{eq:neq4:drive_force}
\mathbf{M}_{\rm eff} = \mathbf{M}_{\rm neq}-\mathbf{M}_{\rm back},
\end{equation}
where $\mathbf{M}_{\rm neq} = J^{\rm e}\mathbf{R}^{{\rm e}\top}\mathbf{T}_{\rm neq}\mathbf{R}^{\rm e}$ is the Mandel stress for the non-equilibrium branch, $\mathbf{T}_{\rm neq}$ is the non-equilibrium Cauchy stress from \autoref{eq:neq4:stress_a}, and $\mathbf{M}_{\rm back}$ is the back stress from \autoref{eq:neq4:back_stress}. The effective equivalent shear stress and mean stress that drive flow of the dashpot element are defined as
\begin{subequations}
\begin{equation}\label{eq:flow_rule:stress_a}
\bar\tau_{\rm eff} = \sqrt{\text{dev}(\mathbf{M}_{\rm eff}):\text{dev}(\mathbf{M}_{\rm eff})/2},
\end{equation}
\begin{equation}\label{eq:flow_rule:stress_b}
\sigma_{\rm eff} = \frac{1}{3}\tr(\mathbf{M}_{\rm eff}).
\end{equation}
\end{subequations}
The symmetric viscous stretching tensor is then taken to be given by the following constitutive equation: 
\begin{equation}
\label{eq:flow_rule:Dv}
\mathbf{D}^{\rm v} = \dot{\bar{\gamma}}^{\rm v}\frac{\text{dev}(\mathbf{M}_{\rm eff} )}{2\bar\tau_{\rm eff}} + \frac{1}{3}\dot{\bar{\epsilon}}^{\rm v}\,{\rm sign}(\sigma_{\rm eff})\mathbf{I},
\end{equation}
where $\dot{\bar{\gamma}}^{\rm v}$ and $\dot{\bar{\epsilon}}^{\rm v}$ are the equivalent shear viscous strain rate and the magnitude of the volumetric viscous strain rate, respectively. We assume that $\dot{\bar{\gamma}}^{\rm v}$ and $\dot{\bar{\epsilon}}^{\rm v}$ are given through $\bar\tau_{\rm eff}$ and $\sigma_{\rm eff}$ by the following power-law constitutive equations:
\begin{subequations}\label{eq:flow_rule:rate}
    \begin{equation}\label{eq:flow_rule:rate_a}
        \dot{\bar{\gamma}}^{\rm v} = \dot{\gamma}_0\left(\dfrac{\bar\tau_{\rm eff}}{S}\right)^{1/m},
    \end{equation}
    \begin{equation}\label{eq:flow_rule:rate_b}
        \dot{\bar{\epsilon}}^{\rm v} = \dot{\epsilon}_0\left(\dfrac{|\sigma_{\rm eff}|}{S}\right)^{1/m},
    \end{equation}
\end{subequations}
where $\dot{\gamma}_0>0$ and $\dot{\epsilon}_0>0$ are the reference shear and volumetric strain rates, respectively, $0<m\le1$ represents the strain-rate sensitivity exponent, and $S>0$ is the viscous flow resistance. The constant parameters $\dot{\gamma}_0$ and $\dot{\epsilon}_0$ are taken to be equal, i.e., $\dot{\gamma}_0=\dot{\epsilon}_0$, to reduce model complexity. Similarly, the same state variable $S$ is used in the constitutive equations for $\dot{\bar{\gamma}}^{\rm v}$ and $\dot{\bar{\epsilon}}^{\rm v}$. Then, to capture the rapid increase in stress and the increased hysteresis when the material is deformed into the densification regime in compression, the viscous flow resistance is taken to be given through the viscous volumetric strain $K_1^{\rm v}$ (\autoref{eq:neq4:back_d}) by the following phenomenological constitutive equation \citep{liu_phenomenological_2004}:
\begin{equation}\label{eq:flow_rule:yield}
S = S_0\left\{
       \begin{array}{@{}ll@{}}
          1 & \text{if}\ K_{1}^{{\rm v}}>K_{10}^{\rm v}, \\[4pt]
        \exp\left[-\gamma_{\rm den}(K_{1}^{{\rm v}} - K_{10}^{\rm v})\right] & \text{if}\ K_{1}^{{\rm v}} \leq K_{10}^{\rm v}.
       \end{array}\right.
\end{equation}
Here, $K_{10}^{\rm v}<0$ represents the volumetric viscous strain at the onset of densification, which is negative since densification commences under volumetric compression. Prior to densification, the viscous flow resistance $S$ remains constant and given by the parameter $S_0$, but it undergoes an exponential increase once the densification point is reached with the parameter $\gamma_{\rm den}$ controlling the rate of increase.

\subsubsection{Temperature dependence of the non-equilibrium response}

For the temperature dependence of the energetic elements in the non-equilibrium branch, we assume that the shear moduli of the two spring elements are temperature-dependent and follow exponential functional forms:
\begin{subequations}
\begin{equation}\label{eq:neq4:mu_a}
G_{\rm neq}(T) = G_{\rm neq}^{\rm ref} \exp\left[-\frac{1}{N_{\rm T}}(T-T_{\rm ref})\right],    
\end{equation}
\begin{equation}\label{eq:neq4:mu_b}
G_{\rm back}(T) = G_{\rm back}^{\rm ref} \exp\left[-\frac{1}{N_{\rm T}}(T-T_{\rm ref})\right],
\end{equation}
\end{subequations}
where $G_{\rm neq}^{\rm ref}$ and $G_{\rm back}^{\rm ref}$ are the non-equilibrium and back-stress shear moduli at the reference temperature $T_{\rm ref}$, and $N_{\rm T}$ is a parameter that controls the temperature sensitivity (i.e., the characteristic temperature range over which the moduli decay). We further assume that the ratios between the corresponding pairs of bulk and shear moduli are temperature independent and identical for all spring elements, including the equilibrium contribution. Specifically,
\begin{equation}\label{eq:neq4:mu_c}
\dfrac{B_{\rm eq}}{G_{\rm eq}} = \dfrac{B_{\rm neq}}{G_{\rm neq}} = \dfrac{B_{\rm back}}{G_{\rm back}} = \beta,
\end{equation}
where $\beta$ is the constant introduced in \autoref{constitutive:eq:temp}. This assumption implies that the temperature dependencies of the non-equilibrium and back-stress bulk moduli are proportional to that of their corresponding shear moduli. As in the equilibrium response, for simplicity, we assume that the dimensionless material parameters appearing in the back-stress response are temperature independent. 

For the temperature dependence of the flow rule, our experimental observations indicate that the strain-rate sensitivity varies with temperature. We capture this effect phenomenologically by prescribing the following temperature-dependent form for the strain-rate sensitivity exponent $m$ in the flow rule:
\begin{equation}\label{eq:flow_rule:m_a}
    m(T) = \frac{m_{\rm g}+m_{\rm r}}{2} - \frac{m_{\rm g}-m_{\rm r}}{2}\tanh\left[{\dfrac{1}{\Delta_{\rm neq}}}(T-T_{\rm ref})\right] + M_{\rm a}(T-T_{\rm ref}).
\end{equation}
Consistent with the temperature dependence of the equilibrium shear modulus in \autoref{eq:stress_eq:mu}, $m_{\rm r}$ and $m_{\rm g}$ denote the strain-rate sensitivity exponents associated with the rubbery and glassy phases, respectively. The parameter $T_{\rm ref}$ is the reference temperature at which the transition in strain-rate sensitivity is centered, while $\Delta_{\rm neq}$ controls the temperature range over which this transition occurs. The parameter $M_{\rm a}$ characterizes the slope of the temperature dependence of the strain-rate sensitivity exponent and is defined as follows:
\begin{equation}\label{eq:flow_rule:M_a}
M_{\rm a} = 
\begin{cases}
M_{\rm a}^{\rm r}, \text{   } T>T_{\rm ref},\\
M_{\rm a}^{\rm g}, \text{   } T\leq T_{\rm ref},\\
\end{cases}
\end{equation}
where $M_{\rm a}^{\rm r}$ and $M_{\rm a}^{\rm g}$ denote the slopes associated with the rubbery and glassy phases, respectively. 
The parameters in the flow rule other than the strain-rate sensitivity exponent, namely $\{\dot\gamma_0,\dot\epsilon_0,S_0,K^{\rm v}_{10},\gamma_{\rm den}\}$, are idealized as temperature independent.

\subsection{Material parameter estimation}\label{constitutive:numerical}

% In the prior sections, we outlined the key features of the finite-deformation constitutive model for the compression response across various temperatures and loading rates. In this subsection, we discuss how the material parameters were estimated for the current polyurethane foam using the experimental characterization in \autoref{Exp_results}. First, since the same functional form for the free-energy density is used for the equilibrium branch and the back-stress element, identical dimensionless parameters are used in the three pairs of fitting functions---$\mathcal{X}_{\rm eq}$ and $\mathcal{X}_{\rm back}$, $\mathcal{L}_{\rm eq}$ and $\mathcal{L}_{\rm back}$, and $f_{\rm eq}$ and $f_{\rm back}$---to reduce the total number of parameters. The parameters for these three free energy functions in \autoref{eq:SEF} are summarized in \autoref{Table:function_parameters}. 
% These parameters were calibrated using experimental data from a simple compression test at the strain rate of $4.5 \times 10^{-4}$\,s$^{-1}$ at room temperature following the procedure described in \citep{yan_equilibrium_2026}.
% Note that the parameters $C_1$ and $q$ in \autoref{eq:SEF_b} associated with the tensile response are omitted here because the present constitutive model focuses on compression.

In the preceding sections, we outlined the key features of the finite-deformation constitutive model used to describe the compression response of viscoelastic foams over a range of strain rates and temperatures. In this section, we describe the procedure used to estimate the material parameters for the polyurethane foam considered in this study, based on the experimental characterization presented in \autoref{Exp_results}. In the present constitutive model, four quantities are assumed to be temperature dependent: the equilibrium shear modulus $G_{\rm eq}(T)$, the non-equilibrium shear modulus $G_{\rm neq}(T)$, the back-stress shear modulus $G_{\rm back}(T)$, and the strain-rate sensitivity exponent $m(T)$, while the remaining parameters are idealized as temperature-independent for simplicity. The strategy employed here is to begin by calibrating the model at a fixed temperature of $28\,^\circ$C. The temperature-independent parameters are subsequently fixed, while the four temperature-dependent quantities are independently calibrated at each remaining temperature and then fitted using their respective temperature-dependent functions.
%
%We note that the temperature in the constitutive model is expressed in Kelvin (K), whereas the experimental data are reported in degrees Celsius ($^\circ$C). 

We first determine the ratio between the bulk and shear moduli $\beta$ (\autoref{eq:neq4:mu_c}). To this end, we use the effective Poisson's ratio measured at the onset of compressive deformation, which is approximately 0.3 across the temperature and strain-rate range under consideration, as shown in \autoref{fig:poisson}(a). Under a small-deformation linear elastic response, this value corresponds to an estimated modulus ratio of $\beta \approx 2.1$. This temperature-independent value of $\beta$, listed in \autoref{Table:eq}, is then used for all energetic elements in the model.

\begin{figure}[!t]
\centering\includegraphics[width=0.48\linewidth]{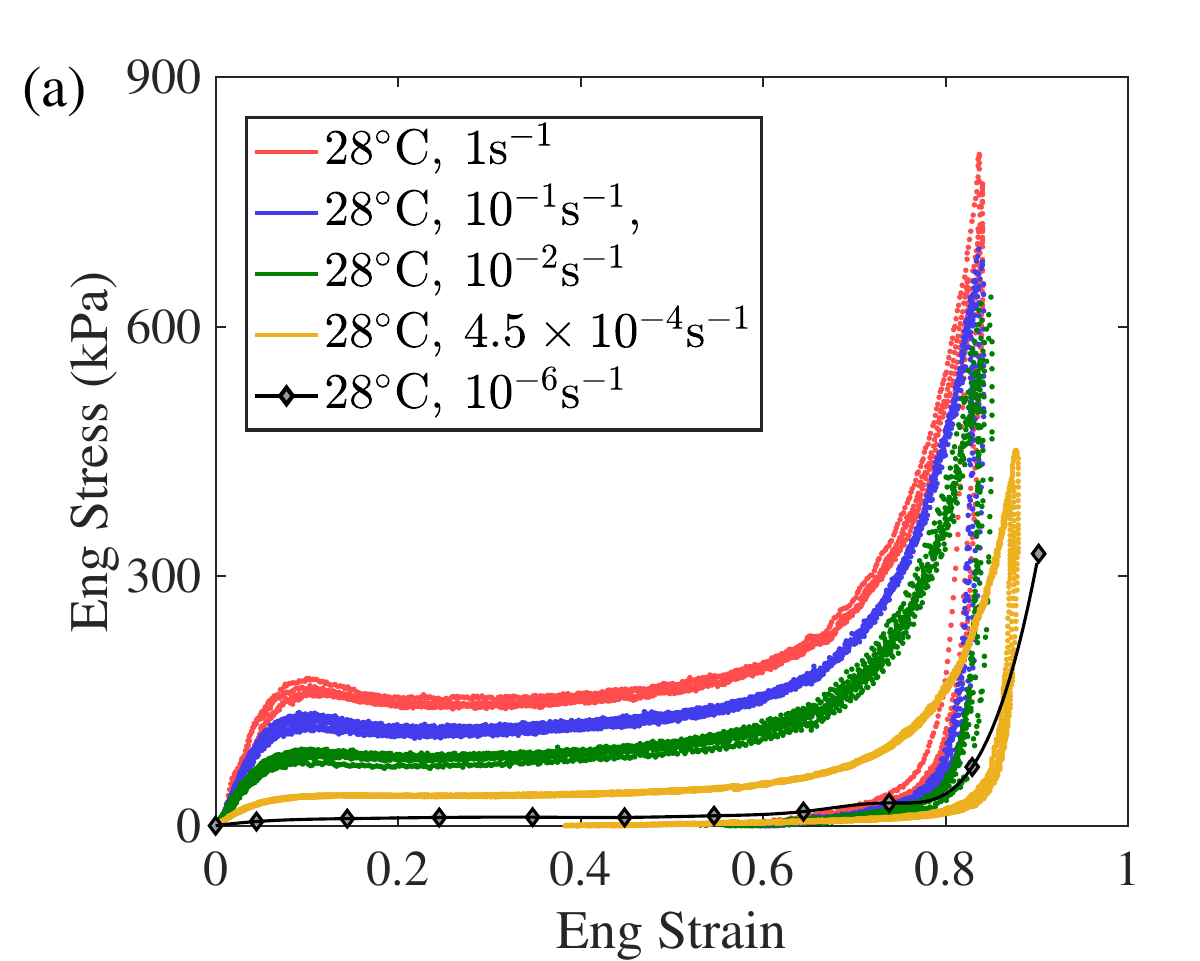}
\centering\includegraphics[width=0.48\linewidth]{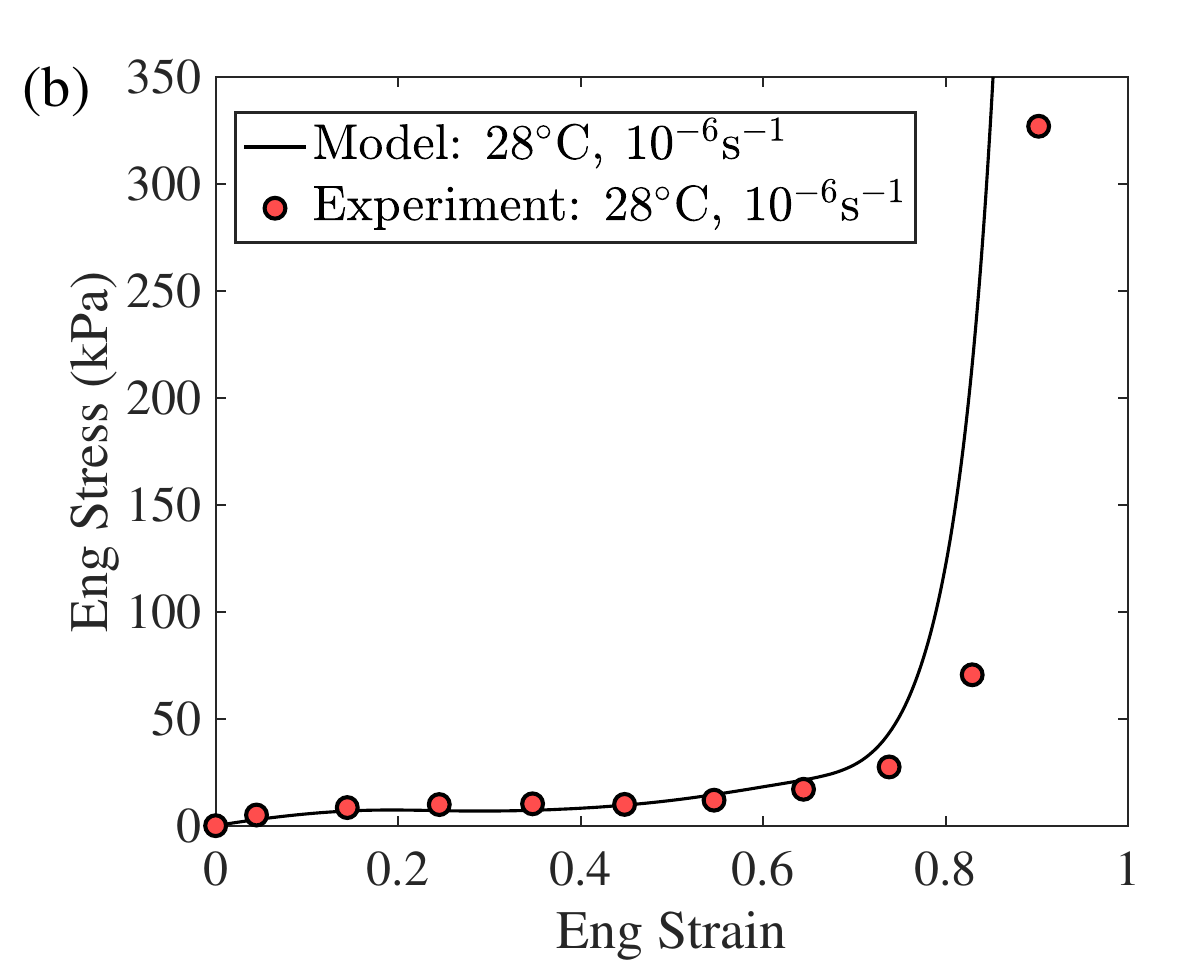}
\caption{(a) Compression stress--strain responses of the foam material measured at a temperature of $28\,^\circ$C and lower engineering strain rates of $4.5 \times 10^{-4}$~s$^{-1}$ (yellow) and $10^{-6}$~s$^{-1}$ (black). The experimental data for $28\,^\circ$C and engineering strain rates of 1~s$^{-1}$ (red), $10^{-1}$~s$^{-1}$ (blue), and $10^{-2}$~s$^{-1}$ (green) from \autoref{fig:Compression_stress_strain} are also included. (b) Comparison between the equilibrium stress--strain response predicted by the model (curve) using the parameters listed in \autoref{Table:function_parameters} and \autoref{Table:eq} and the experimental data (symbols) measured at an engineering strain rate of $10^{-6}$~s$^{-1}$.}
\label{fig:param_calib}
\end{figure}

Next, since the same functional form for the free-energy density is adopted for both the equilibrium branch and the back-stress element, identical dimensionless parameters are assigned to the three corresponding pairs of functions\,---\,$\mathcal{X}_{\rm eq}$ and $\mathcal{X}_{\rm back}$, $\mathcal{L}_{\rm eq}$ and $\mathcal{L}_{\rm back}$, and $f_{\rm eq}$ and $f_{\rm back}$\,---\,to reduce the total number of independent parameters. These parameters control the general shape of the stress--strain curve in compression and were calibrated using the loading portion of compression data measured at a temperature of $28\,^\circ$C and a lower engineering strain rate of $4.5 \times 10^{-4}$~s$^{-1}$, shown as the yellow curve in \autoref{fig:param_calib}(a), following the Equilibrium Constrained Genetic Algorithm (ECGA) procedure described in \citet{yan_equilibrium_2026}. In the application of the ECGA procedure, the value of $\beta$ was fixed, while the remaining parameters in the equilibrium response were estimated. The resulting calibrated dimensionless parameters associated with the free-energy functions in \autoref{eq:SEF} are summarized in \autoref{Table:function_parameters}. Note that the parameters $C_1$ and $q$ in \autoref{eq:SEF_b}, associated with the tensile response, are omitted here due to the present focus on compression.

% \autoref{fig:param_calib}(a) also includes the compression stress--strain response measured at an even lower engineering strain rate of $10^{-6}$~s$^{-1}$ (black) and a temperature of $28\,^\circ$C, along with the responses measured at the four higher strain rates. 
To probe the quasi-equilibrium behavior, the compression response at an even lower effective engineering strain rate on the order of $10^{-6}$~s$^{-1}$ was estimated from stepwise stress-relaxation tests, in which the specimen was loaded in increments of approximately 0.1 engineering strain and then held for 24 hours to allow the stress to relax before applying the next strain increment. \autoref{fig:param_calib}(a) includes the resulting compression stress--strain response for an engineering strain rate of $10^{-6}$~s$^{-1}$ (black symbols) and a temperature of $28\,^\circ$C, together with the responses measured from continuous compression tests at the four higher strain rates. The plotted black symbols correspond to the relaxed engineering stress values at the end of each hold. We observe that the plateau stress continues to decrease as the effective strain rate decreases, with the quasi-equilibrium response exhibiting a substantially lower plateau stress than the higher-rate ramp responses. This low plateau stress indicates that the shear modulus associated with the equilibrium branch should be smaller than that of the non-equilibrium branch for this foam material. This observation is consistent with the DMA TTS curves in \autoref{fig:DMA}(a), where the storage modulus at the lowest frequency is approximately 70\,kPa.
This observation is accounted for by estimating $G_{\rm eq}(T=28\,^\circ\mathrm{C})$ using the DMA data while holding $\beta$ fixed, instead of using the compression data from a strain rate of $4.5 \times 10^{-4}$~s$^{-1}$. Combining an estimated equilibrium Young's modulus of 70\,kPa from \autoref{fig:DMA}(a) with a Poisson's ratio of 0.3 from \autoref{fig:poisson}(a), the shear modulus of the equilibrium branch at $28\,^\circ$C is estimated as $G_{\rm eq}(T=28\,^\circ\mathrm{C}) \approx 26.9$\,kPa. Using this shear modulus along with $\beta=2.1$ and the parameters listed in \autoref{Table:function_parameters}, the equilibrium-branch prediction is compared with the experimental stress--strain response measured at $10^{-6}$~s$^{-1}$ in \autoref{fig:param_calib}(b). This comparison represents a consistency check, since the experimental data for the strain rate of $10^{-6}$~s$^{-1}$ were not used to estimate material parameters. Overall, the model agrees well with the experimental data, except that the predicted onset strain for densification is slightly lower than that observed experimentally. As shown in \autoref{fig:param_calib}(a), the onset strain for densification is also strain-rate dependent and decreases slightly with increasing strain rate. For simplicity, this rate dependence is not incorporated into the present constitutive model, leading to the discrepancy in the densification regime in \autoref{fig:param_calib}(b).

\begin{table}[!t]
\centering
\caption{Summary of the dimensionless material parameters for the equilibrium free-energy function and the back-stress free-energy function.}
\label{Table:function_parameters}
\begin{tabular}{cccccccccc}
\hline
$K_1^0$ & $\Delta_{\rm K}$ & $X_1^{\prime}$ & $X_2^{\prime}$ & $C_0$ & $p$ & $J_{\rm min}$ & $C_2$ & $C_3$ & $r$ \\
\hline
$-0.19$ & $0.2$ & $4.23$ & $0.21$ & $0.099$ & $4$ & $0.08$ & $11$ & $6 \times 10^{-4}$ & $4.5$ \\
\hline
\end{tabular}
\end{table}

\begin{table}[!t]
\centering
\caption{Summary of the material parameters describing the temperature dependence of the equilibrium shear and bulk moduli.}
\label{Table:eq}
\begin{tabular}{ccccccc}
\hline
$T_{\rm ref}$ ($^{\circ}$C) & $\beta$ & $G_{\rm eq}^{\rm g}$ (kPa) & $G_{\rm eq}^{\rm r}$ (kPa) & $\Delta_{\rm eq}$ ($^{\circ}$C) & $M^{\rm r}_{\rm s}$ (kPa/$^{\circ}$C) & $M^{\rm g}_{\rm s}$ (kPa/$^{\circ}$C)\\
\hline
0 & 2.1 & 60.6 & 37.1 & 2.03 & 0.317 & 0 \\
\hline
\end{tabular}
\end{table}

The physical basis of each parameter in \autoref{Table:eq} is described in the calibration steps in this section and in \autoref{App:param}, where the temperature-dependent values are shown together with their fitted functions.
We next turn to the calibration of the non-equilibrium branch at a temperature of $28\,^\circ$C. Because the equilibrium branch produces a relatively low plateau stress as shown in \autoref{fig:param_calib}(b), the compression response of the foam is largely governed by the non-equilibrium branch, and the back-stress element further enables the model to capture the unloading response more accurately. 
For the temperature-independent reference strain rate $\dot{\gamma}_0$, a representative value of $1000$~s$^{-1}$ is selected for the present material \citep[e.g.,][]{srivastava_thermo-mechanically-coupled_2010}. As noted above, to reduce the number of independent parameters, the reference strain rates in \autoref{eq:flow_rule:rate} are taken to be equal, i.e., $\dot\gamma_0=\dot\epsilon_0$.
%
%As described above, the equilibrium shear modulus at $28\,^\circ$C is determined as $G_{\rm eq}=26.9$\,kPa. 
%
The non-equilibrium shear modulus at $28\,^\circ$C is estimated to be $G_{\rm neq}(T=28\,^\circ{\rm C}) \approx 750$\,kPa to match the initial loading regime of the stress--strain curves at the higher strain rates. The reference flow resistance $S_0$, the back-stress shear modulus $G_{\rm back}$, and the strain-rate sensitivity exponent $m$ are then calibrated such that the predicted plateau stresses across the different strain rates agree with experimental measurements. Specifically, $m(T=28\,^\circ\mathrm{C})$ is selected as 0.22 to capture the variation of the plateau stress with strain rate. Once $m$ is fixed, $S_0$ plays the dominant role in controlling the plateau stress, whereas $G_{\rm back}$ primarily governs the unloading response. After iterative adjustment, we select $S_0=180$\,kPa and $G_{\rm back}(T=28\,^\circ{\rm C}) = 170$\,kPa. 
To capture the densification behavior, the volumetric strain at densification $K^{\rm v}_{10}$ is set to $-0.6$, and the stiffening parameter is selected as $\gamma_{\rm den}=0.8$. The parameters $\dot\gamma_0$, $S_0$, $K^{\rm v}_{10}$, and $\gamma_{\rm den}$, tabulated in \autoref{Table:non-neq}, are treated as temperature-independent and subsequently held fixed.

After the parameters at $28\,^\circ{\rm C}$ have been determined, the same calibration procedure is repeated for the other three temperature cases. In this step, the dimensionless parameters in the equilibrium and back-stress free-energy functions, as well as $\dot\gamma_0$, $S_0$, $K_{10}^{\rm v}$, and $\gamma_{\rm den}$, are held fixed. 
For each temperature, the non-equilibrium shear modulus $G_{\rm neq}$ is first calibrated to match the initial loading regime of the stress--strain response. The strain-rate sensitivity exponent $m$ is then selected to reproduce the variation of the plateau stress across strain rates, and the back-stress shear modulus $G_{\rm back}$ is adjusted to capture the unloading response, particularly the creep-like unloading behavior observed at $50\,^\circ$C. Finally, as suggested by \autoref{fig:param_calib}(b), the equilibrium branch contributes weakly to the plateau stress but contributes more substantially at large compressive strains; therefore, after selecting $G_{\rm neq}$, $m$, and $G_{\rm back}$, $G_{\rm eq}$ is calibrated primarily to improve the agreement with experimental data in the densification regime. 
 % The equilibrium shear modulus $G_{\rm eq}$ is further adjusted to improve the agreement in the densification regime for each temperature condition. 
Overall, $G_{\rm eq}$, $G_{\rm neq}$, and $G_{\rm back}$ all decrease with increasing temperature, whereas the strain-rate sensitivity exponent $m$ increases as temperature rises. This calibrated variation in $m(T)$ allows the model to reproduce the change in rate sensitivity across temperatures. 

Once the discrete moduli and strain-rate sensitivity exponent values are obtained at each temperature, the parameters in their temperature-dependent functions are fitted using these discrete data. The reference temperature is chosen as $T_{\rm ref}=0\,^\circ$C because a pronounced increase in stress is observed around this temperature in the stress--strain responses shown in \autoref{fig:Compression_stress_strain} and \autoref{fig:Tension_stress_strain}. 
%
%We note that the parameter $N_{\rm T}$ controls the temperature dependence of both the non-equilibrium shear modulus $G_{\rm neq}(T)$ and the back-stress shear modulus $G_{\rm back}(T)$, thereby further reducing the number of independent parameters. 
%
Additional details of the calibration of the temperature-dependent parameters are provided in \autoref{App:param}, including plots of their temperature dependence in \autoref{fig:fit}, and the resulting parameters describing the temperature-dependence of the equilibrium and non-equilibrium branches are included in \autoref{Table:eq} and \autoref{Table:non-neq}, respectively. 

% Our goal is not to achieve an exact match between the model predictions and the experimental results, as the fitted parameters are not unique. 
% Rather, we aim to demonstrate that our model can capture the temperature- and rate-dependent nonlinear mechanical behavior of the foam material by outlining those calibration steps.
\begin{table}[!t]
\centering
\caption{Summary of the material parameters for the non-equilibrium branch.}
\label{Table:non-neq}
\begin{tabular}{cccc}
\toprule
$G_{\rm neq}^{\rm ref}$ (kPa) & $G_{\rm back}^{\rm ref}$ (kPa) & $N_{\rm T}$ ($^{\circ}$C) & $\Delta_{\rm neq}$ ($^{\circ}$C) \\
2307 & 346 & 29.4 & 0.08 \\
\midrule
$\dot{\gamma}_0$ (s$^{-1}$) & $S_0$ (kPa) & $K^{\rm v}_{10}$ & $\gamma_{\rm den}$ \\
1000 & 180 & $-0.6$ & 0.8 \\
\midrule
$m_{\rm g}$ & $m_{\rm r}$ & $M_{\rm a}^{\rm r}$ ($^{\circ}$C$^{-1}$) & $M_{\rm a}^{\rm g}$ ($^{\circ}$C$^{-1}$) \\
0.069 & 0.113 & $3.75 \times 10^{-3}$ & $0$ \\
\bottomrule
\end{tabular}
\end{table}

\section{Comparison of constitutive modeling with compression experiments}\label{discussion}

\begin{figure}[!t]
  \centering\includegraphics[width=0.46\linewidth]{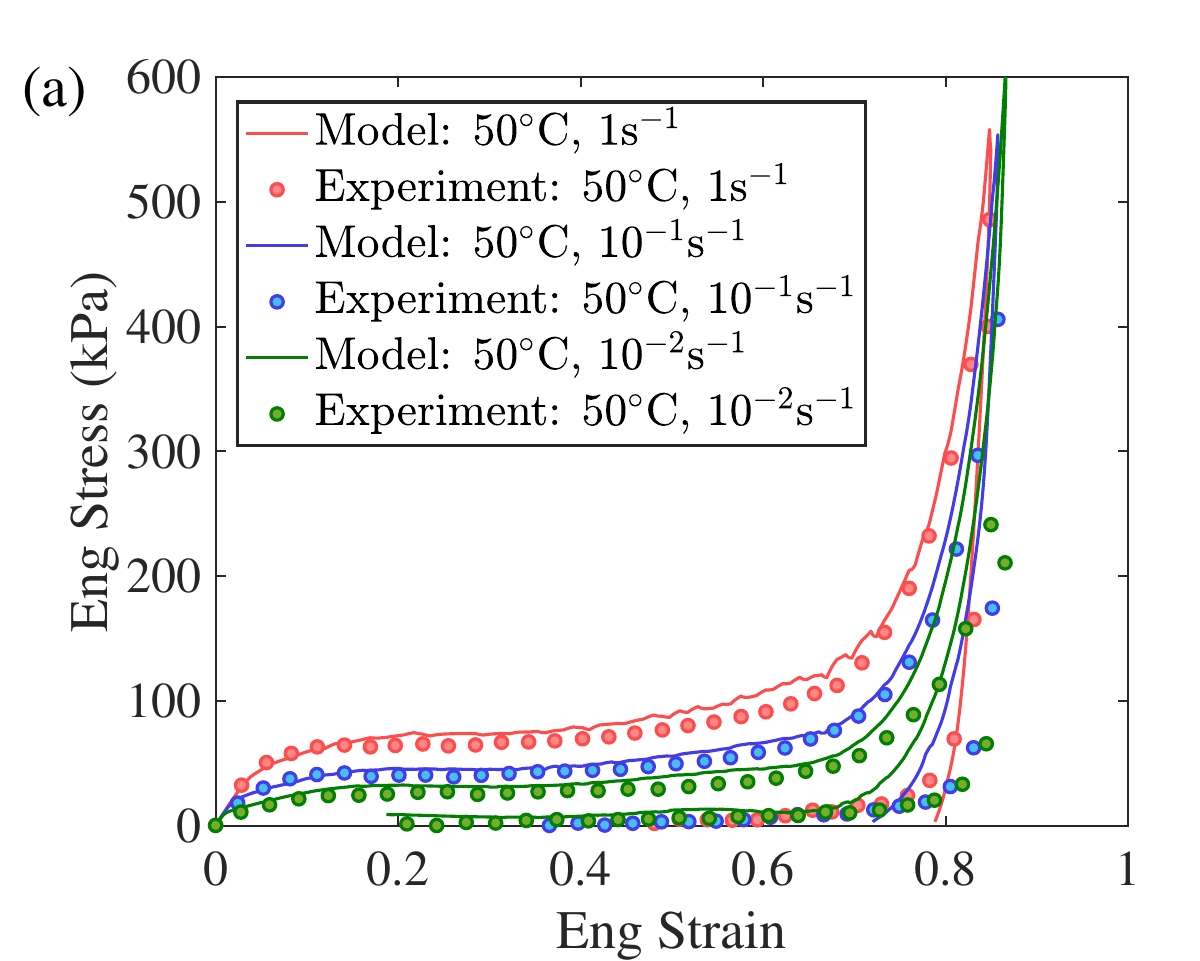}
  \centering\includegraphics[width=0.46\linewidth]{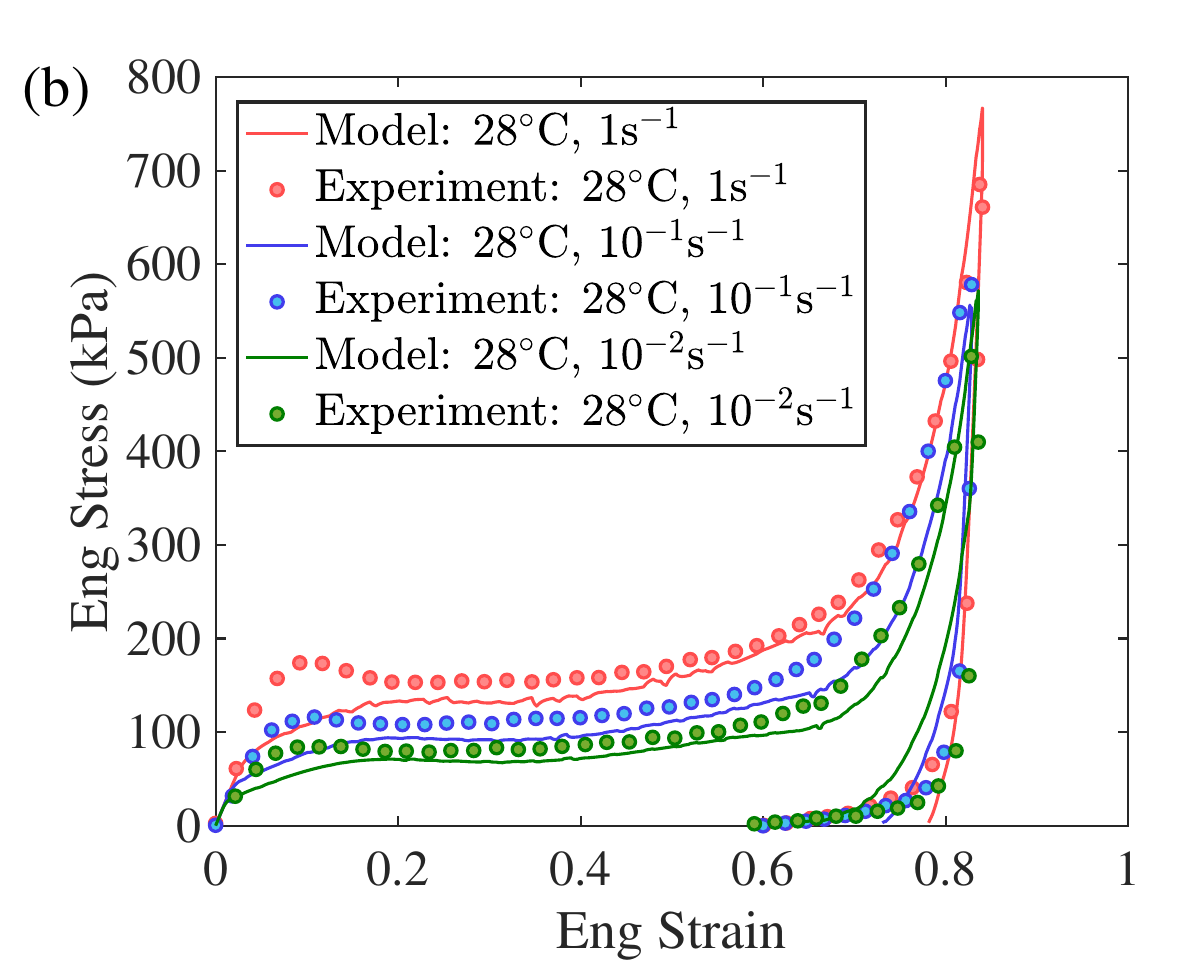}
  \centering\includegraphics[width=0.46\linewidth]{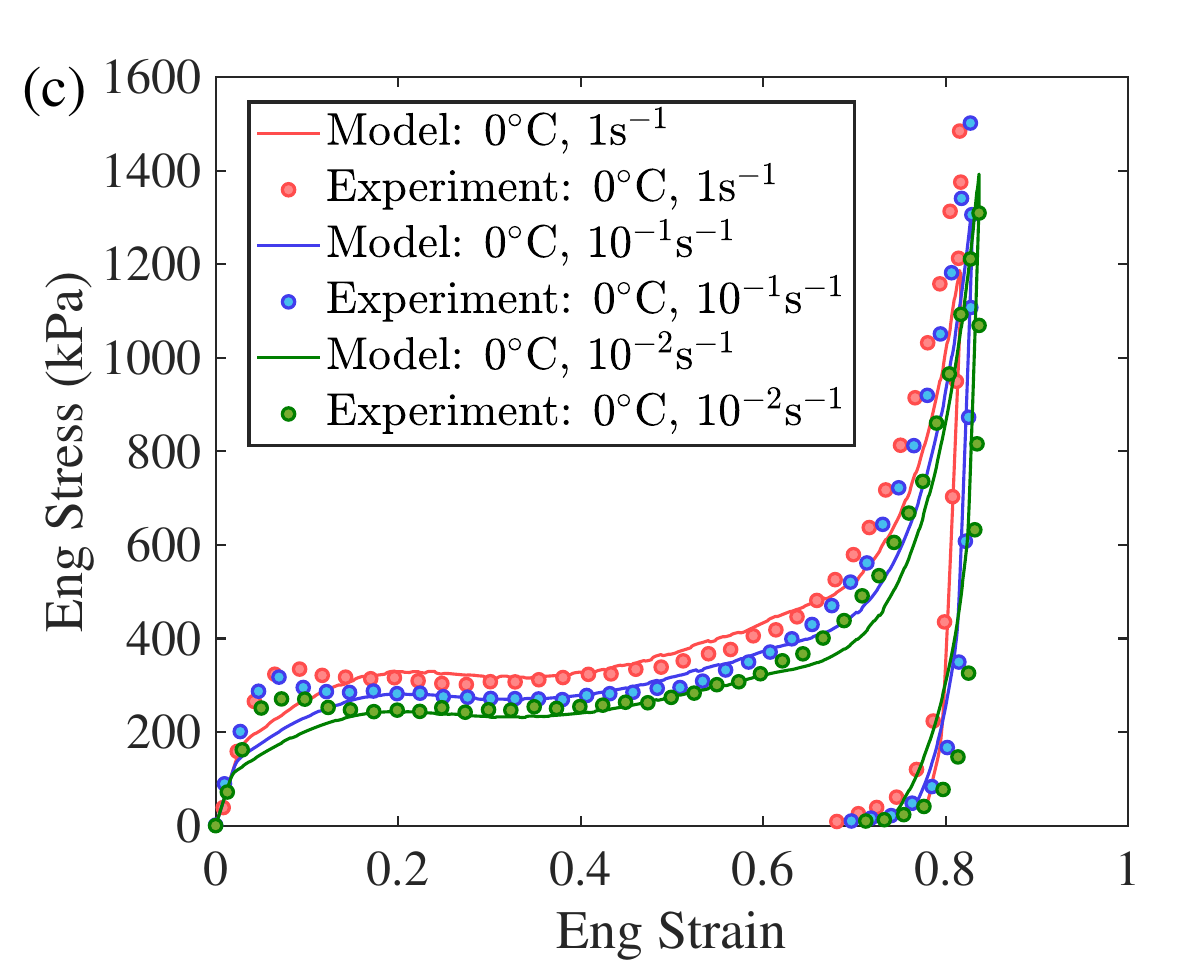}
  \centering\includegraphics[width=0.46\linewidth]{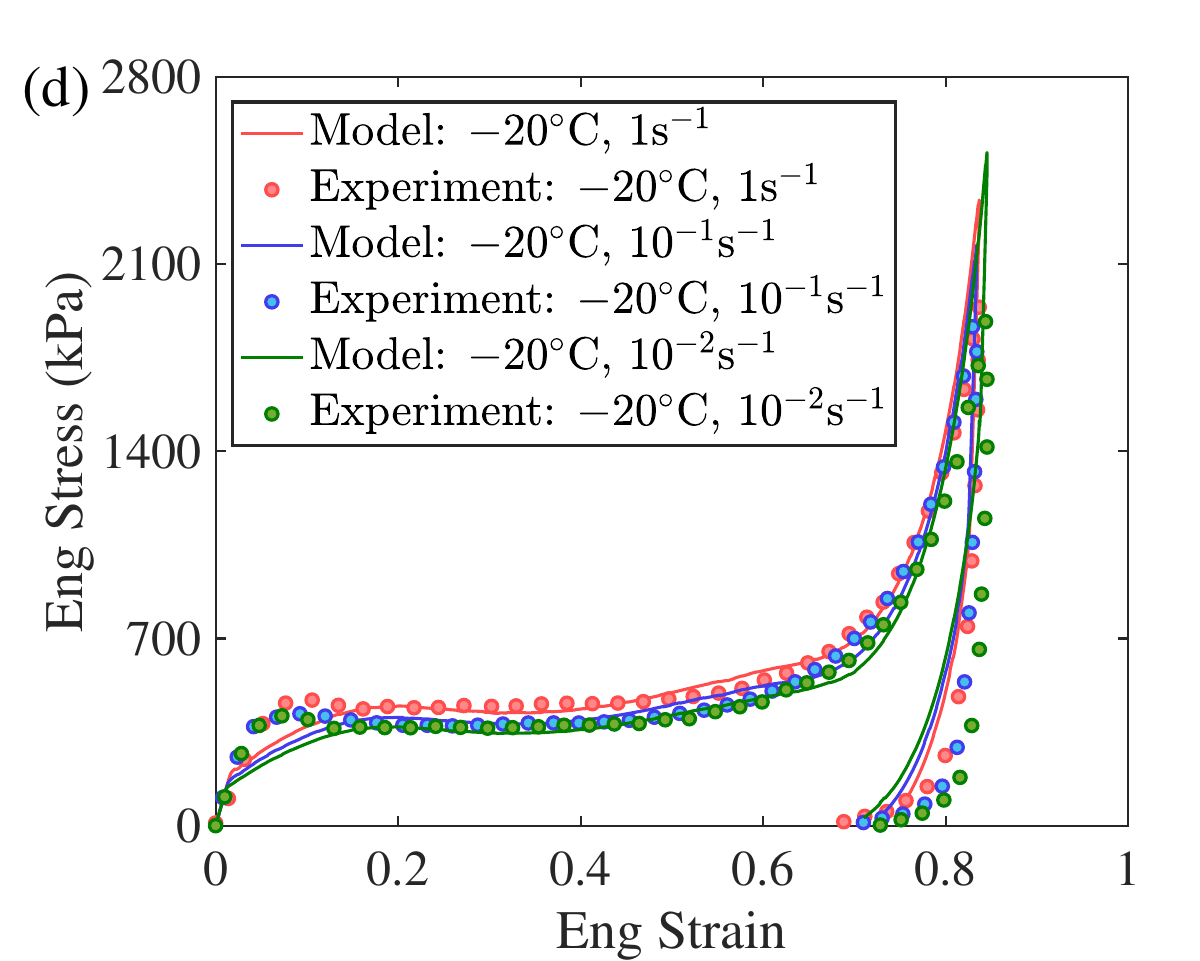}
\caption{Axial engineering stress versus axial engineering strain curves at temperatures of (a) $50\,^\circ$C, (b) $28\,^\circ$C, (c) $0\,^\circ$C, and (d) $-20\,^\circ$C for engineering strain rates of $1$~s$^{-1}$, $10^{-1}$~s$^{-1}$, and $10^{-2}$~s$^{-1}$. Symbols indicate experimental data, and the curves are constitutive model fits.}
\label{fig:comp_stress_strain_compare}
\end{figure}

The constitutive model was numerically integrated to calculate the uniaxial compression response of the polyurethane foam material with the axial engineering strain history from the compression experiments as input. The corresponding lateral strain history was determined using a nonlinear equation solver in MATLAB such that the lateral Cauchy stress components remained zero, thereby satisfying the traction-free lateral boundary condition for uniaxial compression. For each time step, the evolution equation for the viscous deformation gradient $\mathbf{F}^{\rm v}$ was integrated explicitly. Comparisons of the stress--strain responses in compression between the constitutive model fits and the experimental results are shown in \autoref{fig:comp_stress_strain_compare}(a)--(d) for each of the four different temperatures. The model demonstrates a good ability to capture the experimental data in both the plateau and densification regimes and accurately describes the changes in strain-rate sensitivity with varying temperatures with lower temperatures corresponding to reduced strain-rate sensitivity compared to higher temperatures. Notably, the model performs well in replicating the extended unloading behavior observed at high temperatures and lower strain rates as exhibited by the green curve in \autoref{fig:comp_stress_strain_compare}(a). 

While the current model effectively captures the overall behavior, it does not perfectly capture the experimental stress--strain responses in each compression regime. Following the initial response during loading, the experimental stress--strain curves exhibit a sharp transition into the plateau region, where stress increases minimally with strain. This abrupt transition is challenging to model, and the current model tends to produce a more gradual transition, especially at lower temperatures, as shown in \autoref{fig:comp_stress_strain_compare}(b)--(d). 
The largest deviation occurs near an engineering strain of approximately 0.1 to 0.15, where the experimental stress passes through a peak before settling onto the plateau, whereas the model response is monotonic. This peak coincides with the onset of strain localization observed by DIC: the first compaction band appears at a global strain of approximately 0.1 (\autoref{Fig:heterogeneity_DIC}(a)), and the plateau regime is where local strain increments are most strongly concentrated into bands (\autoref{fig:PDF}). The peak is therefore associated with a localization event at the specimen scale, which the present homogeneous, isotropic constitutive description cannot reproduce by construction; capturing it would require a model that admits the formation of compaction localization, as noted in the limitations below. 
However, this discrepancy in the transition region does not significantly impact the total energy dissipation predicted by the model, and as a result, the model still captures the material’s energy dissipation reasonably well during a loading and unloading cycle.

\begin{figure}[!t]
  \centering\includegraphics[width=0.46\linewidth]{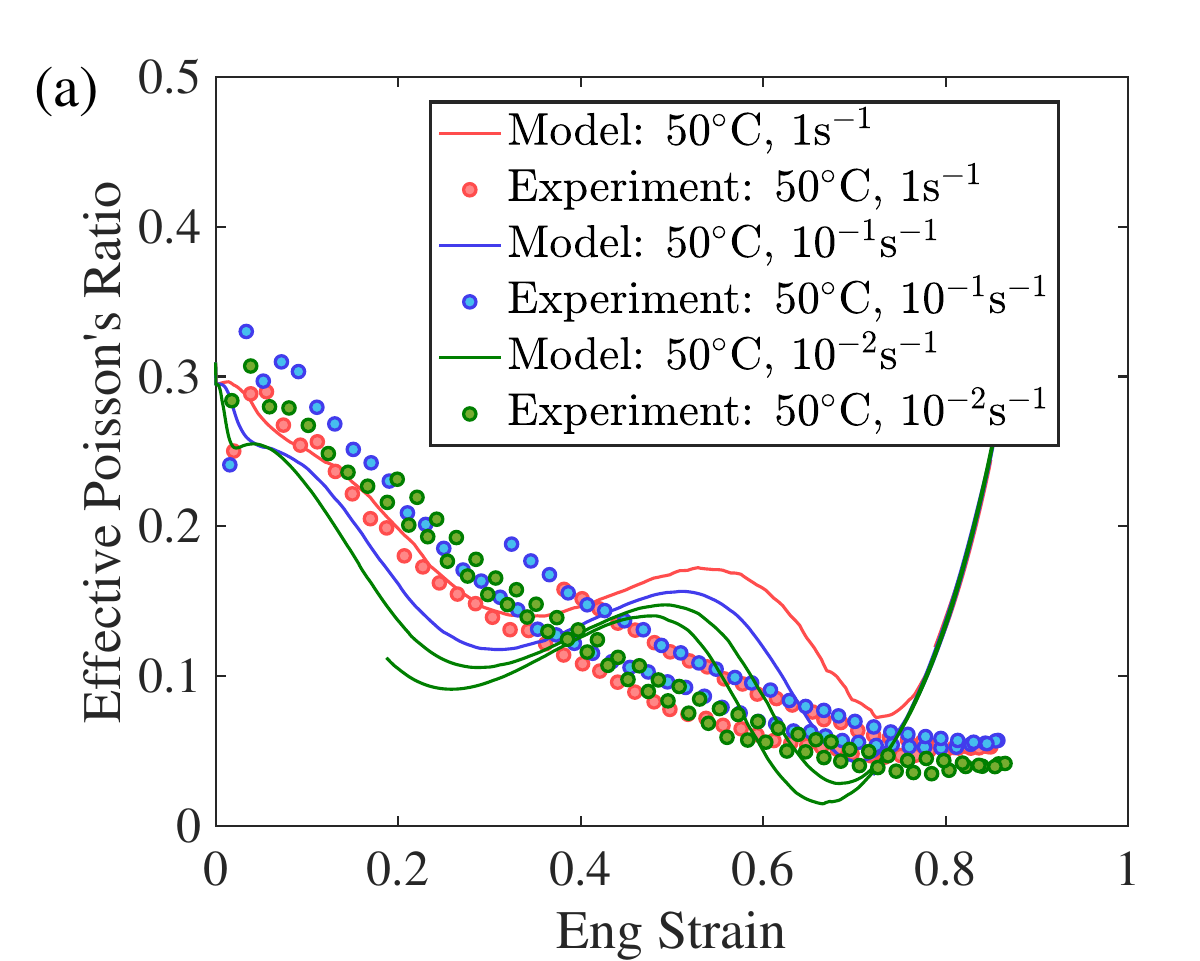}
  \centering\includegraphics[width=0.46\linewidth]{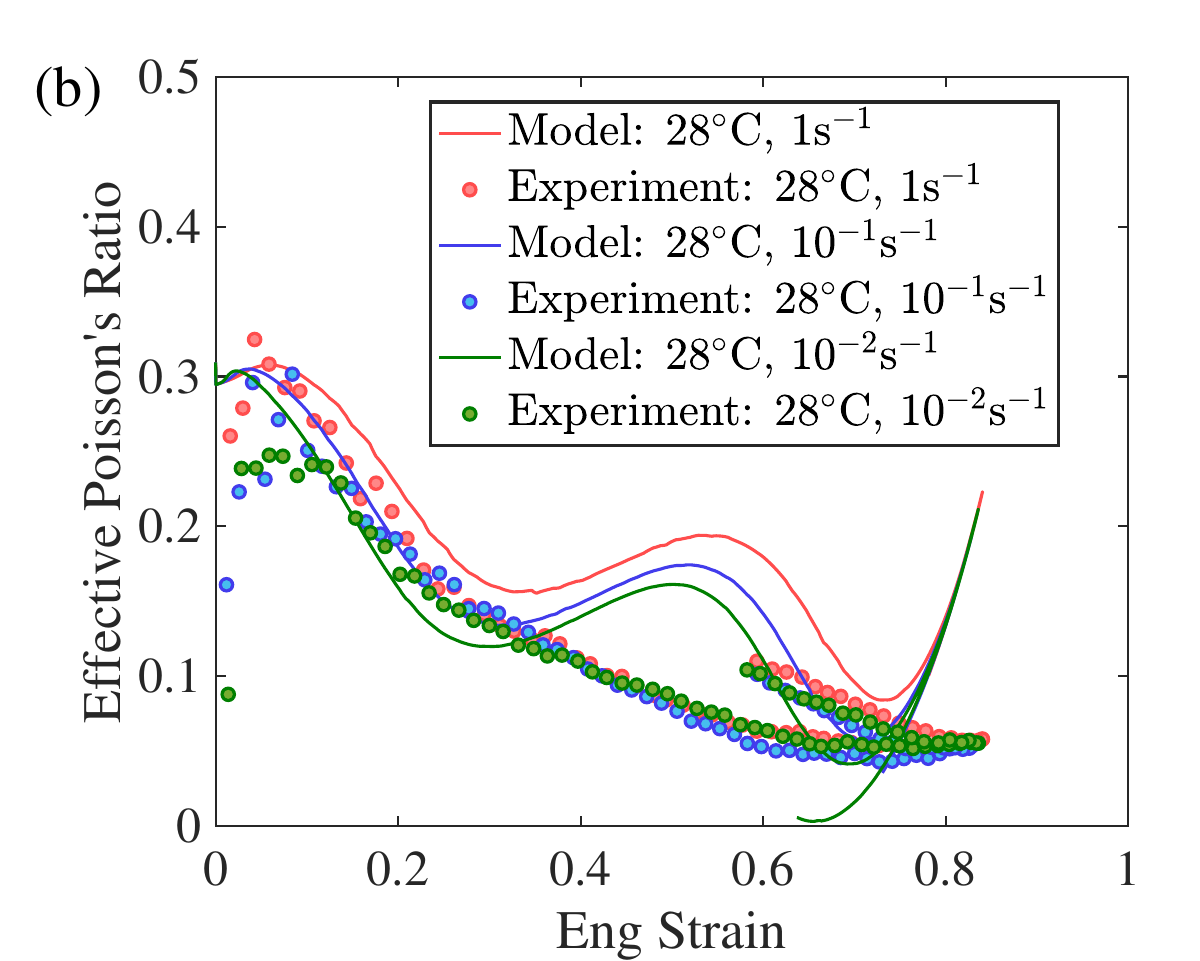}
  \centering\includegraphics[width=0.46\linewidth]{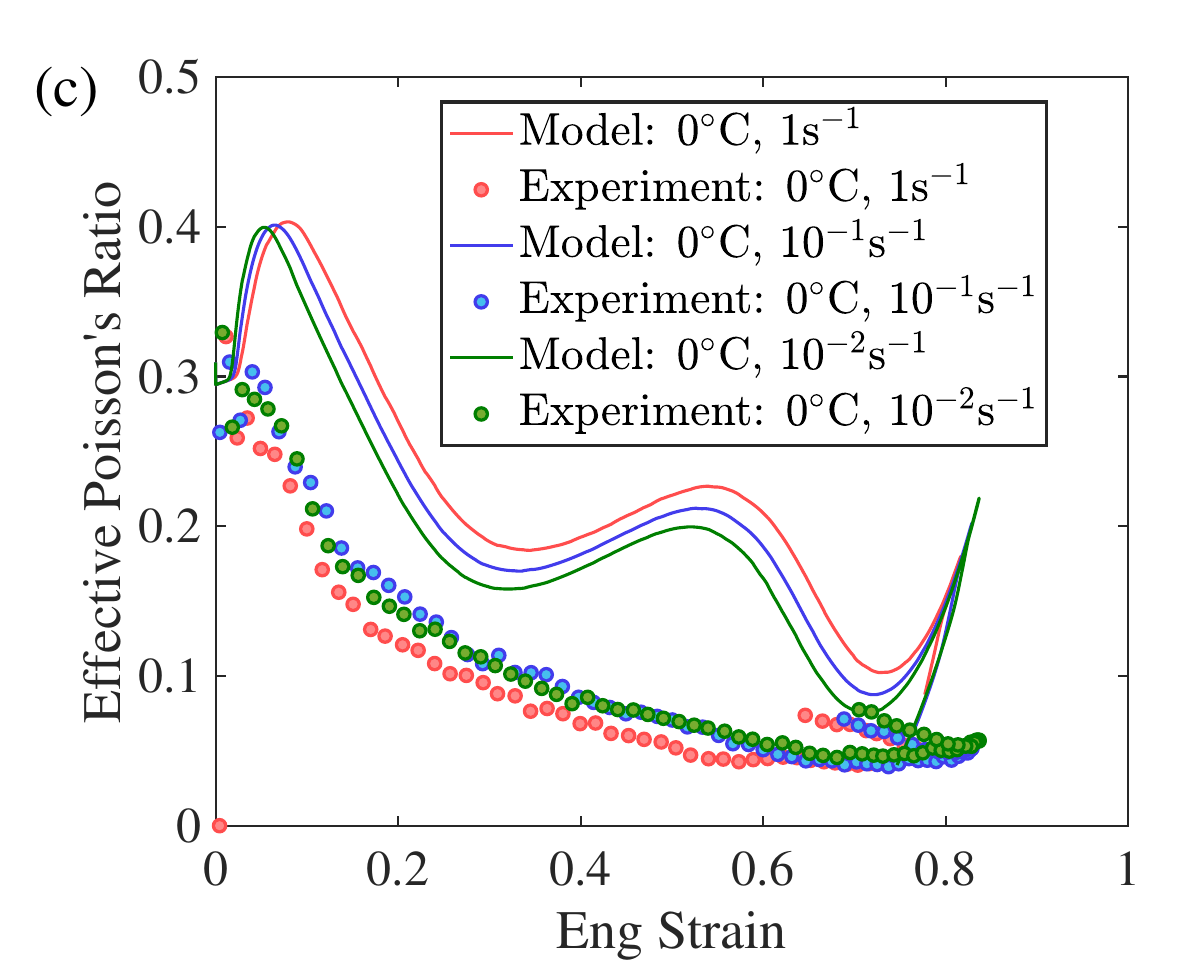}
  \centering\includegraphics[width=0.46\linewidth]{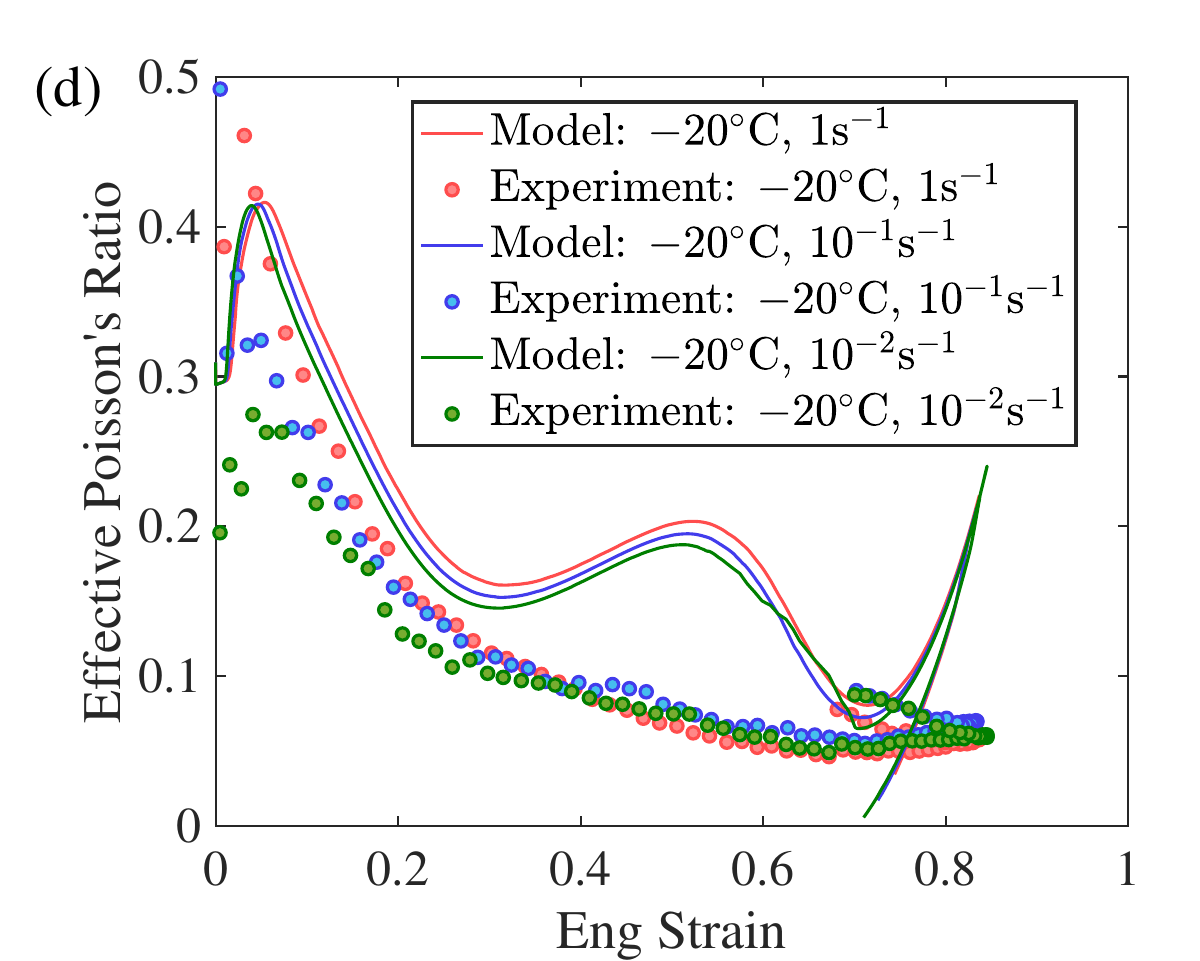}
\caption{Effective Poisson's ratio versus axial engineering strain curves at temperatures of (a) $50\,^\circ$C, (b) $28\,^\circ$C, (c) $0\,^\circ$C, and (d) $-20\,^\circ$C for engineering strain rates of $1$~s$^{-1}$, $10^{-1}$~s$^{-1}$, and $10^{-2}$~s$^{-1}$. Symbols indicate experimental data, and the curves are constitutive model fits.}
\label{fig:comp_Poisson_compare}
\end{figure}

Comparisons of the lateral strain responses in terms of the effective Poisson's ratio between the constitutive model fits and the experimental results are shown in \autoref{fig:comp_Poisson_compare}(a)--(d) for each of the four different temperatures. The model captures the decreasing trend in effective Poisson's ratio with increasing axial strain observed in the experimental data. The initial Poisson's ratio is around 0.3, closely matching the experimental measurements. However, the evolution in the effective Poisson's ratio predicted by the model exhibits a wavy history, likely due to the nonlinear free-energy functions used in the equilibrium branch and the back-stress element. In the densification regime, the model shows an increase in Poisson's ratio, which does not align well with the experimental observations. Future modeling efforts will focus on improving the prediction of the material’s lateral deformation behavior at such large deformations during densification. 

There are several other limitations of the constitutive model. First, as an initial attempt to capture the nonlinear, strain-rate and temperature-sensitive material response, we assume isotropic, homogeneous behavior.
Future models should consider the role of strain localization due to pore collapse to better capture the material stress--strain response. Correlating the locations of the localization bands with the local cell structure through in situ $\mu$CT imaging would provide the microstructural basis for such a model. Second, while we focused on the compression response of the high porosity, open-cell foams, appropriately modeling the tension response should be addressed in future investigations. 
Third, we acknowledge that the fitted parameters are not necessarily a unique set and that a refined version of the model may be able to capture the experimental data with fewer parameters. 
Finally, future constitutive modeling approaches might make use of the emergence of data-driven approaches considering the large number of parameters already needed in our simplified approach \citep{yan_equilibrium_2026}. It is conceivable that a well-trained, physics-informed, data-driven model might provide a natural extension to the more traditional modeling approach taken here.

%%%%%%%%%%%%%%%%%%%%%%%%%%%%%%%%%%%%%%%

\section{Conclusion}\label{conclusion}

In this study, we focused on a highly porous polyurethane foam material, used in helmet liners designed to dissipate energy for brain protection during impacts. The uniaxial compression and tension behavior of the open-cell foam material was experimentally characterized at various temperatures and strain rates, spanning a broad range of loading conditions. DIC analysis was employed to assess strain localization and deformation heterogeneity during these loading scenarios. Additionally, DMA was conducted to evaluate the material’s viscoelastic behavior under small deformations across a wide range of temperatures and frequencies. A finite-deformation constitutive model was developed to describe the material’s complex nonlinear response under compression, including both loading and unloading behavior. Key conclusions are summarized below:

\begin{itemize}

\item The foam material exhibits significant volume reduction due to pore collapse under compression with stress--strain curves showing three distinct regimes: initial stress increase, plateau, and densification. In tension, the stress--strain response is less nonlinear, and deformation is more homogeneous. 
However, damage in the form of crack formation was observed during tensile loading at low temperatures.

\item Strain localization was detected in an incremental DIC analysis, and deformation heterogeneity was quantified using incremental axial strain probability distributions in the plateau regime. Local strain increments can exceed global strain increments by over one order of magnitude, and compression deformation becomes more heterogeneous at lower temperatures.
No rate dependence of strain localization was observed over the two decades of strain rate considered, which indicates that the degree of localization is governed by the temperature-dependent state of the cell-wall polymer rather than by the loading rate.

\item The stress response of the foam material is highly dependent on temperature and strain rate. Lower temperatures and higher strain rates increase the stress level, and a reduction in strain-rate sensitivity is observed with decreasing temperature.

\item The effective Poisson's ratio under compression decreases continuously with increasing strain, whereas it remains nearly constant with strain under uniaxial tension, at about 0.35 at $28\,^\circ$C and $50\,^\circ$C and about 0.2 at $-20\,^\circ$C.

\item DMA characterization was performed on the foam material over a wide range of temperatures, and TTS curves of the storage and loss moduli were constructed using time--temperature superposition. These TTS curves provide guidance for determining the equilibrium shear modulus.
% and viscoelastic parameters were derived from the reconstructed relaxation spectrum.

\item A finite-deformation constitutive model was developed to describe the nonlinear compression behavior of the foam material across various temperatures and strain rates. The model accurately captures the three distinct regimes of the stress--strain curves and also effectively addresses the temperature-dependence of the strain-rate sensitivity. A back stress was introduced to capture the unloading behavior. Future work should focus on improving the model to capture nonlinear behaviors, such as sharp stress transitions in the plateau and unloading regimes, and extending the model to capture the temperature- and rate-dependent tension behavior.

\end{itemize}

\section*{CRediT authorship contribution statement} \label{sec credit}
\textbf{Xiangyu Sun}: Conceptualization, Methodology, Data curation, Formal analysis, Software, Visualization, Writing--original draft. 
\textbf{Jialiang Tao}: Conceptualization, Methodology, Writing--review and editing. 
\textbf{Beijun Shen}: Conceptualization, Methodology, Writing--review and editing. 
\textbf{Alexander K. Landauer}: Conceptualization, Methodology, Writing--review and editing. 
\textbf{Thao D. Nguyen}: Conceptualization, Writing--review and editing. 
\textbf{David L. Henann}: Conceptualization, Methodology, Writing--review and editing. 
\textbf{Christian Franck}: Supervision, Funding acquisition, Conceptualization, Writing--review and editing.

\section*{Declaration of competing interest} \label{sec compet}
The authors have no competing interests to declare that could have appeared
to influence the work reported in this paper.

\section*{Acknowledgements} The authors gratefully acknowledge support by the US Office of Naval Research under PANTHER award number N00014-21-1-2044 through Dr. Timothy Bentley. The authors thank Dr. Maxwell Praniewicz for assistance with $\mu$CT imaging of the foam. NIST work was funded solely by the United States Government.

% \section*{Declaration of interests} The authors declare no conflict of interests in this work.

\section*{Data availability} \label{sec data}
The data supporting this study will be made available upon reasonable request after publication.

\appendix

\section{Calibration of temperature-dependent parameters}\label{App:param}

\begin{figure}[!t]
  \centering\includegraphics[width=0.47\linewidth]{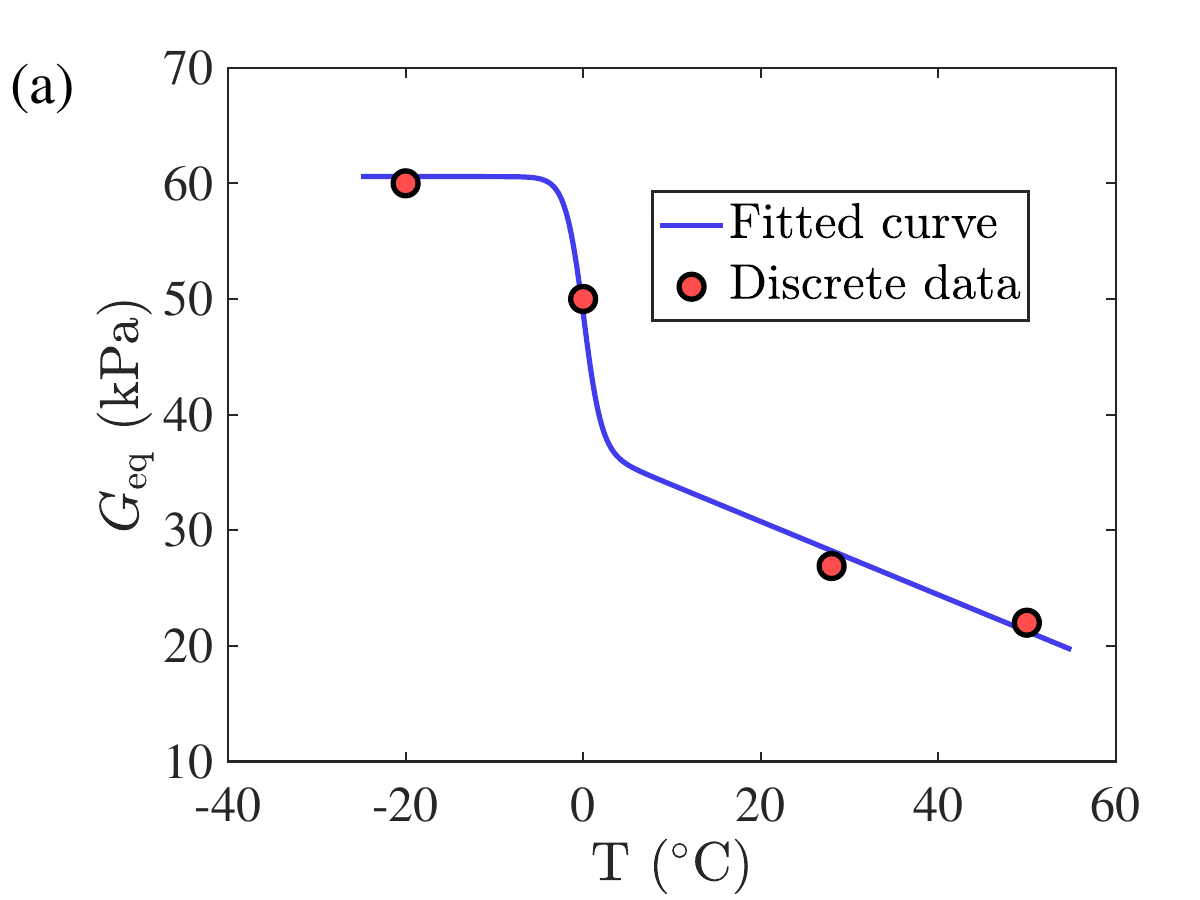}
  \centering\includegraphics[width=0.47\linewidth]{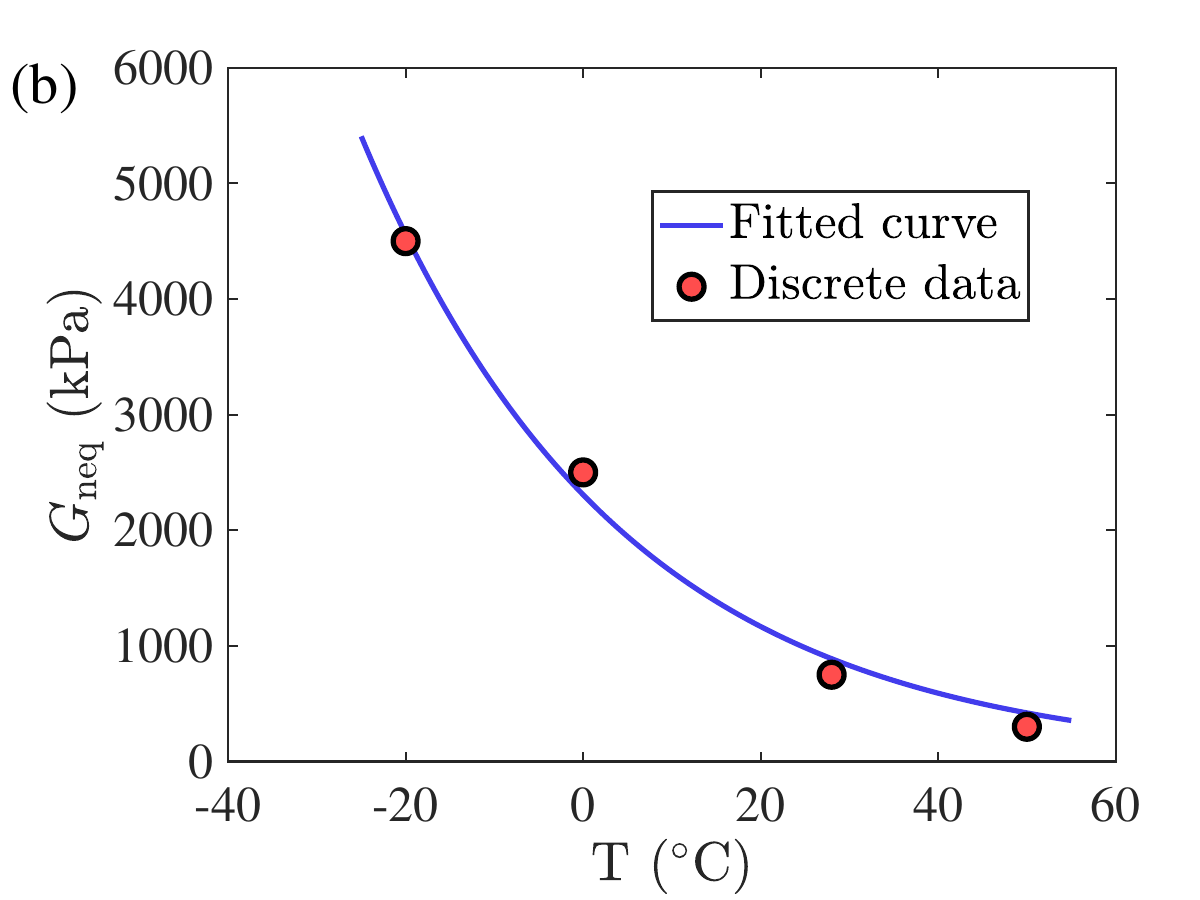}
  \centering\includegraphics[width=0.47\linewidth]{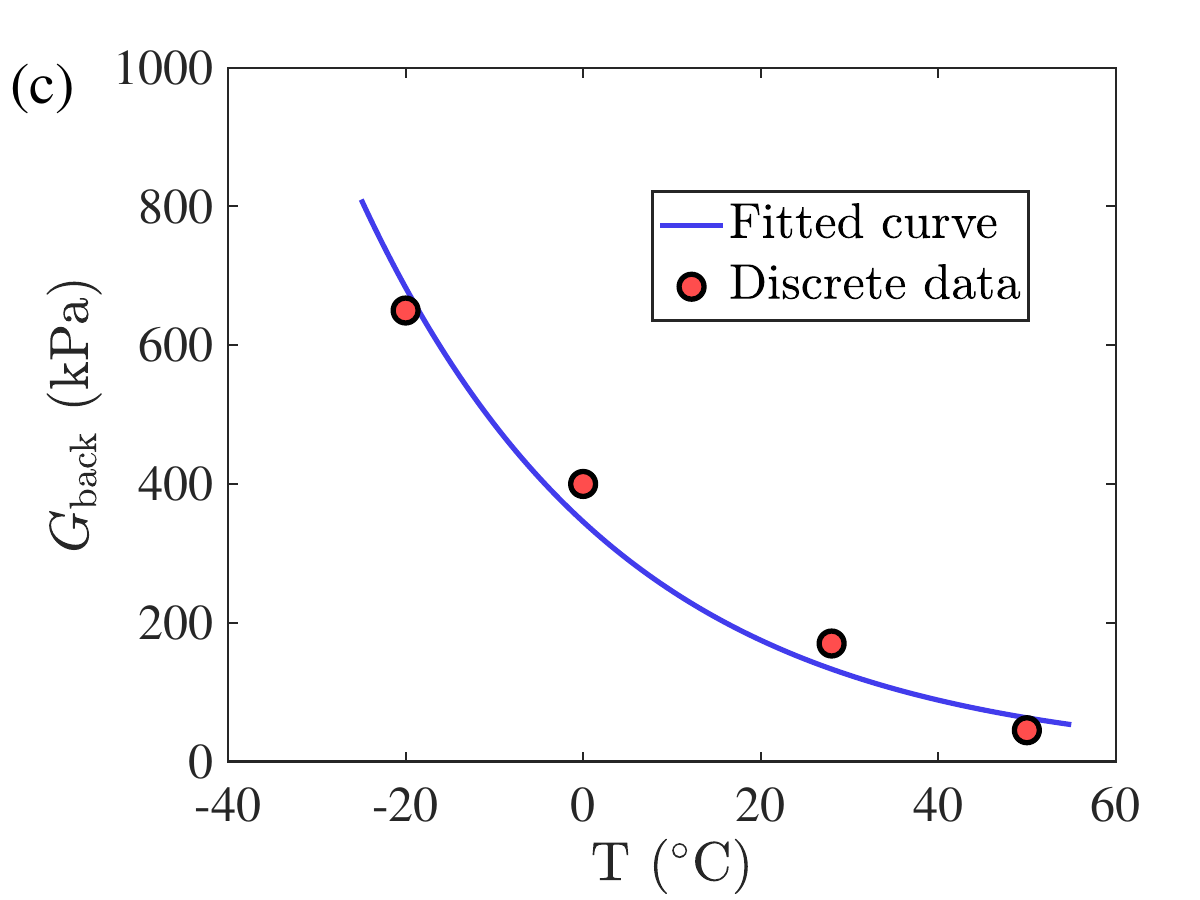}
  \centering\includegraphics[width=0.47\linewidth]{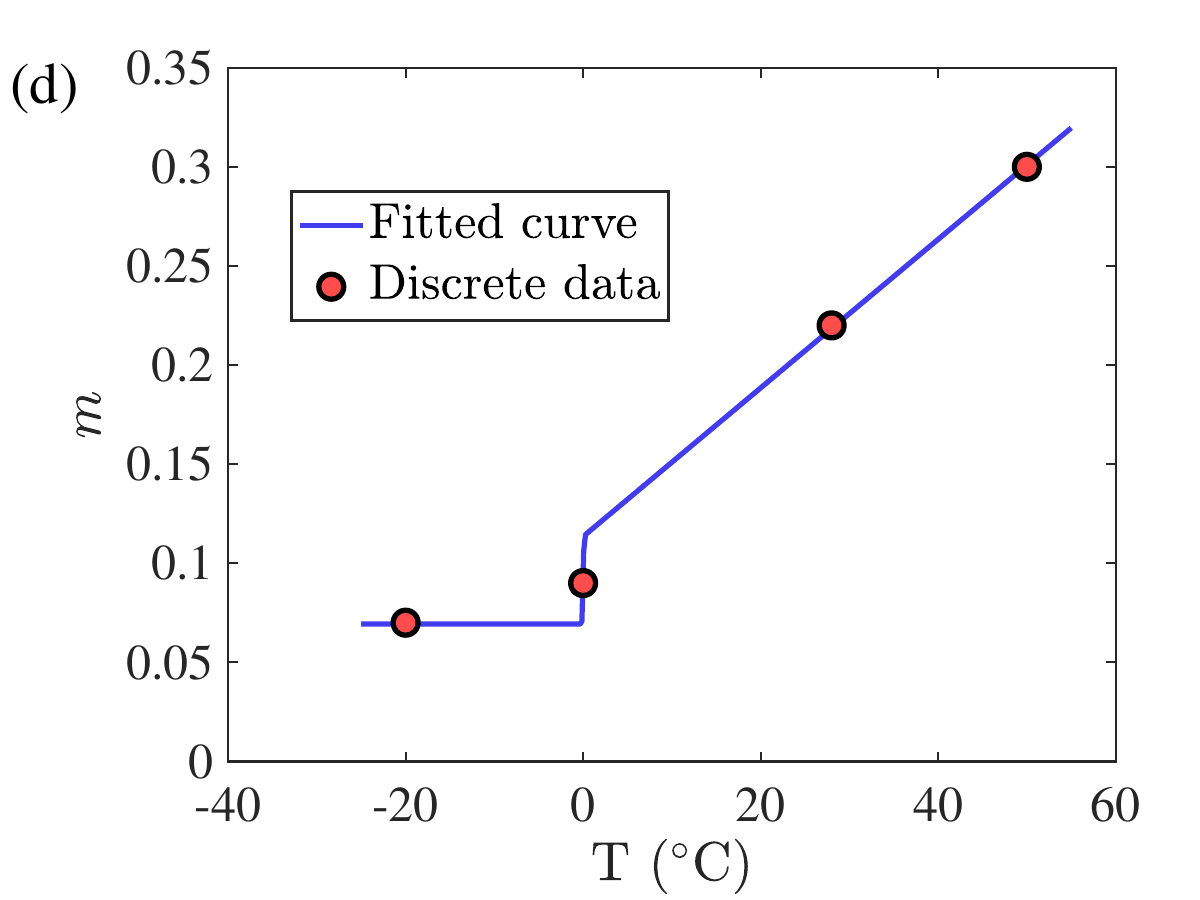}
\caption{Calibration of the temperature-dependent parameters: (a) equilibrium shear modulus $G_{\rm eq}$, (b) non-equilibrium shear modulus $G_{\rm neq}$, (c) back-stress shear modulus $G_{\rm back}$, and (d) strain-rate sensitivity exponent $m$. Curves are fits of the temperature-dependent functions, and symbols are the discrete parameter values fitted at individual temperatures of $-20\,^\circ$C, $0\,^\circ$C, $28\,^\circ$C, and $50\,^\circ$C.}
\label{fig:fit}
\end{figure}

The present work involves four temperature-dependent parameters: the equilibrium shear modulus $G_{\rm eq}$, the non-equilibrium shear modulus $G_{\rm neq}$, the back-stress shear modulus $G_{\rm back}$, and the strain-rate sensitivity exponent $m$. Their temperature-dependent functional forms are given in \autoref{eq:stress_eq:mu}, \autoref{eq:neq4:mu_a}, \autoref{eq:neq4:mu_b}, and \autoref{eq:flow_rule:m_a}, respectively. The values of these four parameters are first estimated independently at each of the four temperatures at which compression tests were conducted, following the procedure described in \autoref{constitutive:numerical}. The resulting discrete parameter values, together with the corresponding fitted functions, are presented in \autoref{fig:fit}. 
In the fitted functions, we select $0\,^\circ$C as the reference temperature, at which a relatively sharp transition is expected in both the equilibrium shear modulus and the strain-rate sensitivity. In contrast, the non-equilibrium shear modulus and the back-stress shear modulus exhibit comparatively smooth variations across the four temperature levels examined in our experiments. The fitted temperature-dependent functions were subsequently used to obtain the model predictions of the response under uniaxial compression reported in \autoref{discussion}.

\bibliographystyle{elsarticle-harv}
\bibliography{References.bib}

\end{document}